\documentclass[11pt]{article}

\usepackage[utf8]{inputenc}
\usepackage[T1]{fontenc}
\usepackage[a4paper, margin=1in]{geometry}
\usepackage{setspace}
\usepackage{amsmath, amssymb}
\usepackage{graphicx}
\usepackage{booktabs}
\usepackage{xcolor}
\usepackage{authblk}
\usepackage[hidelinks]{hyperref}
\usepackage[numbers, sort&compress, super]{natbib}
\usepackage{caption}
\usepackage{titlesec}
\titleformat*{\section}{\large\bfseries}
\titleformat*{\subsection}{\normalsize\bfseries}
\usepackage[final, expansion=false]{microtype}
\usepackage[most]{tcolorbox}
\definecolor{boxgray}{HTML}{F2F2F2}
\definecolor{boxborder}{HTML}{B0B0B0}
\definecolor{vgreen}{RGB}{0,132,80}

\providecommand{\valfmt}[1]{#1}

\newcommand{\valDklVR}{\valfmt{0.618}}  
\newcommand{\valDklNullMean}{\valfmt{0.704}}  
\newcommand{\valDklZ}{\valfmt{-1.98}}  
\newcommand{\valNullPctIso}{\valfmt{17.1}}  
\newcommand{\valNullPctAbove}{\valfmt{82.9}}  
\newcommand{\valSurpBoundaryCost}{\valfmt{0.25}}  
\newcommand{\valTopoKEightDiff}{\valfmt{0.00}}  
\newcommand{\valSurpWithinShort}{\valfmt{1.67}}  
\newcommand{\valSurpCrossShort}{\valfmt{1.93}}  
\newcommand{\valRplanN}{\valfmt{80788}}  
\newcommand{\valRplanPct}{\valfmt{99.9}}  
\newcommand{\valRplanMedian}{\valfmt{0.490}}  
\newcommand{\valRplanIQRlo}{\valfmt{0.453}}  
\newcommand{\valRplanIQRhi}{\valfmt{0.512}}  
\newcommand{\valRplanMedRFour}{\valfmt{0.456}}  
\newcommand{\valRplanMedRFive}{\valfmt{0.444}}  
\newcommand{\valRplanMedRSix}{\valfmt{0.468}}  
\newcommand{\valRplanMedRSeven}{\valfmt{0.495}}  
\newcommand{\valRplanMedREight}{\valfmt{0.520}}  
\newcommand{\valRplanEightRoomAbove}{\valfmt{22}}  
\newcommand{\valRplanMedEtaLo}{\valfmt{0.29}}  
\newcommand{\valRplanMedEtaHi}{\valfmt{0.61}}  
\newcommand{\valWelchChronoT}{\valfmt{-1.34}}  
\newcommand{\valWelchChronoDf}{\valfmt{31.9}}  
\newcommand{\valWelchChronoP}{\valfmt{0.19}}  
\newcommand{\valWingBetaMain}{\valfmt{-0.024}}  
\newcommand{\valWingPMain}{\valfmt{5.4 \times 10^{-6}}}  
\newcommand{\valWingCIlo}{\valfmt{-0.034}}  
\newcommand{\valWingCIhi}{\valfmt{-0.014}}  
\newcommand{\valWingBetaRS}{\valfmt{-0.028}}  
\newcommand{\valWingBetaGEE}{\valfmt{-0.024}}  
\newcommand{\valWingBetaOLS}{\valfmt{-0.022}}  
\newcommand{\valWingPOLS}{\valfmt{0.003}}  
\newcommand{\valWingPperm}{\valfmt{0.002}}  
\newcommand{\valWingBeyondPct}{\valfmt{99.8}}  
\newcommand{\valWingQuadBeta}{\valfmt{0.0017}}  
\newcommand{\valWingQuadP}{\valfmt{0.014}}  
\newcommand{\valWingCohenD}{\valfmt{-0.84}}  
\newcommand{\valWingMWP}{\valfmt{0.013}}  
\newcommand{\valWingBetaExclLocked}{\valfmt{-0.023}}  
\newcommand{\valWingPExclLocked}{\valfmt{7.5 \times 10^{-5}}}  
\newcommand{\valIndRStruc}{\valfmt{-0.29}}  
\newcommand{\valIndNStruc}{\valfmt{18}}  
\newcommand{\valIndRUnstruc}{\valfmt{0.17}}  
\newcommand{\valIndFastCross}{\valfmt{11.7}}  
\newcommand{\valIndSlowCross}{\valfmt{9.7}}  
\newcommand{\valIndCohenD}{\valfmt{0.49}}  
\newcommand{\valIndFastSlowP}{\valfmt{0.31}}  
\newcommand{\valSwitchStrucStay}{\valfmt{3.81}}  
\newcommand{\valSwitchStrucSwitch}{\valfmt{4.42}}  
\newcommand{\valSwitchStrucPct}{\valfmt{16}}  
\newcommand{\valSwitchUnstrucStay}{\valfmt{3.93}}  
\newcommand{\valSwitchUnstrucSwitch}{\valfmt{3.42}}  
\newcommand{\valSwitchUnstrucPct}{\valfmt{-13}}  
\newcommand{\valSwitchBetaMain}{\valfmt{0.196}}  
\newcommand{\valSwitchPMain}{\valfmt{0.005}}  
\newcommand{\valSwitchBetaRS}{\valfmt{0.219}}  
\newcommand{\valSwitchBetaGEE}{\valfmt{0.199}}  
\newcommand{\valSwitchPperm}{\valfmt{0.026}}  
\newcommand{\valSwitchBeyondPct}{\valfmt{97.5}}  
\newcommand{\valSwitchCohenD}{\valfmt{0.40}}  
\newcommand{\valSwitchBetaExclLocked}{\valfmt{0.189}}  
\newcommand{\valSwitchPExclLocked}{\valfmt{0.008}}  
\newcommand{\valBdyStrucCross}{\valfmt{4.19}}  
\newcommand{\valBdyStrucWithin}{\valfmt{3.31}}  
\newcommand{\valBdyStrucCost}{\valfmt{0.88}}  
\newcommand{\valBdyMWP}{\valfmt{0.012}}  
\newcommand{\valBdyUnstrucCross}{\valfmt{2.59}}  
\newcommand{\valBdyUnstrucWithin}{\valfmt{3.06}}  
\newcommand{\valBdyUnstrucCost}{\valfmt{-0.46}}  
\newcommand{\valBdyUnstrucMWP}{\valfmt{0.041}}  
\newcommand{\valBdyBeta}{\valfmt{0.273}}  
\newcommand{\valBdyP}{\valfmt{0.006}}  
\newcommand{\valBdyNFires}{\valfmt{471}}  
\newcommand{\valBdyNStruc}{\valfmt{250}}  
\newcommand{\valBdyNUnstruc}{\valfmt{221}}  
\newcommand{\valSurpTimeStrucRs}{\valfmt{0.095}}  
\newcommand{\valSurpTimeStrucP}{\valfmt{0.038}}  
\newcommand{\valSurpTimeUnstrucRs}{\valfmt{-0.172}}  
\newcommand{\valSurpTimeUnstrucP}{\valfmt{0.0002}}  
\newcommand{\valSurpTimeSubjMeanStruc}{\valfmt{0.07}}  
\newcommand{\valSurpTimeSubjMeanUnstruc}{\valfmt{-0.14}}  
\newcommand{\valSurpTimeSubjT}{\valfmt{2.95}}  
\newcommand{\valSurpTimeSubjP}{\valfmt{0.007}}  
\newcommand{\valSurpTimeSubjNStruc}{\valfmt{18}}  
\newcommand{\valSurpTimeSubjNUnstruc}{\valfmt{17}}  
\newcommand{\valCrossAllBeta}{\valfmt{0.33}}  
\newcommand{\valCrossAllP}{\valfmt{0.0002}}  
\newcommand{\valCrossFEUnstrucBeta}{\valfmt{-0.09}}  
\newcommand{\valCrossFEUnstrucP}{\valfmt{0.18}}  
\newcommand{\valCrossFEStrucBeta}{\valfmt{0.14}}  
\newcommand{\valCrossFEStrucP}{\valfmt{0.04}}  
\newcommand{\valTauStruc}{\valfmt{15}}  
\newcommand{\valAsymptoteStruc}{\valfmt{2.20}}  
\newcommand{\valTauUnstruc}{\valfmt{2}}  
\newcommand{\valAsymptoteUnstruc}{\valfmt{3.21}}  
\newcommand{\valTauStrucCIlo}{\valfmt{5}}  
\newcommand{\valTauStrucCIhi}{\valfmt{46}}  
\newcommand{\valTauUnstrucCIlo}{\valfmt{1}}  
\newcommand{\valTauUnstrucCIhi}{\valfmt{7}}  
\newcommand{\valAsymptoteDiffCIlo}{\valfmt{-3.3}}  
\newcommand{\valAsymptoteDiffCIhi}{\valfmt{0.1}}  
\newcommand{\valHabitStrucCross}{\valfmt{1.75}}  
\newcommand{\valHabitStrucWithin}{\valfmt{1.96}}  
\newcommand{\valHabitStrucP}{\valfmt{0.49}}  
\newcommand{\valHabitCrossPct}{\valfmt{47.6}}  
\newcommand{\valHabitWithinPct}{\valfmt{50.5}}  
\newcommand{\valHabitUnstrucCross}{\valfmt{1.52}}  
\newcommand{\valHabitUnstrucWithin}{\valfmt{1.68}}  
\newcommand{\valHabitUnstrucP}{\valfmt{0.035}}  
\newcommand{\valMfptInterior}{\valfmt{7.5}}  
\newcommand{\valMfptBoundary}{\valfmt{6.0}}  
\newcommand{\valMfptMean}{\valfmt{6.75}}  
\newcommand{\valSameWingRWOne}{\valfmt{0.83}}  
\newcommand{\valSameWingRW}{\valfmt{0.60}}  
\newcommand{\valFireSpacingMean}{\valfmt{4.7}}  
\newcommand{\valSameWingStruc}{\valfmt{0.59}}  
\newcommand{\valSameWingUnstruc}{\valfmt{0.72}}  
\newcommand{\valSameWingT}{\valfmt{-2.26}}  
\newcommand{\valSameWingP}{\valfmt{0.031}}  
\newcommand{\valSameWingStrucVsRWp}{\valfmt{0.67}}  
\newcommand{\valSameWingUnstrucVsRWp}{\valfmt{0.015}}  
\newcommand{\valSameWingStrucVsRWt}{\valfmt{-0.43}}  
\newcommand{\valSameWingUnstrucVsRWt}{\valfmt{2.73}}  
\newcommand{\valEquipStrucPct}{\valfmt{25.9}}  
\newcommand{\valEquipUnstrucPct}{\valfmt{21.3}}  
\newcommand{\valEquipChi}{\valfmt{2.61}}  
\newcommand{\valEquipP}{\valfmt{0.11}}  
\newcommand{\valEquipNFires}{\valfmt{948}}  
\newcommand{\valEquipSubjP}{\valfmt{0.31}}  
\newcommand{\valObjFallNFires}{\valfmt{626}}  
\newcommand{\valObjFallNSubj}{\valfmt{23}}  
\newcommand{\valObjFallStrucPct}{\valfmt{17.8}}  
\newcommand{\valObjFallUnstrucPct}{\valfmt{16.5}}  
\newcommand{\valObjFallChi}{\valfmt{0.11}}  
\newcommand{\valObjFallP}{\valfmt{0.74}}  
\newcommand{\valObjFallSubjP}{\valfmt{0.69}}  
\newcommand{\valObjFallPenalty}{\valfmt{4.0}}  
\newcommand{\valObjFallPenaltySE}{\valfmt{0.2}}  
\newcommand{\valMotorNobjPct}{\valfmt{5.7}}  
\newcommand{\valMotorNobjLo}{\valfmt{-14.4}}  
\newcommand{\valMotorNobjHi}{\valfmt{31.2}}  
\newcommand{\valMotorPathPct}{\valfmt{-4.8}}  
\newcommand{\valMotorPathLo}{\valfmt{-36.8}}  
\newcommand{\valMotorPathHi}{\valfmt{1.9}}  
\newcommand{\valPerEdgeStrucRs}{\valfmt{0.33}}  
\newcommand{\valPerEdgeUnstrucRs}{\valfmt{-0.59}}  
\newcommand{\valFiresMean}{\valfmt{27.8}}  
\newcommand{\valFiresMin}{\valfmt{15}}  
\newcommand{\valFiresMax}{\valfmt{37}}  
\newcommand{\valDirectEdgeFires}{\valfmt{948}}  
\newcommand{\valDirectEdgeSubjects}{\valfmt{35}}  
\newcommand{\valNobjFires}{\valfmt{607}}  
\newcommand{\valWingTrialOneChi}{\valfmt{0.23}}  
\newcommand{\valWingTrialOneP}{\valfmt{0.63}}  
\newcommand{\valSubjIdStruc}{\valfmt{18.0}}  
\newcommand{\valSubjIdUnstruc}{\valfmt{19.6}}  
\newcommand{\valCollectOrderT}{\valfmt{-0.46}}  
\newcommand{\valCollectOrderP}{\valfmt{0.65}}  
\newcommand{\valCrossEntryStrucRThree}{\valfmt{3.25}}  
\newcommand{\valCrossEntryStrucRFour}{\valfmt{2.61}}  
\newcommand{\valCrossEntryStrucRFive}{\valfmt{4.73}}  
\newcommand{\valCrossEntryStrucRSix}{\valfmt{4.93}}  
\newcommand{\valCrossEntryUnstrucRThree}{\valfmt{3.20}}  
\newcommand{\valCrossEntryUnstrucRFour}{\valfmt{3.11}}  
\newcommand{\valCrossEntryUnstrucRFive}{\valfmt{2.42}}  
\newcommand{\valCrossEntryUnstrucRSix}{\valfmt{1.89}}  
\newcommand{\valWingBShareStruc}{\valfmt{41}}  
\newcommand{\valWingBShareUnstruc}{\valfmt{70}}  
\newcommand{\valWithinRoomRFiveRs}{\valfmt{-0.36}}  
\newcommand{\valWithinRoomRFiveP}{\valfmt{0.000}}  
\newcommand{\valWithinRoomRFiveN}{\valfmt{93}}  
\newcommand{\valWithinRoomRFiveLmmP}{\valfmt{0.000}}  
\newcommand{\valWithinRoomRSevenRs}{\valfmt{-0.23}}  
\newcommand{\valWithinRoomRSevenP}{\valfmt{0.03}}  
\newcommand{\valWithinRoomRSevenN}{\valfmt{86}}  
\newcommand{\valWithinRoomRSevenLmmP}{\valfmt{0.104}}  
\newcommand{\valWithinRoomREightRs}{\valfmt{-0.23}}  
\newcommand{\valWithinRoomREightP}{\valfmt{0.02}}  
\newcommand{\valWithinRoomREightN}{\valfmt{101}}  
\newcommand{\valWithinRoomREightLmmP}{\valfmt{0.004}}  
\newcommand{\valBridgeDecayStrucBeta}{\valfmt{-0.036}}  
\newcommand{\valBridgeDecayStrucP}{\valfmt{0.034}}  
\newcommand{\valBridgeDecayUnstrucBeta}{\valfmt{-0.039}}  
\newcommand{\valBridgeDecayUnstrucP}{\valfmt{0.060}}  
\newcommand{\valBridgeKBeta}{\valfmt{0.005}}  
\newcommand{\valBridgeKP}{\valfmt{0.87}}  
\newcommand{\valSameWingOverall}{\valfmt{0.66}}  
\newcommand{\valWingSEmain}{\valfmt{0.005}}  
\newcommand{\valWingSErs}{\valfmt{0.008}}  
\newcommand{\valWingSEgee}{\valfmt{0.007}}  
\newcommand{\valWingSEols}{\valfmt{0.008}}  
\newcommand{\valWingPRS}{\valfmt{0.0009}}  
\newcommand{\valWingPGEE}{\valfmt{0.0009}}  
\newcommand{\valSwitchSEmain}{\valfmt{0.070}}  
\newcommand{\valSwitchSErs}{\valfmt{0.092}}  
\newcommand{\valSwitchSEgee}{\valfmt{0.084}}  
\newcommand{\valSwitchPRS}{\valfmt{0.017}}  
\newcommand{\valSwitchPGEE}{\valfmt{0.017}}  
\newcommand{\valBdySEmain}{\valfmt{0.099}}  
\newcommand{\valBdyBetaRS}{\valfmt{0.248}}  
\newcommand{\valBdySErs}{\valfmt{0.117}}  
\newcommand{\valBdyPRS}{\valfmt{0.034}}  
\newcommand{\valBdyBetaGEE}{\valfmt{0.271}}  
\newcommand{\valBdySEgee}{\valfmt{0.117}}  
\newcommand{\valBdyPGEE}{\valfmt{0.020}}  
\newcommand{\valTopoCubicOneDiff}{\valfmt{0.25}}  
\newcommand{\valTopoCubicTwoDiff}{\valfmt{0.10}}  
\newcommand{\valTopoCubicThreeDiff}{\valfmt{0.07}}  
\newcommand{\valTopoCubicFourDiff}{\valfmt{0.00}}  
\newcommand{\valTopoCubicFiveDiff}{\valfmt{0.02}}  
\newcommand{\valTopoBestAltDiff}{\valfmt{0.10}}  
\newcommand{\valTopoKEightDkl}{\valfmt{0.11}}  
\newcommand{\valTopoCycleDkl}{\valfmt{0.86}}  
\newcommand{\valExpTinfStruc}{\valfmt{3.11}}  
\newcommand{\valExpTauStruc}{\valfmt{3.1}}  
\newcommand{\valExpRsqStruc}{\valfmt{0.91}}  
\newcommand{\valExpTinfUnstruc}{\valfmt{3.68}}  
\newcommand{\valExpTauUnstruc}{\valfmt{0.8}}  
\newcommand{\valExpRsqUnstruc}{\valfmt{0.73}}  
\newcommand{\valExpTinfMedStruc}{\valfmt{3.04}}  
\newcommand{\valExpTinfMedUnstruc}{\valfmt{3.22}}  
\newcommand{\valExpTinfMWP}{\valfmt{0.16}}  
\newcommand{\valExpTauMedStruc}{\valfmt{2.4}}  
\newcommand{\valExpTauMedUnstruc}{\valfmt{1.3}}  
\newcommand{\valExpTauMWP}{\valfmt{0.39}}  
\newcommand{\valExpNFittableStruc}{\valfmt{15}}  
\newcommand{\valExpNFittableUnstruc}{\valfmt{14}}  
\newcommand{\valExpNFittable}{\valfmt{29}}  
\newcommand{\valQuartDeltaQOne}{\valfmt{-0.17}}  
\newcommand{\valQuartDeltaQTwo}{\valfmt{+0.67}}  
\newcommand{\valQuartDeltaQThree}{\valfmt{+0.92}}  
\newcommand{\valQuartDeltaQFour}{\valfmt{+0.40}}  
\newcommand{\valQuartNSubs}{\valfmt{33}}  
\newcommand{\valQuartNSubsAll}{\valfmt{19}}  
\newcommand{\valQuartPQOne}{\valfmt{0.92}}  
\newcommand{\valQuartPQTwo}{\valfmt{0.31}}  
\newcommand{\valQuartPQThree}{\valfmt{0.07}}  
\newcommand{\valQuartPQFour}{\valfmt{0.47}}  
\newcommand{\valMotorNobjBase}{\valfmt{-0.024}}  
\newcommand{\valMotorNobjAdj}{\valfmt{-0.022}}  
\newcommand{\valMotorNobjNSubj}{\valfmt{23}}  
\newcommand{\valMotorNobjNFires}{\valfmt{614}}  
\newcommand{\valMotorCamBase}{\valfmt{-0.024}}  
\newcommand{\valMotorCamAdj}{\valfmt{-0.025}}  
\newcommand{\valMotorCamNSubj}{\valfmt{35}}  
\newcommand{\valMotorCamNFires}{\valfmt{972}}  
\newcommand{\valMotorCamExclBase}{\valfmt{-0.024}}  
\newcommand{\valMotorCamExclAdj}{\valfmt{-0.025}}  
\newcommand{\valMotorCamExclNSubj}{\valfmt{34}}  
\newcommand{\valMotorCamExclNFires}{\valfmt{938}}  
\newcommand{\valMotorCamExclPct}{\valfmt{-4.0}}  
\newcommand{\valMotorCamExclLo}{\valfmt{-36.7}}  
\newcommand{\valMotorCamExclHi}{\valfmt{2.7}}  
\newcommand{\valSimPureSRWingBeta}{\valfmt{0.000}}  
\newcommand{\valSimPureSRWingP}{\valfmt{0.913}}  
\newcommand{\valSimPureSRSwitchBeta}{\valfmt{-0.067}}  
\newcommand{\valSimPureSRSwitchP}{\valfmt{0.089}}  
\newcommand{\valSimPureSRSwitchUnstruc}{\valfmt{0.083}}  
\newcommand{\valSimPureSRSwitchStruc}{\valfmt{0.016}}  
\newcommand{\valSimSRGainWingBeta}{\valfmt{-0.001}}  
\newcommand{\valSimSRGainSwitchBeta}{\valfmt{0.111}}  
\newcommand{\valSimSRGainSwitchP}{\valfmt{0.003}}  
\newcommand{\valSimSRGainSwitchUnstruc}{\valfmt{0.040}}  
\newcommand{\valSimSRGainNAgents}{\valfmt{200}}  
\newcommand{\valSimRealWingBeta}{\valfmt{-0.027}}  
\newcommand{\valSimRealSwitchBeta}{\valfmt{0.296}}  
\newcommand{\valSimRealSwitchUnstruc}{\valfmt{-0.164}}  
\newcommand{\valEtaNFires}{\valfmt{948}}  
\newcommand{\valEtaNSubj}{\valfmt{35}}  
\newcommand{\valEtaGridLo}{\valfmt{0.50}}  
\newcommand{\valEtaGridHi}{\valfmt{0.98}}  
\newcommand{\valEtaBest}{\valfmt{0.50}}  
\newcommand{\valEtaDeltaAICatPrior}{\valfmt{0.36}}  
\newcommand{\valEtaAICRange}{\valfmt{0.4}}  
\newcommand{\valEtaGridSteps}{\valfmt{48}}  
\newcommand{\valEtaPredCorrMin}{\valfmt{0.997}}  
\newcommand{\valSurpEtaBetaAtPrior}{\valfmt{0.137}}  
\newcommand{\valSurpEtaPAtPrior}{\valfmt{4.2 \times 10^{-5}}}  
\newcommand{\valSurpEtaBetaLo}{\valfmt{0.136}}  
\newcommand{\valSurpEtaBetaHi}{\valfmt{0.137}}  
\newcommand{\valSurpEtaPMax}{\valfmt{4.9 \times 10^{-5}}}  
\newcommand{\valSurpEtaNSig}{\valfmt{49}}  
\newcommand{\valSurpEtaNGrid}{\valfmt{49}}  
\newcommand{\valExemplarDklC}{\valfmt{0.44}}  
\newcommand{\valExemplarDklD}{\valfmt{0.48}}  
\newcommand{\valExemplarDklE}{\valfmt{0.50}}  
\newcommand{\valExemplarDklF}{\valfmt{0.52}}  
\newcommand{\valRoomSlopeMax}{\valfmt{-0.012}}  
\newcommand{\valRoomSlopeMin}{\valfmt{-0.052}}  
\newcommand{\valSwitchBetaOLS}{\valfmt{0.320}}  
\newcommand{\valSwitchSEols}{\valfmt{0.095}}  
\newcommand{\valSwitchPOLS}{\valfmt{0.001}}  
\newcommand{\valBdyBetaOLS}{\valfmt{0.304}}  
\newcommand{\valBdySEols}{\valfmt{0.121}}  
\newcommand{\valBdyPOLS}{\valfmt{0.012}}  
\newcommand{\valRoomSeqNSubj}{\valfmt{35}}  
\newcommand{\valWingAShareStrucPct}{\valfmt{58.8}}  
\newcommand{\valWingBShareUnstrucPct}{\valfmt{69.8}}  
\newcommand{\valVisitUnstrucRFive}{\valfmt{5.47}}  
\newcommand{\valVisitStrucRFive}{\valfmt{4.06}}  
\newcommand{\valVisitUnstrucRSeven}{\valfmt{5.06}}  
\newcommand{\valVisitStrucRSeven}{\valfmt{3.28}}  
\newcommand{\valVisitUnstrucREight}{\valfmt{5.94}}  
\newcommand{\valVisitStrucREight}{\valfmt{1.56}}  
\newcommand{\valRoomVisitR}{\valfmt{-0.08}}  
\newcommand{\valRoomVisitP}{\valfmt{0.85}}  
\newcommand{\valRoomTimeR}{\valfmt{0.22}}  
\newcommand{\valRoomTimeP}{\valfmt{0.61}}  
\newcommand{\valWingBalNSubj}{\valfmt{25}}  
\newcommand{\valWingExpBeta}{\valfmt{-0.034}}  
\newcommand{\valWingExpP}{\valfmt{3.1 \times 10^{-5}}}  
\newcommand{\valSwitchExpBeta}{\valfmt{0.202}}  
\newcommand{\valSwitchExpP}{\valfmt{0.015}}  
\newcommand{\valCovarBetaMax}{\valfmt{-0.022}}  
\newcommand{\valCovarBetaMin}{\valfmt{-0.026}}  
\newcommand{\valCrossEntryDiffRFive}{\valfmt{2.31}}  
\newcommand{\valCrossEntryDiffRSix}{\valfmt{3.04}}  
\newcommand{\valPerRoomLearnStrucRs}{\valfmt{-0.35}}  
\newcommand{\valPerRoomLearnStrucP}{\valfmt{4.4 \times 10^{-15}}}  
\newcommand{\valPerRoomLearnUnstrucRs}{\valfmt{-0.15}}  
\newcommand{\valPerRoomLearnUnstrucP}{\valfmt{0.001}}  
\newcommand{\valRoomSixNFires}{\valfmt{48}}  
\newcommand{\valRoomSixPerSubj}{\valfmt{2.8}}  
\newcommand{\valRoomSixRs}{\valfmt{-0.28}}  
\newcommand{\valRoomSixP}{\valfmt{0.053}}  
\newcommand{\valCovarPathP}{\valfmt{0.33}}  
\newcommand{\valCovarSpeedP}{\valfmt{0.33}}  
\newcommand{\valCovarStillP}{\valfmt{0.39}}  
\newcommand{\valTeleportMWP}{\valfmt{0.002}}  
\newcommand{\valTeleportMeanStruc}{\valfmt{35.8}}  
\newcommand{\valTeleportMeanUnstruc}{\valfmt{14.7}}  
\newcommand{\valTortuosityP}{\valfmt{0.03}}  
\newcommand{\valTortuosityNExtreme}{\valfmt{5}}  
\newcommand{\valTortuosityPExcl}{\valfmt{0.88}}  
\newcommand{\valBoxOnePhatA}{\valfmt{0.18}}  
\newcommand{\valBoxOnePhatB}{\valfmt{0.18}}  
\newcommand{\valBoxOnePhatC}{\valfmt{0.15}}  
\newcommand{\valBoxOnePhatRThree}{\valfmt{0.117}}  
\newcommand{\valBoxOnePhatRSeven}{\valfmt{0.080}}  
\newcommand{\valBoxOnePhatSelf}{\valfmt{0.137}}  
\newcommand{\valBoxOneNeighbourMass}{\valfmt{0.51}}  
\newcommand{\valRplanNValidFmt}{\valfmt{80{,}741}}  
\newcommand{\valIndCrossDiff}{\valfmt{2.0}}  
\newcommand{\valNobjStrucFires}{\valfmt{285}}  
\newcommand{\valJointWingBeta}{\valfmt{-0.031}}  
\newcommand{\valJointWingP}{\valfmt{0.0000}}  
\newcommand{\valJointRoomBeta}{\valfmt{-0.028}}  
\newcommand{\valJointRoomP}{\valfmt{0.10}}  
\newcommand{\valEtaNFittable}{\valfmt{35}}  
\newcommand{\valEtaNFlat}{\valfmt{6}}  
\newcommand{\valEtaNAtEdge}{\valfmt{18}}  
\newcommand{\valEtaNCIFullRange}{\valfmt{35}}  
\newcommand{\valEtaMaxNllRange}{\valfmt{0.45}}  
\newcommand{\valEtaGridWidth}{\valfmt{0.48}}  
\newcommand{\valNobjSubjects}{\valfmt{23}}  
\newcommand{\valSwitchNFires}{\valfmt{937}}  
\newcommand{\valNullDklOne}{\valfmt{0.618}}  
\newcommand{\valNullDklTwo}{\valfmt{0.707}}  
\newcommand{\valNullDklThree}{\valfmt{0.734}}  
\newcommand{\valNullDklFour}{\valfmt{0.754}}  
\newcommand{\valNullDklFive}{\valfmt{0.762}}  
\newcommand{\valNullNDistinct}{\valfmt{5}}  
\newcommand{\valRplanAboveCount}{\valfmt{100}}  
\newcommand{\valRplanEightRoomTotal}{\valfmt{20346}}  
\newcommand{\valWingPermTailPct}{\valfmt{0.2}}  
\newcommand{\valSurpWithinLo}{\valfmt{1.58}}  
\newcommand{\valSurpWithinHi}{\valfmt{1.70}}  
\newcommand{\valTrialOneAStruc}{\valfmt{12}}  
\newcommand{\valTrialOneBStruc}{\valfmt{6}}  
\newcommand{\valTrialOneAUnstruc}{\valfmt{10}}  
\newcommand{\valTrialOneBUnstruc}{\valfmt{7}}  
\newcommand{\valMdeWingRI}{\valfmt{0.015}}  
\newcommand{\valMdeWingRS}{\valfmt{0.023}}  
\newcommand{\valMdeSwitchRI}{\valfmt{0.20}}  
\newcommand{\valMdeSwitchRS}{\valfmt{0.26}}  
\newcommand{\valMdeBdyRI}{\valfmt{0.28}}  
\newcommand{\valMdeBdyRS}{\valfmt{0.33}}  
\newcommand{\valFiresRecorded}{\valfmt{973}}  
\newcommand{\valWingNFires}{\valfmt{972}}  
\newcommand{\valImbalancedN}{\valfmt{10}}  
\newcommand{\valImbalancedStruc}{\valfmt{2}}  
\newcommand{\valImbalancedUnstruc}{\valfmt{8}}  
\newcommand{\valEarlyMeanT}{\valfmt{6.4}}  
\newcommand{\valLateMeanT}{\valfmt{3.3}}  
\newcommand{\valAnnotNSubjStruc}{\valfmt{11}}  
\newcommand{\valAnnotNSubjUnstruc}{\valfmt{12}}  
\newcommand{\valAnnotFirstSubj}{\valfmt{14}}  
\newcommand{\valAnnotLastSubj}{\valfmt{36}}  
\newcommand{\valSwitchPermTailPct}{\valfmt{2.5}}  
\newcommand{\valSwitchNStruc}{\valfmt{476}}  
\newcommand{\valSwitchNUnstruc}{\valfmt{461}}  
\newcommand{\valNullPctIsoUniform}{\valfmt{13.0}}  
\newcommand{\valRplanQVR}{\valfmt{0.33}}  
\newcommand{\valRplanQMedian}{\valfmt{0.12}}  
\newcommand{\valRplanQMedianEight}{\valfmt{0.16}}  
\newcommand{\valRplanQPct}{\valfmt{99.9}}  
\newcommand{\valRplanQPctEight}{\valfmt{99.7}}  
\newcommand{\valRplanQEightAbove}{\valfmt{60}}  
\newcommand{\valRoomClusterSilhouette}{\valfmt{0.76}}  
\newcommand{\valRoomClusterMinDist}{\valfmt{3.6}}  

\title{\bfseries The brain learns building topology before it knows the building}

\author[1]{Mohammad R. Dastmalchi}
\author[1]{Amir Goli}
\author[2,3,4]{Christopher W. Lynn}
\author[5,*]{Arian Ashourvan}
\affil[1]{School of Architecture \& Design, University of Kansas, Lawrence, KS, USA}
\affil[2]{Department of Physics, Yale University, New Haven, CT, USA}
\affil[3]{Quantitative Biology Institute, Yale University, New Haven, CT, USA}
\affil[4]{Wu Tsai Institute, Yale University, New Haven, CT, USA}
\affil[5]{Department of Psychology, University of Kansas, Lawrence, KS, USA}
\affil[*]{Correspondence. \href{mailto:ashourvan@ku.edu}{ashourvan@ku.edu}}

\date{}

\begin{document}
\maketitle

\vspace{-2em}

\section*{Abstract}

People who live and work in a building come to know its layout implicitly, often before they can describe it. We tested whether this implicit knowledge depends jointly on the building's topology and on whether room contents follow a topology-aligned rule. Thirty-five adults navigated an eight-room virtual building extinguishing fires; the extinguisher was placed by a wing-contingent rule (Structured) or randomly per room (Unstructured). Structured participants extracted an abstract wing-level regularity that generalised across rooms in a wing, paid a categorical retrieval cost at community boundaries, and approached a lower asymptotic floor reaction time than Unstructured participants, who instead memorised heavily-visited rooms one by one. The structural cost is captured by per-edge surprisal under the \emph{successor representation}, with parameters fixed from prior work. The resulting per-edge map turns a floor plan into a doorway-level prediction of where cognitive load will fall.

\section*{Introduction}

People who spend time in a building come to know it. A nurse working a hospital ward, a student moving between classrooms, a curator walking a museum floor. Each acquires through repeated exposure an internal model of the building's layout that lets them anticipate what is around the next corner before they look. Most of this knowledge is implicit. It accumulates without effort or instruction, often without the person being able to describe what they have learned, and it shapes everyday behaviour in measurable ways. Destinations are reached faster, disorientation is recovered from sooner, a new floor of the same building feels familiar on first visit. Research shows that the regularities underlying such knowledge can be acquired without awareness, as implicit sequence and statistical learning\cite{nissen1987attentional, reber1989implicit, schapiro2013neural}. Implicit learning of environmental structure is one of the most ubiquitous and consequential forms of human cognition, and the buildings we design are its everyday substrate.

The emerging field of neuroarchitecture has documented how rooms, ceilings, and transitions affect cognitive responses\cite{coburn2017buildings, vartanian2013impact, vartanian2015architectural, banaei2017walking, eberhard2009applying, choo2017neural, djebbara2019sensorimotor}. What it still lacks is a quantitative tool that takes a floor plan as input, before construction, and outputs predictions about where in the resulting building cognitive load will fall. The closest existing bridge is space syntax\cite{hillier1984social, penn2003space, hillier2005network}, which has for four decades formalised floor-plan-to-behaviour relationships through topological measures such as integration, depth, and visibility, and has demonstrated that graph descriptors of architectural and urban space predict pedestrian flows\cite{hillier2005network}, wayfinding performance\cite{peponis1990finding, haq2003just}, and hippocampal responses during navigation\cite{javadi2017hippocampal, howard2014hippocampus}. Its primitives are geometric and visibility-based rather than learning-based, and the gap between space syntax and computational cognitive neuroscience has persisted.

The conceptual move here is straightforward. Floor plans can be accurately represented as graphs. Rooms are nodes. Doorways are edges that connect two rooms. A building's community structure, the way rooms cluster into wings or zones with sparse cross-traffic between them, is exactly the kind of statistical regularity that humans are known to extract implicitly in laboratory paradigms with abstract stimuli\cite{schapiro2013neural, garvert2017map, lynn2020human, kahn2025trial}. Network science has developed models of how humans internalise transition structure from experience, governed by a single memory parameter estimated from reaction-time data\cite{lynn2020abstract, lynn2020human}. Applying them to the room-adjacency graph of a real environment turns a floor plan into a set of falsifiable cognitive predictions, such as which transitions should be harder, where learning should accumulate, and where boundaries should impose retrieval costs.

The successor representation (SR) is the specific framework we use (Box 1). It is a memory-blurred transition matrix \(\hat{P}(\eta) = (1-\eta)\,P\,(I - \eta P)^{-1}\) whose single parameter \(\eta\) controls how far a learner integrates over multi-step paths. It has been fit at high power on human reaction-time data from symbolic button-press sequences\cite{lynn2020human}, where the across-subject average was \(\eta \approx 0.80\); trial-by-trial successor-representation fits to the same class of graph-sequence data yield compatible discount factors\cite{kahn2025trial}. We import \(\eta = 0.80\) unchanged. Per-edge surprisal under this model, written \(-\ln \hat{P}_{ij}\) for the doorway leading from room \(i\) to room \(j\), is interpreted as the predicted slowing-down of behaviour relative to other doorways; because the logarithm is natural, surprisal is measured in nats. The broader argument is methodological. Floor-plan graph topology, analysed through any reasonable graph-cognitive model with parameters calibrated on prior paradigms, can be made to yield falsifiable predictions about real-building cognition.

Whether such predictions translate into observable behaviour in any given building depends on a feature of the building beyond its topology. A floor plan defines a physical architecture. The contents of the rooms define a latent architecture, the rule that governs what is found where. In a hospital ward the latent architecture is the functional organisation of room types. In a museum gallery it is the curatorial grouping of works. In our experimental building it is the placement of the fire extinguisher in each room. When the rule governing the contents lines up with the community structure of the building, the topology scaffolds the kind of generalisation the cognitive-map literature associates with abstract relational learning\cite{behrens2018cognitive, whittington2020tolman, mark2020transferring}, in which a regularity is extracted from one location and applied across locations sharing the same form. When the rule does not line up with the topology, no consistent regularity is available; learners then fall back on content-specific learning, the building of room-by-room associations between specific places and specific contents, a process closer to episodic memorisation than to schema extraction\cite{tse2007schemas, ghosh2014schema, mcclelland1995complementary}. The two situations leave qualitatively different behavioural signatures, and the present experiment was designed to read them out.

We tested this principle in a free-navigation virtual reality (VR) paradigm. Thirty-five adults navigated an eight-room VR environment whose room-adjacency graph forms a two-community modular structure, extinguishing fires that ignited every five room visits. The dependent measure was time-to-extinguish each fire. Participants were assigned to one of two conditions. In the Structured condition, fire-extinguisher placement followed a wing-contingent rule (couch in Wing A, cabinet in Wing B). In the Unstructured condition, placement was randomised independently per room. The two conditions differed only in whether the latent design aligned with the building's topology, and therefore in whether structural generalisation was available as a learning strategy. Three predictions, derived from the graph alone before any data were collected, anchor the experiment. The graph sits in the regime previously identified\cite{lynn2020human} as favourable for implicit network learning at \(\eta = 0.80\). The graph's per-edge surprisal carries a built-in cost of \(\valSurpBoundaryCost\) nats on cross-community edges, purely from graph structure. The SR itself is a property of the graph and is silent about room contents; our hypothesis, not a derivation from the model, is that this structural cost becomes behaviourally load-bearing only when the latent design aligns with the topology. Under that hypothesis the cost should surface as a categorical retrieval cost on cross-community boundaries and a within-community accumulation of skill, both selectively in the Structured condition, whereas a misaligned design should leave a different behavioural signature, one characteristic of content-specific learning at heavily-trafficked rooms.

\begin{tcolorbox}[colback=boxgray, colframe=boxborder, sharp corners, boxrule=0.5pt,
                  title=\textbf{Box 1. The successor representation},
                  fonttitle=\bfseries\color{black},
                  coltitle=black,
                  colbacktitle=boxgray]

Given a graph \(G\) with adjacency matrix \(A\) and uniform random-walk transition matrix \(P_{ij} = A_{ij} / \sum_k A_{ik}\), the successor representation\cite{dayan1993improving} (SR) is the memory-blurred transition matrix \(\hat{P}(\eta) = (1 - \eta)\,P\,(I - \eta P)^{-1}\). The parameter \(\eta \in [0, 1]\) controls the temporal horizon over which transitions are integrated. \(\eta = 0\) recovers the true one-step transition (\(\hat{P} = P\)), while \(\eta \to 1\) spreads probability mass uniformly across multi-step successors. In this paper we use \(\eta = 0.80\), the value previously fit on human reaction-time data from symbolic button-press serial-reaction tasks\cite{lynn2020human} and do not re-estimate \(\eta\) from our own data. Two derived quantities support our analysis: \emph{Per-edge surprisal}, \(-\ln \hat{P}_{ij}\), measured in nats, predicts the slowdown of response on transition \(i \to j\). Lower \(\hat{P}_{ij}\) implies higher surprisal and slower response. \emph{Kullback-Leibler divergence}, \(D_{\mathrm{KL}}(P \parallel \hat{P}) = \sum_i \pi_i \sum_j P_{ij} \ln[P_{ij} / \hat{P}_{ij}]\), where \(\pi\) is the stationary distribution, quantifies the accuracy of the learner's internal representation. Low-\(D_{\mathrm{KL}}\) graphs are efficient for human network learning because the SR's blurred prediction closely matches the true transition structure.

\vspace{0.3em}
\begin{center}
\includegraphics[width=0.78\linewidth]{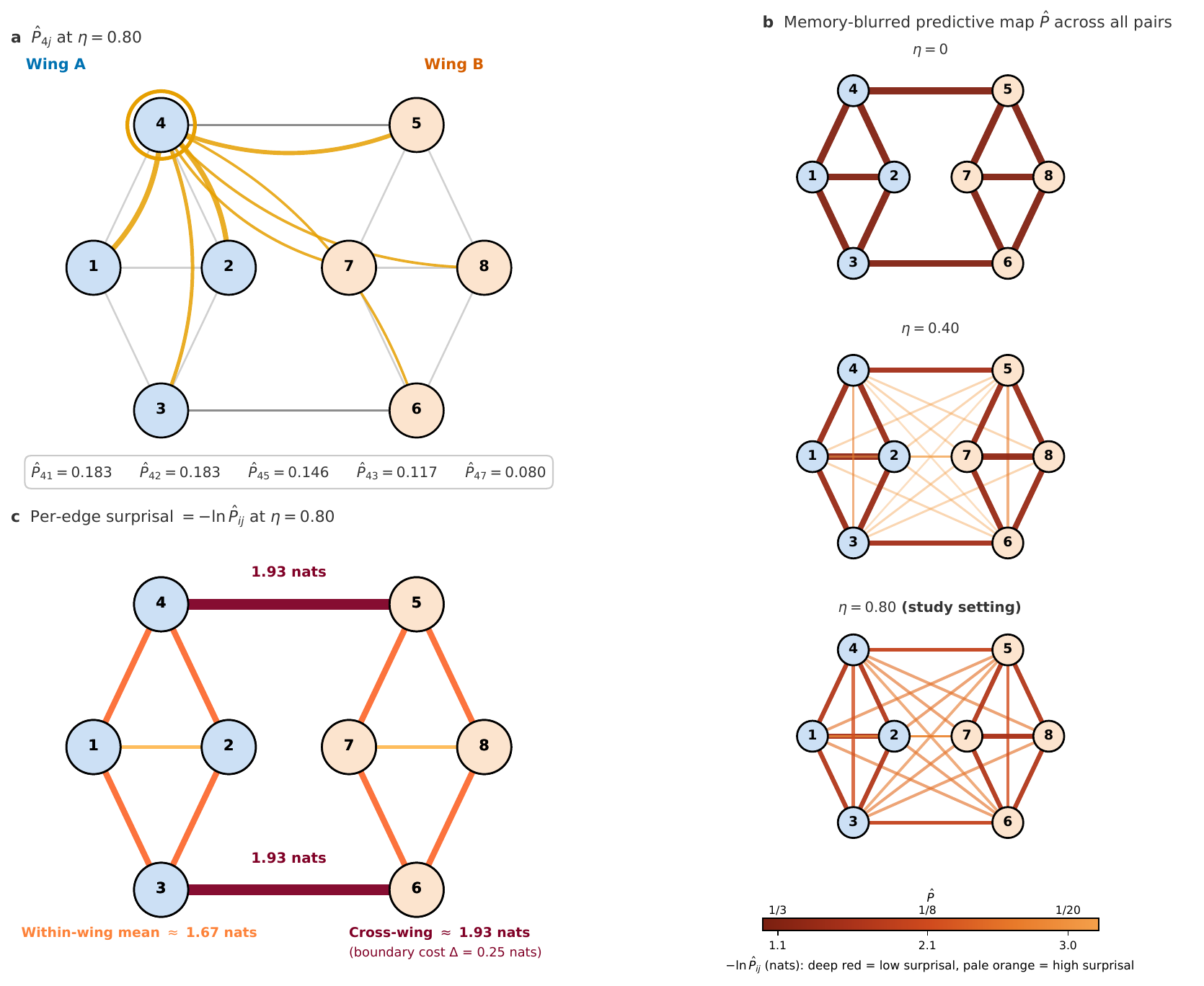}
\end{center}
\vspace{-0.4em}

\textbf{Box Fig.~1.} A single memory-blur parameter creates a graph-level wing boundary. \textbf{a}, At \(\eta = 0.80\), the SR-blurred distribution \(\hat{P}_{4j}\) (gold edge widths) puts about half its mass (\valBoxOneNeighbourMass) on R4's three neighbours (\valBoxOnePhatA, \valBoxOnePhatB, \valBoxOnePhatC); the rest goes to the within-wing non-neighbour R3 (\valBoxOnePhatRThree), to self-return (\valBoxOnePhatSelf) and across the boundary into Wing B (e.g.\ R7, \valBoxOnePhatRSeven). \textbf{b}, Memory-blurred predictive map \(\hat{P}\) over all node pairs at three \(\eta\), coloured by surprisal \(-\ln\hat{P}_{ij}\) (sequential scale: deep red, high \(\hat{P}_{ij}\); pale orange, low \(\hat{P}_{ij}\)). At \(\eta = 0\) only the 12 real edges are non-zero, all deep red (\(\hat{P} = 1/3\)). As \(\eta\) grows, the real edges fade and orange phantom shortcuts appear, until at the study setting \(\eta = 0.80\) a substantial phantom web spans both wings. \textbf{c}, At \(\eta = 0.80\), per-edge surprisal \(-\ln \hat{P}_{ij}\) is low on the ten within-wing edges (\valSurpWithinLo--\valSurpWithinHi{} nats, mean \valSurpWithinShort{} nats) and higher on the two cross-wing bridges (\valSurpCrossShort{} nats). That gap is a topological boundary cost of \(\valSurpBoundaryCost\) nats, and it follows from the graph alone.

\end{tcolorbox}

\section*{Results}

\subsection*{An eight-room modular graph with two community bridges}

To test whether topology-design alignment shapes implicit learning, we constructed an eight-room VR environment in which thirty-five participants navigated freely while extinguishing fires that ignited every five room visits (Fig.~1a, \emph{Methods}). The room-to-room adjacency defined a navigation graph in which each of the eight rooms had exactly three neighbours. Ten of the twelve edges connected rooms within the same wing (a four-room community), and only two edges bridged across wings (Fig.~1b). Participants were randomly assigned to one of two conditions that differed only in the rule governing fire-extinguisher placement. In the Structured condition, the extinguisher was placed under the couch in every Wing A room and inside the cabinet in every Wing B room. This wing-contingent associative rule aligns with the graph's community structure and participants could, in principle, extract it from experience. In the Unstructured condition, extinguisher placement was randomised independently per room. The Unstructured condition provides no community-aligned rule to extract.

We characterised the eight-room graph using the SR framework (Box 1)\cite{lynn2020human, stachenfeld2017hippocampus}. At \(\eta = 0.80\) the divergence is \(D_{\mathrm{KL}}(P \parallel \hat{P}) = \valDklVR\) nats. Because exactly \valNullNDistinct{} connected 3-regular graphs exist on eight nodes, this comparison can be made exhaustively rather than by sampling. These take divergences \valNullDklOne, \valNullDklTwo, \valNullDklThree, \valNullDklFour{} and \valNullDklFive{} nats, so our environment attains the minimum of its entire structural class: of all the ways to wire eight rooms with three doorways each, none yields a more learnable predictive map. Sampling 5,000 random connected 3-regular graphs recovers those same \valNullNDistinct{} values and confirms the placement (Fig.~1c): no sampled graph fell below the VR value, \valNullPctIso\% were isomorphic to it, and the remaining \valNullPctAbove\% were higher (mean \valDklNullMean{} nats). The sampler is not uniform over isomorphism classes and these percentages are therefore descriptive, as is the corresponding \(z = \valDklZ\); with \valNullNDistinct{} support points the null has no continuous density, and the exhaustive statement above is the claim that carries weight. The eight-room environment therefore sits at the most learnable end of its structural class, in the regime previously identified as unusually efficient for human learning\cite{lynn2020human}. Real buildings provide a second reference frame. Against \valRplanNValidFmt{} residential floor plans from the RPLAN corpus\cite{wu2019rplan, hu2020graph2plan}, the VR graph's \(D_{\mathrm{KL}}\) sits at the \valRplanPct\% mark, and this ordering holds at every \(\eta \in [0.5, 0.95]\) (Supplementary Figs.~S1 and S2). \(D_{\mathrm{KL}}\) is a learnability index, not a community-structure index: within the 3-regular class a low value marks the VR graph as the most learnable member, whereas against residential plans, which are sparser and less degree-regular, its higher value means that the SR blur loses more information on this graph than on a typical apartment. The community-structure claim itself rests on a community statistic. Newman modularity of the wing partition is \(Q = \valRplanQVR\), above \valRplanQPct\% of RPLAN plans and \valRplanQPctEight\% of the \valRplanEightRoomTotal{} eight-room plans (median \(Q = \valRplanQMedian\); only \valRplanQEightAbove{} eight-room plans reach the VR value). The VR graph is therefore both the most learnable graph in its degree class and more strongly two-community modular than nearly any residential layout of comparable size, which is the combination the experiment requires. A direct consequence of the modular topology is that cross-wing transitions inherit a baseline surprisal cost of \(\valSurpBoundaryCost\) nats compared to within-wing transitions, purely from graph structure (Fig.~1d), independent of any behavioural rule. This \(\valSurpBoundaryCost\)-nat differential is specifically a property of the two-community topology. For each of the other four connected 3-regular graphs on eight nodes, the largest within-versus-cross differential attainable over all balanced bipartitions of the rooms is at most \valTopoBestAltDiff{} nats, and edge-transitive graphs such as \(K_8\), the 8-cycle and the cube have no differential under any partition (Supplementary Fig.~S3). Modular topology is necessary, not incidental, to the surprisal-driven dissociation reported below.

\subsection*{A wing-contingent rule produces selective within-community accumulation}

The first behavioural signature predicted by the alignment hypothesis is that the wing-contingent rule, where it is extractable, should produce a within-community accumulation of skill. Time-to-extinguish on the chronological-trial axis showed clear monotonic improvement for both groups, dropping from \valEarlyMeanT{} s on average over the first three fires to \valLateMeanT{} s from the twenty-fifth fire onward (\(N = \valWingNFires\) censored fires from 35 participants; Fig.~2a). Per-subject log-linear slopes did not differ significantly between conditions on this axis (Welch \(t(\valWelchChronoDf) = \valWelchChronoT\), \(p = \valWelchChronoP\)), indicating that learning indexed by chronological trial fails to distinguish the two conditions.

Re-indexing the analysis by within-wing trial, the \(k\)-th time a fire was encountered in a given wing, revealed the structurally specific signal predicted by the rule-learning hypothesis (Fig.~2b). A linear mixed-effects model \(\log(T) \sim \mathrm{trial} + \mathrm{wing\_trial} \times \mathrm{condition} + (1 \mid \mathrm{subject})\) recovered a significant condition-by-within-wing-trial interaction (\(\beta = \valWingBetaMain\), 95\% CI \([\valWingCIlo, \valWingCIhi]\), \(p = \valWingPMain\)). An exponential characterisation of the same data (Supplementary Fig.~S4) finds no difference in the rate of approach between groups and a numerically but not significantly lower asymptotic floor in the Structured group (per-subject medians \valExpTinfMedStruc{} vs.\ \valExpTinfMedUnstruc{} s, Mann--Whitney \(p = \valExpTinfMWP\)); a quadratic specification confirms a significant curvature-by-condition term (\(\beta = \valWingQuadBeta\), \(p = \valWingQuadP\)). Per-subject within-wing slopes diverged between groups (Cohen's \(d = \valWingCohenD\), Mann--Whitney \(p = \valWingMWP\), Fig.~2c). The interaction was preserved when excluding the two participants who never visited Wing A (\(\beta = \valWingBetaExclLocked\), \(p = \valWingPExclLocked\)). That the structural signal is invisible on the chronological-trial axis but unmistakable on the within-wing axis is itself a substantive finding. Conventional dependent measures may systematically miss graph-structured learning.

This within-community effect is robust across statistical specifications. Under the random-intercept-only specification it is \(\beta = \valWingBetaMain\), \(p = \valWingPMain\). Under the stricter random-intercept-plus-slope specification recommended by Barr et al.\cite{barr2013random} it remains significant (\(\beta = \valWingBetaRS\), \(p = \valWingPRS\)). Under generalised estimating equations it is \(\beta = \valWingBetaGEE\), \(p = \valWingPGEE\). Under cluster-robust OLS it is \(\beta = \valWingBetaOLS\), \(p = \valWingPOLS\). A subject-label permutation test places it beyond \valWingBeyondPct\% of permuted datasets (\(p_{\mathrm{perm}} = \valWingPperm\), Supplementary Table~S1).

Beyond its population-level robustness, the effect also carries mechanistically informative individual variation. Across all \valIndNStruc{} Structured participants, individual cross-wing transition counts correlate negatively with within-wing learning slope (\(r = \valIndRStruc\), Fig.~3a). With \valIndNStruc{} subjects this correlation is imprecisely estimated and its confidence interval includes zero, so we treat it as suggestive rather than as independent evidence. A median split on Structured within-wing slope shows the nine fastest learners completed \valIndFastCross{} cross-wing transitions on average against \valIndSlowCross{} for the nine slowest, a \valIndCrossDiff-transition difference (Cohen's \(d = \valIndCohenD\), Welch \(p = \valIndFastSlowP\), Fig.~3b). Within the Unstructured condition the correlation reverses sign (\(r = \valIndRUnstruc\)), consistent with the absence of a rule to extract. The pattern is consistent with cross-wing exploration acting as an implicit discovery mechanism. Subjects who traverse the bridges encounter both wings' rules and begin to encode the wing-contingent regularity. Subjects who lock into one wing accumulate skill on the local routine but never extract the wing-by-furniture mapping.

\subsection*{Cross-community transitions are slower only when the building affords an aligned rule}

The second behavioural signature predicted by the alignment hypothesis is that cross-community transitions should carry a categorical retrieval cost when the latent design aligns with topology. Partitioning fire events by transition type, a switch fire was one in which the previous fire occurred in the opposite wing, a stay fire one in which the previous fire occurred in the same wing.

The data showed a clean directional dissociation (Fig.~4a; \(N = \valSwitchNFires\) fires with a defined previous wing, \valSwitchNStruc{} Structured and \valSwitchNUnstruc{} Unstructured). Structured participants were \valSwitchStrucPct\% slower on switch fires than on stay fires (\valSwitchStrucStay{} to \valSwitchStrucSwitch{} s). In the Unstructured group the effect reversed: switch fires were faster than stay fires (\valSwitchUnstrucStay{} to \valSwitchUnstrucSwitch{} s, a \valSwitchUnstrucPct\% change). A linear mixed-effects model \(\log(T) \sim \mathrm{wing\_trial} + \mathrm{is\_switch} \times \mathrm{condition} + (1 \mid \mathrm{subject})\) returned a switch-by-condition interaction of \(\beta = \valSwitchBetaMain\), \(p = \valSwitchPMain\) (subject-label permutation \(p_{\mathrm{perm}} = \valSwitchPperm\), Supplementary Fig.~S5) (Fig.~4c). At the between-subjects level, the per-subject switch-cost contrast yielded Cohen's \(d = \valSwitchCohenD\) (Fig.~4b). The cross-community cost was directionally consistent under the parametric specifications tested (random-intercept-only, random-intercept-plus-slope, generalised estimating equations, cluster-robust OLS, Supplementary Table~S1) and was preserved when excluding the two wing-locked subjects (\(\beta = \valSwitchBetaExclLocked\), \(p = \valSwitchPExclLocked\)). Resolved by session quartile, the Structured-minus-Unstructured difference in switch cost is absent in the first quartile (\(\Delta = \valQuartDeltaQOne\) s) and positive in the remaining three (\valQuartDeltaQTwo, \valQuartDeltaQThree{} and \valQuartDeltaQFour{} s), although no single quartile reaches significance on its own; the dissociation emerges over the first half of the session rather than being present from the outset (Supplementary Fig.~S6).

This fire-pair-level switch indicator is a categorical proxy for the underlying SR boundary cost. The third signature requires testing the boundary cost at the granularity at which the SR actually makes a prediction, the doorway level.

\subsection*{The boundary cost holds at the doorway level, with room identity held constant}

The SR predicts a per-edge surprisal cost that should slow extinguishing on any transition crossing a community boundary, holding the destination room constant. We tested this prediction at the doorway level using the per-fire surprisal \(-\ln \hat{P}_{ij}\), where \(i\) is the immediately preceding room visited and \(j\) is the room hosting the current fire. All surprisal values are computed at the prior \(\eta = 0.80\), with no parameter re-fitting on the present data. The memory-blurred transition matrix \(\hat{P}\) that defines these surprisals is shown in Fig.~5a, with the wing-wing block structure clearly visible.

The cleanest test of the predicted boundary cost compares fires reached via cross-wing edges with fires reached via within-wing edges, restricted to the same four boundary rooms (R3, R4, R5, R6). These are the only rooms with cross-wing edges, and they also host within-wing fires entered from same-wing neighbours. Holding the room set fixed in this way isolates the contribution of the doorway type from any room-specific factor. The boundary-room sample comprises \valBdyNFires{} direct-edge fires (\valBdyNStruc{} Structured, \valBdyNUnstruc{} Unstructured) from \valDirectEdgeSubjects{} participants. The result is shown in Fig.~5b. In the Structured group, fires reached via a cross-wing edge took \valBdyStrucCross{} s in median while fires reached via a within-wing edge in the same boundary rooms took \valBdyStrucWithin{} s, a \(\valBdyStrucCost\) s boundary cost (Mann-Whitney \(p = \valBdyMWP\)). In the Unstructured group, the corresponding values were \valBdyUnstrucCross{} s and \valBdyUnstrucWithin{} s, a small \(\valBdyUnstrucCost\) s difference. A mixed model fit on this boundary-room-only sample, \(\log(T) \sim \mathrm{cross} \times \mathrm{condition} + \mathrm{C(fire\_room)} + (1 \mid \mathrm{subject})\), gives the cross-wing-by-condition interaction at \(\beta = \valBdyBeta\), \(p = \valBdyP\). The categorical retrieval cost at the boundary is therefore not a property of which rooms happen to be visited. It is a property of the doorway type, and it surfaces only when the latent design aligns with the topology.

The boundary cost is reflected at the trial level in opposite-signed surprisal-time slopes between conditions (Fig.~5d). Spearman correlation between per-fire surprisal and time-to-extinguish is \(r_s = \valSurpTimeStrucRs\), \(p = \valSurpTimeStrucP\) in Structured and \(r_s = \valSurpTimeUnstrucRs\), \(p = \valSurpTimeUnstrucP\) in Unstructured. Neither pooled correlation on its own carries the claim, and because fires are nested within participants the between-condition contrast is tested at the participant level: per-participant \(r_s\) averages \valSurpTimeSubjMeanStruc{} in Structured (\(n = \valSurpTimeSubjNStruc\)) and \valSurpTimeSubjMeanUnstruc{} in Unstructured (\(n = \valSurpTimeSubjNUnstruc\); Welch \(t = \valSurpTimeSubjT\), \(p = \valSurpTimeSubjP\)), and a mixed model on all \valDirectEdgeFires{} direct-edge fires gives a cross-wing-by-condition interaction of \(\beta = \valCrossAllBeta\), \(p = \valCrossAllP\). The sign reversal between conditions is the pattern the alignment hypothesis anticipates; the SR alone, being a property of the graph, would predict a positive slope in both conditions. The negative trial-level slope in Unstructured is not driven by the cross-wing edge type itself. When room identity is added to the mixed model as a covariate the apparent Unstructured cross-wing effect attenuates to \(\beta = \valCrossFEUnstrucBeta\), \(p = \valCrossFEUnstrucP\), while the Structured cross-wing effect is preserved at \(\beta = \valCrossFEStrucBeta\), \(p = \valCrossFEStrucP\). The two conditions are engaging the environment through different representations, which the next subsection unpacks at the per-room level.

The two conditions also show different chronological learning trajectories (Fig.~5c). Median time-to-extinguish in the Unstructured group drops from a high initial value to a plateau within the first few fires (exponential time constant \(\tau = \valTauUnstruc\) fires, participant-bootstrap 95\% CI [\valTauUnstrucCIlo, \valTauUnstrucCIhi], asymptote \valAsymptoteUnstruc{} s), whereas the Structured median declines more gradually (\(\tau = \valTauStruc\) fires, 95\% CI [\valTauStrucCIlo, \valTauStrucCIhi]) toward a numerically lower asymptote (\valAsymptoteStruc{} s). The Structured time constant is poorly identified and the Structured curve has not clearly plateaued by the last fire, so the asymptote is an extrapolation; the bootstrap interval on the difference in floors, [\valAsymptoteDiffCIlo, \valAsymptoteDiffCIhi] s, includes zero. We therefore read the trajectories as descriptive support for two strategies, a fast adaptation when there is little to learn beyond ``check both pieces of furniture'' and a slower extraction of the wing rule, rather than as a demonstrated difference in asymptote.

\subsection*{Mechanism. The two conditions leave opposite per-room signatures}

The boundary-room interaction has a clean mechanistic reading once the four boundary rooms are unpacked individually. Per-room medians for cross-wing-entry fires are R3 = \valCrossEntryStrucRThree\,s, R4 = \valCrossEntryStrucRFour\,s, R5 = \valCrossEntryStrucRFive\,s, R6 = \valCrossEntryStrucRSix\,s in Structured, against R3 = \valCrossEntryUnstrucRThree\,s, R4 = \valCrossEntryUnstrucRFour\,s, R5 = \valCrossEntryUnstrucRFive\,s, R6 = \valCrossEntryUnstrucRSix\,s in Unstructured. The condition difference is near zero at R3 and R4 (Wing A boundary rooms), and reaches \(\valCrossEntryDiffRFive\,\text{s}\) and \(\valCrossEntryDiffRSix\,\text{s}\) at R5 and R6 (Wing B). The asymmetry tracks visit allocation: Unstructured subjects place \valWingBShareUnstruc\% of their fires in Wing B against \valWingBShareStruc\% in Structured, concentrating at R5 (\valVisitUnstrucRFive{} per subject), R7 (\valVisitUnstrucRSeven), and R8 (\valVisitUnstrucREight) vs.\ \valVisitStrucRFive, \valVisitStrucRSeven, and \valVisitStrucREight{} in Structured. Per-room within-room learning (Spearman of within-room fire index against extinguish time, pooled over participants) is negative in Unstructured at the three over-visited Wing B rooms (R5 \(r_s = \valWithinRoomRFiveRs\), \(p = \valWithinRoomRFiveP\), \(n = \valWithinRoomRFiveN\); R7 \(r_s = \valWithinRoomRSevenRs\), \(p = \valWithinRoomRSevenP\), \(n = \valWithinRoomRSevenN\); R8 \(r_s = \valWithinRoomREightRs\), \(p = \valWithinRoomREightP\), \(n = \valWithinRoomREightN\)); with a participant random intercept the R5 and R8 slopes remain significant (\(p = \valWithinRoomRFiveLmmP\) and \(\valWithinRoomREightLmmP\)) while R7 does not (\(p = \valWithinRoomRSevenLmmP\)). The Structured cost is broadly distributed across the four boundary rooms; the Unstructured fastness is concentrated at R5 and R6 where memorisation has had the most repetitions to accrue.

\subsection*{The boundary cost is predictive, not motor habit interference}

An alternative reading of the Structured cross-wing slowdown is that subjects build a wing-specific motor habit (``go to couch in Wing A''), and the wing-flip at boundaries imposes a Stroop-like response-conflict cost. This is a different mechanism from a predictive cost in an implicit map. It predicts that subjects make wrong-furniture-first mistakes at boundaries that they then correct, and that the cost decreases over the session as subjects learn to anticipate the flip. Two analyses test these predictions directly.

The first test uses the number of furniture interactions per fire (n\_obj, logged in the raw data for the subset of sessions carrying that annotation, \valNobjSubjects{} subjects, \valNobjStrucFires{} Structured fires). Motor habit interference predicts that Structured cross-wing fires should involve more furniture interactions than within-wing fires, because the subject first approaches the wing-A-habit furniture, then switches. The data do not support that prediction. Cross-wing fires in Structured involve no more furniture interactions than within-wing fires, and if anything slightly fewer (mean n\_obj \valHabitStrucCross{} vs \valHabitStrucWithin, Mann--Whitney \(p = \valHabitStrucP\), Supplementary Fig.~S7a); the proportion of fires involving two or more furniture interactions is likewise indistinguishable (\valHabitCrossPct\% cross-wing vs \valHabitWithinPct\% within-wing). The effect predicted by the motor-habit account is absent. In the Unstructured condition cross-wing fires involve slightly \emph{fewer} interactions than within-wing fires (\valHabitUnstrucCross{} vs \valHabitUnstrucWithin, \(p = \valHabitUnstrucP\)), the opposite of what habit interference in the rule-bearing condition would require. The furniture-interaction data therefore provide no evidence for the motor-habit alternative.

The second test asks whether the bridge cost decreases over consecutive cross-wing fires within a session. Habit interference predicts a Structured-specific decay as subjects learn to anticipate the wing-flip. Both conditions show a general decrease in time-to-extinguish across consecutive cross-wing fires, consistent with overall practice (Structured \(\beta = \valBridgeDecayStrucBeta\), \(p = \valBridgeDecayStrucP\), Unstructured \(\beta = \valBridgeDecayUnstrucBeta\), \(p = \valBridgeDecayUnstrucP\), Supplementary Fig.~S7b). The two slopes are statistically indistinguishable (interaction \(\beta = \valBridgeKBeta\), \(p = \valBridgeKP\)), so the Structured bridge cost is not learned away faster than the Unstructured baseline. The persistence of the Structured-versus-Unstructured gap across the session is what one would expect of a stable property of an implicit predictive map, rather than a habit being retrained.

Together, these two analyses locate the boundary cost in the predictive map rather than in motor habit interference. The Structured cost in time-to-extinguish at cross-wing doorways is not accompanied by a corresponding increase in furniture interactions, and it does not decay over consecutive crossings at a rate specific to the Structured group. The cost reflects selection and deliberation at the boundary, not motor error-and-correction.

\subsection*{Graph topology naturally constrains exploration}

A consequence of the modular graph structure is that random walkers mix slowly across communities. We computed the mean first-passage time (MFPT) from each room to any room in the other wing under a uniform random walk on the graph. \valMfptInterior{} steps from interior rooms (R1, R2, R7, R8) and \valMfptBoundary{} steps from boundary rooms (R3, R4, R5, R6), with a graph-wide mean of \valMfptMean{} steps (Fig.~6a). Empirically, the probability that the next fire occurred in the same wing as the previous one was approximately \valSameWingOverall{} across the sample. The Structured group crossed wings more often than the Unstructured group (Structured \valSameWingStruc, Unstructured \valSameWingUnstruc, Welch \(t = \valSameWingT\), \(p = \valSameWingP\), Fig.~6b). Because fires ignite every five room visits (mean observed spacing \valFireSpacingMean{} visits), the relevant chance level is the five-step same-wing probability of a uniform random walk on the graph, \valSameWingRW{} (the one-step edge fraction \(10/12 = \valSameWingRWOne\) would overstate it). Structured participants matched this baseline (one-sample \(t = \valSameWingStrucVsRWt\), \(p = \valSameWingStrucVsRWp\)), whereas Unstructured participants stayed within a wing more often than a random walker would (\(t = \valSameWingUnstrucVsRWt\), \(p = \valSameWingUnstrucVsRWp\)). The difference between conditions is consistent with the rule-discovery account, in which Structured participants sample the bridges at least as freely as a random walker in the course of extracting the wing-contingent regularity, while Unstructured participants, with nothing to extract across wings, settle into the wing they are in.

This topological constraint had concrete behavioural consequences. Several participants became wing-locked: \valImbalancedN{} completed fewer than 20\% or more than 80\% of their fires in one wing (\valImbalancedUnstruc{} Unstructured, \valImbalancedStruc{} Structured), and two of them (U10 and U12, both Unstructured) never had a fire in Wing A at all (Fig.~6c; per-subject camera trajectories on the room-graph layout in Supplementary Fig.~S8). The graph's natural mixing time is long enough that, over a session of 25--35 fire events, free-navigation participants will lock into a single community at a non-negligible rate. This is not a confound. It is part of the central mechanistic claim of the paper made visible at the per-subject level. Rule extraction operates against a strong topological prior. The wing-locked subjects are the ones who never accumulate the cross-wing evidence needed to discover the wing-contingent rule. The exploration-driven heterogeneity of the within-community slope (Fig.~3a,b) is the population-level expression of this same constraint. That both primary interactions survive excluding the two wing-locked participants, and also excluding all \valImbalancedN{} wing-imbalanced participants (Supplementary Information), strengthens the interpretation, although the condition asymmetry in wing exposure is itself a feature of the data that a reader should keep in view. Architectural community structure constrains exploration, exploration shapes the evidence available for rule extraction, and the SR framework predicts both ends of this chain.

\subsection*{The cross-condition difference is cognitive, not motor}

Equipment-handling errors were examined in two ways. The raw logs of sessions U\valAnnotFirstSubj--U\valAnnotLastSubj{} (\valObjFallNSubj{} participants, \valAnnotNSubjStruc{} Structured and \valAnnotNSubjUnstruc{} Unstructured; \valObjFallNFires{} fires) carry an explicit object-fall flag; flagged fires occurred at comparable rates across conditions (Structured \valObjFallStrucPct\%, Unstructured \valObjFallUnstrucPct\%; participant-level Welch \(p = \valObjFallSubjP\)) and added \valObjFallPenalty{} s (SE \valObjFallPenaltySE) to time-to-extinguish. As a proxy available for all \valEquipNFires{} direct-edge fires, the fraction exceeding 5 s was likewise balanced (Structured \valEquipStrucPct\%, Unstructured \valEquipUnstrucPct\%; participant-level Welch \(p = \valEquipSubjP\)). Sensitivity to the SR memory parameter \(\eta\) was assessed by sweeping \(\eta \in [\valEtaGridLo, \valEtaGridHi]\) on the direct-edge fires. The surprisal-by-condition coefficient remained positive at every grid value (\valSurpEtaBetaLo{} to \valSurpEtaBetaHi; \(p < 0.05\) at \valSurpEtaNSig{} of \valSurpEtaNGrid{} grid points, largest \(p = \valSurpEtaPMax\); Supplementary Fig.~S9). Because the eight-room graph has only three distinct edge-surprisal values, the standardised predictor is nearly invariant to \(\eta\) (correlation with the \(\eta = 0.80\) predictor \(\geq \valEtaPredCorrMin\) across the grid), so this robustness is expected and is not evidence about \(\eta\) itself (Supplementary Fig.~S16).

The most consequential robustness question is whether the within-wing learning effect and the cross-community cost reflect cognitive rule retrieval or motor efficiency, since condition-specific search-path differences could in principle account for time-to-extinguish gaps. We addressed this with a per-fire motor decomposition using two independent covariates. Camera-derived search-path length, and an explicit count of furniture items the participant interacted with per fire (the n\_obj covariate also used in the habit-interference test). Across both covariates and across the full sample, the motor component of the within-wing-by-condition effect was small and statistically indistinguishable from zero. Using the explicit furniture-interaction covariate, the motor component was \(\valMotorNobjPct\%\) (95\% CI \([\valMotorNobjLo\%, \valMotorNobjHi\%]\), cluster bootstrap resampling subjects). Using camera-derived path length on the full sample, the motor component was \(\valMotorPathPct\%\) (95\% CI \([\valMotorPathLo\%, \valMotorPathHi\%]\)). Every interval crosses zero. The same null contribution is recovered when motor covariates are partialled at the per-fire level (Supplementary Fig.~S10). Per-participant path length, speed, stationary fraction and the 5-s error rate do not differ between conditions; a marginal tortuosity difference (\(p = \valTortuosityP\)) is carried by \valTortuosityNExtreme{} participants whose traces start and end near the same position and disappears when they are excluded (\(p = \valTortuosityPExcl\); Supplementary Fig.~S11).

Two independently constructed motor covariates, one derived from the continuous camera trace and one an explicit ground-truth count of object interactions, converge on the same null motor contribution. The cross-condition difference does not rest on participants in one condition simply covering less ground. Adding the motor covariates to the within-wing-by-condition LMM leaves the wing-trial-by-condition coefficient essentially unchanged in magnitude and significance. The cross-condition difference therefore reflects predominantly cognitive rule retrieval.

\subsection*{An architectural cognitive load map}

The three converging signatures reduce to a single design-time predictor. Starting from a CAD floor plan, the architect extracts the room-adjacency graph, computes per-edge surprisal under the SR with \(\eta = 0.80\), and overlays the result on the floor plan as a colour-coded cognitive load map (Fig.~3c). Low-surprisal doorways, which form within-wing edges in our environment, take values around \valSurpWithinShort{} nats and are colour-coded gold. High-surprisal doorways, the cross-wing bridges, take values around \valSurpCrossShort{} nats and are colour-coded deep red. The map is computable from a design document in seconds and exposes, before construction, where in the building implicit learning will impose retrieval costs. It is a predictor conditional on the building's contents following a rule that aligns with its topology. When the latent design lines up with the community structure of the building, as it does in real hospital wards, museum galleries, or schools by grade, the map predicts where the boundary costs will fall.

At the per-edge granularity, the map's prediction is visible in the contrast between within-wing and cross-wing edges within each condition (Fig.~3d). In the Structured condition, the two cross-wing bridges sit at higher per-edge median time-to-extinguish than the within-wing edges (slope \(r_s = \valPerEdgeStrucRs\), \(n = 12\) edges). In the Unstructured condition the relationship reverses (\(r_s = \valPerEdgeUnstrucRs\), \(n = 12\)), because per-room variance dominates absent a rule. The aggregate inference rests on the per-fire data, where the cross-wing-by-condition interaction within the boundary-room-only sample is \(\beta = \valBdyBeta\), \(p = \valBdyP\), and the within-wing-by-condition interaction is \(\beta = \valWingBetaMain\), \(p = \valWingPMain\). An SR-agent forward simulation in which the only between-condition difference is the magnitude of the surprisal-to-action coupling reproduces a cross-wing cost difference between conditions in the observed direction, though smaller (simulated interaction \(\beta = \valSimSRGainSwitchBeta\) vs.\ \valSimRealSwitchBeta{} empirically under the same specification), but it reproduces neither the within-wing accumulation (\(\beta = \valSimSRGainWingBeta\) vs.\ \valSimRealWingBeta) nor the Unstructured facilitation on switch fires (Supplementary Fig.~S12). The fixed-\(\eta\) SR is therefore sufficient for the location and direction of the boundary cost in the Structured group, and a complementary process is required for the within-community accumulation. The per-edge granularity is the right granularity at which to score floor plans cognitively. The aggregate verdict carries the inferential weight.

\section*{Discussion}

The two conditions reveal two qualitatively different learning strategies, each with its own time course, asymptotic floor, and per-room signature. Structured participants extract an abstract wing-level regularity that homogenises retrieval across rooms in a wing and imposes a categorical cost when transitions cross the community boundary; the group trajectory declines gradually (\(\tau = \valTauStruc\) fires, 95\% CI [\valTauStrucCIlo, \valTauStrucCIhi]) toward a numerically lower asymptote (\valAsymptoteStruc\,s). Unstructured participants cannot extract such a regularity and accumulate room-by-room memorisation through repeated visits, a strategy that adapts within a few fires (\(\tau = \valTauUnstruc\)), plateaus at \valAsymptoteUnstruc\,s, and produces pronounced learning at heavily-trafficked rooms but no boundary cost at all. The difference in asymptotes is directional rather than established (bootstrap CI on the difference [\valAsymptoteDiffCIlo, \valAsymptoteDiffCIhi] s; Supplementary Fig.~S4). Our results are compatible with structural-generalisation accounts in which abstract relational form is factorised from sensory content\cite{behrens2018cognitive, whittington2020tolman, mark2020transferring, schapiro2013neural}, though we do not test factorisation directly, and with complementary-learning-systems accounts in which episodic associations sit alongside schema-like structure\cite{tse2007schemas, mcclelland1995complementary}. The cross-wing-by-condition interaction is best read not as learning-vs-no-learning but as a contrast between two cognitive architectures that the alignment of latent and physical structure either enables or forecloses.

The graph-theoretic backbone for the boundary-cost prediction is the successor representation\cite{dayan1993improving, stachenfeld2017hippocampus}. With \(\eta = 0.80\) frozen, the SR predicts the categorical cross-community cost at the room-by-room level. The same memory-blurred predictive model does not, however, generate the within-community accumulation by itself. A complementary process, plausibly associative or episodic, is needed to account for the within-wing slope. The individual-differences pattern linking the within-wing slope to cross-wing exploration suggests this complementary process is gated by how participants move through the building. Subjects who cross the bridges accumulate the cross-wing evidence needed to extract the wing-contingent rule. Subjects who lock into one wing accumulate skill on the local routine but never bring the two wings into contact in a way that would let the rule be learned.

The architecture-side framing on which this experiment rests is general. A floor plan defines a physical architecture, the room-adjacency graph. The building's contents define a latent architecture, the rule that governs what is found where. Topology becomes cognitively load-bearing only when these two architectures align. In a hospital ward, where the latent architecture is the functional grouping of room types, the cognitive load map predicts that boundary doorways between wings should impose retrieval costs that staff feel implicitly as the day progresses. In a museum gallery, where the latent architecture is the curatorial organisation of works, the map predicts that visitors will experience cross-collection transitions as more cognitively demanding than within-collection transitions. The map is silent on the magnitude of the cost in any new building, but it is committal about its location, and that commitment is falsifiable.

Where the present VR design sits relative to real buildings is itself informative. Against the RPLAN corpus of \(n = \valRplanNValidFmt\) real residential floor plans\cite{wu2019rplan, hu2020graph2plan}, the wing partition of our eight-room graph has modularity \(Q = \valRplanQVR\), above \valRplanQPct\% of plans (median \(Q = \valRplanQMedian\)); residential plans are typically organised around a central living room or corridor and rarely divide into two equal communities joined by two doorways. The VR graph is therefore not representative of the residential category at large; it is deliberately at the upper tail of architectural modularity, chosen so that community-aligned learning has a chance to be observable on a feasible experimental timescale. Two implications follow. First, because the per-edge surprisal differential shrinks as community structure weakens (Supplementary Fig.~S3), the boundary-cost mechanism we report should be expected to be present but smaller in magnitude in typical residences. Second, the methodology generalises naturally to building categories where modularity is by-design rather than incidental, including hospital wards, museum galleries, school grade-level zoning, and library subject divisions, where the architect can actively place the latent rule in alignment with the topology and exploit (or, with careful design, mitigate) the boundary cost.

The SR is one of several graph-cognitive models that could in principle ground a topology-to-behaviour prediction. What sets it apart in the present context is the cross-paradigm calibration of \(\eta\). The same parameter value (\(\eta = 0.80\)), the across-subject average over 518 button-press serial-reaction sequences of 1{,}500 trials each\cite{lynn2020human}, is used here without re-fitting. We emphasise what this does and does not buy. Fixing \(\eta\) in advance makes the location of the predicted cost falsifiable; it does not test whether \(\eta\) itself transfers, because on an eight-room graph with three distinct edge-surprisal values the behavioural predictions are nearly invariant to \(\eta\) (Supplementary Fig.~S16). The cognitively load-bearing element is graph topology with community structure, instantiated through a predictive map whose horizon is fixed in advance.

Two independently constructed motor covariates locate the cross-community cost in cognition rather than motor execution. The motor decomposition using the camera-derived search distance and the motor decomposition using the explicit furniture-interaction count both find a motor share statistically indistinguishable from zero. The habit-interference test on the same furniture-interaction covariate further shows that cross-wing fires in Structured involve fewer furniture interactions than within-wing fires, not more. The cost is in deliberation and selection at the boundary, not in motor error-and-correction. This null motor contribution, recovered consistently across two different measurement modalities and a third behavioural test, is a stronger basis for the cognitive interpretation than a single covariate could provide.

This work positions itself within neuroarchitecture's existing topological-cognition tradition. Space syntax\cite{hillier1984social, penn2003space, hillier2005network} has for four decades shown that graph descriptors of architectural space (integration, depth, visibility) predict pedestrian flows\cite{hillier2005network}, wayfinding performance\cite{peponis1990finding, haq2003just}, and hippocampal responses during navigation\cite{javadi2017hippocampal, howard2014hippocampus}. The wider neuroarchitecture literature has accumulated a rich descriptive phenomenology of how rooms, ceilings, and transitions affect attention, memory, and brain activity\cite{coburn2017buildings, vartanian2013impact, vartanian2015architectural, banaei2017walking, eberhard2009applying, choo2017neural, djebbara2019sensorimotor}. What has been missing is a primitive that closes the loop from a design document to a falsifiable cognitive prediction. Per-edge surprisal under an SR with calibrated \(\eta\) is one such primitive. It is computable from a CAD drawing in seconds, returns a number per doorway in interpretable units, and makes commitments that the data can fail to confirm. Recent large-scale work showing that the street-network entropy of the environment people grew up in predicts their later navigation ability, in roughly 400{,}000 participants from 38 countries\cite{coutrot2022entropy}, converges on the same conclusion at urban scale. The present work shows that the conversion from architectural graph to behavioural prediction can be made with no free parameter fit to the data and falsifiable at the room-by-room level, and that, in this building, the predicted cost appeared only when the building's contents followed a topology-aligned rule.

The framework is also a hypothesis at the neural level. The SR has been linked to hippocampal place-cell representations during constrained navigation\cite{stachenfeld2017hippocampus}, and the behavioural signatures we identify here are the kinds of effects an SR-style predictive map would be expected to produce if it were operating during free embodied exploration. A specific, falsifiable prediction follows: hippocampal-entorhinal activity during real-building wayfinding should track per-edge SR surprisal computed from the floor plan, and this tracking should be modulated by whether the building's latent design aligns with the topology. Behavioural validation is the necessary precondition for that neural search; the present results provide it.

\subsection*{Limitations and scope}

We test one graph topology (eight rooms, two four-room communities, two cross-edges) and one aligned rule. External validity across topologies is not established, and the central interpretive premise, that topology becomes behaviourally load-bearing only when the latent rule aligns with it, is a hypothesis this design cannot test directly: a test requires a misaligned rule on the same graph or a second topology. The SR itself predicts a positive surprisal cost in both conditions; the Unstructured facilitation on cross-wing fires is accounted for by room-by-room memorisation, a mechanism outside the SR. A follow-up experiment testing four additional topologies (varying community sizes, numbers of communities, and cross-link structure) is in development. The methodology is general (compute SR surprisal from any floor plan), but its applicability across topologies remains to be demonstrated empirically. Time-to-extinguish is a within-room search time measured after the transition is complete; its link to the transition surprisal that governs reaction times in sequence tasks is an assumption of the present analysis.

We import \(\eta = 0.80\) from prior high-power reaction-time work\cite{lynn2020human}, where it was the across-subject average, without re-fitting it in the present embodied-navigation paradigm. This reflects a commitment to cross-paradigm rigor. The same parameter value should apply across domains if topology is truly a universal design-level predictor. The present design cannot identify \(\eta\): the eight-room graph has only three distinct edge-surprisal values, the likelihood profile over \(\eta \in [\valEtaGridLo, \valEtaGridHi]\) is flat (total AIC range \valEtaAICRange{} units, with its minimum at a grid edge), and per-subject profiles are uninformative: for \valEtaNFlat{} of \valEtaNFittable{} participants the profile is exactly flat (they never reached a fire through a bridge, so only two surprisal values occur), and for every participant the 95\% profile-likelihood interval spans the entire search range, the largest per-subject change in negative log-likelihood across the grid being \valEtaMaxNllRange{} nats against the 1.92 needed to exclude any value (Supplementary Fig.~S16). Our findings are therefore compatible with \(\eta = 0.80\) by construction and neither confirm nor challenge its transfer. A paradigm with a richer graph, in which different \(\eta\) make different predictions, would be needed to test transfer positively.

The task was conducted in virtual reality with no signage, visual landmarks, social context, or competing spatial cues. This design isolates the contribution of graph topology and latent-design alignment, revealing what those structural factors can produce in the absence of competing signals. In real buildings with rich environmental information, the boundary cost may be modulated by signage, visual distinctiveness, or social routing. The interaction of graph-topological effects with these factors is a priority for follow-up research.

Several individual-differences moderators known to affect spatial cognition\cite{coutrot2018global, coutrot2022entropy, spiers2023explaining} were not measured here (e.g., navigation ability, age, gender, spatial anxiety). Their relationship to the cross-wing exploration measure that drives the within-community heterogeneity remains unknown. Wing exposure was itself condition-correlated (\valImbalancedUnstruc{} of the \valImbalancedN{} wing-imbalanced participants were Unstructured), and the camera streams of the two groups differ in the number of logging discontinuities (Supplementary Information), so motor covariates derived from the camera are the noisier of our two motor measures.

A near-term priority is testing whether the methodology generalises across topologies and task contexts. A medium-term priority is bridging VR and real buildings, testing whether the topology-to-learning mapping persists when environmental cues are present. One important application domain is design for cognitive vulnerability. Entorhinal grid-cell-like signalling and path integration are compromised early in Alzheimer's disease and in individuals at genetic risk\cite{kunz2015reduced, howett2019differentiation, coughlan2018spatial}, whereas implicit sequence learning is comparatively spared\cite{knopman1987implicit, kuzis1999explicit}. In principle, a building's floor-plan graph could be designed to place low-surprisal routes on paths residents must traverse daily (room-to-bathroom, dining, common area) while placing novel or visitor-facing zones across higher-surprisal community boundaries. This application is speculative and remains to be validated. Hospital-ward and museum-curation applications are similarly hypothesis-generating, not hypothesis-confirming. They represent the kinds of design problems that the present methodology makes quantitatively tractable, if further validation supports its ecological generality.

\section*{Methods}

\subsection*{Ethics statement}
The University of Kansas Institutional Review Board reviewed the study protocol and determined that it qualified as exempt human subjects research (protocol STUDY00152265). All participants provided oral informed consent before taking part. During a single laboratory session lasting approximately 30 minutes, participants completed a brief questionnaire and practiced navigating and interacting with objects in virtual reality. They then searched for fire extinguishers in a series of visually similar, interconnected rooms and used them to extinguish simulated fires when present. Depending on the experimental condition, extinguisher locations either followed a consistent spatial rule or varied randomly. Participants were not told how the locations were determined. After the task, participants completed a questionnaire about their experience and received compensation for their time.

\subsection*{Participants}
Thirty-six adult volunteers (recruited from the University of Kansas community) completed the experiment after providing oral informed consent (see Ethics statement). One participant (U8) was excluded because of a technical dropout (zero camera variance throughout the session and no recorded fire events, indicating headset disconnection), yielding an analytic sample of 35 participants (18 Structured, 17 Unstructured).

\subsection*{Apparatus and virtual environment}
The experiment was implemented in Unity (Unity Technologies, San Francisco, CA) and presented on a head-mounted virtual reality headset with handheld controllers. Before the main task, participants completed a short practice phase in a separate training room (Supplementary Fig.~S13a) to familiarise themselves with locomotion, extinguisher handling, and the on-floor navigation guide line. The virtual environment consisted of eight rooms arranged in a butterfly-shaped floor plan (Fig.~1a) with dimensions calibrated to natural human walking pace at room scale. Each room contained two pieces of furniture (a couch and a cabinet), one of which concealed a fire extinguisher (Supplementary Fig.~S13b,c). The room-to-room adjacency formed a 3-regular graph with 12 edges (Fig.~1b). Five within-wing edges connected rooms 1--4 (Wing A), five within-wing edges connected rooms 5--8 (Wing B), and two cross-wing edges connected R3-R6 and R4-R5.

\subsection*{Procedure and conditions}
Participants navigated the environment freely. Every five room visits, a fire ignited in the participant's current room. The participant searched for the extinguisher and used it on the fire. The dependent measure (time-to-extinguish, \(T\)) was the elapsed time from fire-onset to extinguisher-deployment. Sessions yielded an average of \valFiresMean{} fire events (range \valFiresMin--\valFiresMax; \valFiresRecorded{} recorded in total, \valWingNFires{} after censoring). In the Structured (C1) condition, the extinguisher was always located under the couch in Wing A rooms and inside the cabinet in Wing B rooms. In the Unstructured (C2) condition, the extinguisher's location (couch or cabinet) was randomised independently per room. Participants received no instruction about the placement rule. Random assignment to condition was performed at the participant level prior to data collection.

\subsection*{Data acquisition and pre-processing}
Three streams were logged per session. Camera position (Time, Position, sampled per-frame), room-entry events (Time, RoomNumber), and fire-extinguish events (Time, RoomNumber, Duration, FurnitureContainer). Logs were exported in a mix of three Excel formats (legacy BIFF .xls, SpreadsheetML XML disguised as .xls, and modern .xlsx). A universal parser handled all three. The time-to-extinguish for each fire was read from Column C of the Extinguishers sheet, which records the duration of each extinguish action directly. The immediately preceding room visited (used to compute per-edge surprisal) was read from Column A of the Rooms sheet, which records the chronological room-visit sequence per session. The room visited immediately before a fire is therefore the room-entry whose position in the room sequence precedes the fire's position by one. The resulting per-fire dataset has \valDirectEdgeFires{} direct-edge fires (i.e., transitions in which the previously visited room is directly graph-adjacent to the fire room) from \valDirectEdgeSubjects{} subjects with valid room-sequence and time-to-extinguish data. Fire events with extinguish times below 0.5 s or above 30 s were censored as either misclicks or extreme equipment-handling errors (one event across the full dataset met the 30-s criterion).

Two per-fire annotations exist only for the later-recorded sessions U\valAnnotFirstSubj--U\valAnnotLastSubj{} (\valNobjSubjects{} participants: \valAnnotNSubjStruc{} Structured, \valAnnotNSubjUnstruc{} Unstructured; the earlier sessions were logged by an earlier version of the recording subsystem). The object-fall flag marks fires on which the extinguisher was dropped; flagged fires (\valObjFallNFires{} annotated fires) added \valObjFallPenalty{} s (SE \valObjFallPenaltySE; mixed model with participant intercept) and occurred at comparable rates across conditions (Structured \valObjFallStrucPct\%, Unstructured \valObjFallUnstrucPct\%; fire-level \(\chi^2(1) = \valObjFallChi\), \(p = \valObjFallP\); participant-level Welch \(p = \valObjFallSubjP\)). As a proxy available for all sessions, fires exceeding 5 s were also compared (Structured \valEquipStrucPct\%, Unstructured \valEquipUnstrucPct\% of \valEquipNFires{} direct-edge fires; fire-level \(\chi^2(1) = \valEquipChi\), \(p = \valEquipP\); participant-level Welch \(p = \valEquipSubjP\)). The Number-of-Objects field, n\_obj, counts the furniture items the participant interacted with during each room visit. Annotation coverage is balanced across conditions, and the primary within-wing interaction replicates within the annotated and the unannotated sessions separately (Supplementary Information). It is used in the habit-interference test on the direct-edge boundary subset (\valNobjSubjects{} subjects, \valNobjFires{} annotated fires) and, on the broader annotated within-wing sample, in the motor decomposition (\valMotorNobjNSubj{} subjects, \valMotorNobjNFires{} fires; Table~S2).

\subsection*{Successor representation and surprisal}
Per-edge surprisal was computed at \(\eta = 0.80\) (the population mean from Lynn et al.\ 2020\cite{lynn2020human}) using \(\hat{P} = (1 - \eta) P (I - \eta P)^{-1}\), where \(P\) is the row-stochastic uniform transition matrix on the eight-room adjacency graph. Per-edge surprisal is \(s_{ij} = -\ln \hat{P}_{ij}\); for this 3-regular graph \(P\) is symmetric, so \(\hat{P}\) and \(s\) are exactly symmetric and the two directions of each doorway coincide. For irregular floor plans \(\hat{P}\) is not symmetric and the load map should use the surprisal of the direction actually traversed, \(-\ln \hat{P}_{ij}\) for entry into \(j\) from \(i\). Sensitivity was assessed by sweeping \(\eta \in [\valEtaGridLo, \valEtaGridHi]\) (Supplementary Fig.~S9).

\subsection*{Random graph ensemble}
To assess the eight-room graph's efficiency relative to comparable random graphs, we generated 5,000 connected 3-regular graphs with the pairing-based sampler of \texttt{networkx} (\texttt{random\_regular\_graph}\cite{newman2010networks, fosdick2018configuring}), which produces simple graphs but is not uniform over isomorphism classes, and computed \(D_{\mathrm{KL}}(P \parallel \hat{P})\) for each. The empirical graph's \(D_{\mathrm{KL}} = \valDklVR\) nats sat at the floor of this null distribution (null mean \valDklNullMean{} nats, \(z = \valDklZ\), Fig.~1c). Because only five connected 3-regular graphs exist on eight nodes, the null is discrete rather than continuous: it takes just five distinct \(D_{\mathrm{KL}}\) values (\valNullDklOne, \valNullDklTwo, \valNullDklThree, \valNullDklFour{} and \valNullDklFive{} nats). No sampled graph fell below the empirical value; \valNullPctIso\% of samples were isomorphic to it (\valNullPctIsoUniform\% would be expected under uniform sampling of labelled graphs) and the remaining \valNullPctAbove\% were higher. We therefore report the graph's position as the minimum of its structural class, established by enumeration, rather than as a sampled tail probability.

\subsection*{Architectural comparison corpus}
We additionally placed the eight-room graph in the context of real residential layouts using the RPLAN dataset\cite{wu2019rplan} in its Graph2Plan release\cite{hu2020graph2plan} (\(n = \valRplanNValidFmt\) plans with defined SR, after filtering plans with isolated rooms). For each plan we constructed the room-to-room adjacency from the \texttt{rEdge} list of that release (pairs of spatially adjacent rooms; door connectivity is not distinguished), computed \(\hat{P}\) at \(\eta = 0.80\), tabulated \(D_{\mathrm{KL}}(P \parallel \hat{P})\), and computed the Newman modularity \(Q\) of the best greedy partition\cite{newman2010networks} as the community-structure statistic. RPLAN is used here as an architectural-context reference, not as a null hypothesis. Full distributional summaries (median, IQR, room-count breakdowns, exemplar floor plans, and the sensitivity to \(\eta\)) appear in Supplementary Figs.~S1 and S2.

\subsection*{Statistical analysis}
The primary analytic model for the within-community accumulation was a linear mixed-effects regression of log time-to-extinguish on chronological trial, within-wing trial, condition, and the interaction between within-wing trial and condition, with random intercepts by subject.
\[
\log T_{ij} = \beta_0 + \beta_1\,\mathrm{trial}_{ij} + \beta_2\,\mathrm{wt}_{ij} + \beta_3\,\mathrm{cond}_i + \beta_4\,(\mathrm{wt}_{ij} \times \mathrm{cond}_i) + u_i + \epsilon_{ij},
\]
where trial is chronological fire number, wt is within-wing trial number, cond is condition (Unstructured \(= 0\), Structured \(= 1\)), \(u_i \sim \mathcal{N}(0, \sigma_u^2)\) and \(\epsilon_{ij} \sim \mathcal{N}(0, \sigma^2)\). Every subsequent mixed model retains the by-subject random intercept, is estimated on log time-to-extinguish, and modifies only the fixed-effect structure of the model above, fit on the analysis sample appropriate to its predictor. \emph{Curvature:} a quadratic term and its condition interaction were added, giving fixed effects \(\mathrm{trial} + \mathrm{wt} + \mathrm{wt}^2 + \mathrm{cond} + (\mathrm{wt} \times \mathrm{cond}) + (\mathrm{wt}^2 \times \mathrm{cond})\); the reported curvature effect is the \(\mathrm{wt}^2\)-by-condition coefficient. \emph{Switch cost:} fixed effects \(\mathrm{wt} + \mathrm{is\_switch} + \mathrm{cond} + (\mathrm{is\_switch} \times \mathrm{cond})\), where is\_switch indicates that the current fire lies in a different wing from the preceding fire; this model carries within-wing trial, but not chronological trial, as its practice covariate, because the switch contrast is defined at the fire-pair level, for which within-wing accumulation rather than absolute session position is the relevant nuisance. \emph{Doorway boundary cost:} fixed effects \(\mathrm{cross} + \mathrm{cond} + (\mathrm{cross} \times \mathrm{cond}) + \mathrm{C(fire\_room)}\), fit on the boundary-room subsample (direct-edge fires with fire room in \(\{R3, R4, R5, R6\}\)), where cross indicates entry via a cross-wing edge and \(\mathrm{C(fire\_room)}\) is a fixed effect for the fire room, so the cost is estimated within room rather than across rooms. \emph{Continuous surprisal:} a trial-level variant replaces the binary cross indicator with standardised per-fire SR surprisal \(-\ln \hat{P}_{ij}\), giving fixed effects \(\mathrm{wt} + \mathrm{surprisal} + \mathrm{cond} + (\mathrm{surprisal} \times \mathrm{cond})\) on the \valEtaNFires{} direct-edge fires with a defined within-wing index; its condition interaction is the quantity swept across \(\eta \in [\valEtaGridLo, \valEtaGridHi]\) in Supplementary Fig.~S9, and the same model's maximum-likelihood fit provides the \(\eta\) profile of Supplementary Fig.~S16. \emph{Room-controlled slopes:} to confirm that the trial-level surprisal--time relationship is not driven by which rooms are visited, the model \(\mathrm{cross} + \mathrm{C(fire\_room)}\) (no condition interaction) was fit separately within each condition.

We tested all main-effect LMMs under three specifications of the random-effects structure. Random-intercept-only (LMM-RI), random-intercept-plus-random-slope on the predictor of interest (LMM-RS, recommended by Barr et al.\ 2013\cite{barr2013random} as more conservative), and generalised estimating equations with an exchangeable working correlation structure (GEE). Mixed-model \(p\)-values are Wald \(z\)-tests as implemented in \texttt{statsmodels}; all tests are two-sided unless stated. We additionally tested the primary wing-trial-by-condition and switch-by-condition interactions using subject-label permutation tests (2,000 permutations of the condition label across participants, preserving within-subject data structure, under the same model specification as the parametric test; two-tailed \(p = (k+1)/(N+1)\)\cite{phipson2010permutation}, where \(k\) is the number of permuted statistics at least as extreme as the observed one). Full coefficients across specifications appear in Supplementary Table~S1.

For the wing-trial-by-condition interaction, the effect was robust across all specifications (\(\beta = \valWingBetaMain\), \(p = \valWingPMain\) under LMM-RI, \(\beta = \valWingBetaRS\), \(p = \valWingPRS\) under LMM-RS, \(\beta = \valWingBetaGEE\), \(p = \valWingPGEE\) under GEE, \(\beta = \valWingBetaOLS\), \(p = \valWingPOLS\) under cluster-robust OLS, \(p_{\mathrm{perm}} = \valWingPperm\)). For the switch-by-condition interaction, the effect was consistent across the parametric family (\(\beta = \valSwitchBetaMain\), \(p = \valSwitchPMain\) under LMM-RI, see Supplementary Table~S1 for the other specifications) and survives the subject-label permutation test (\(p_{\mathrm{perm}} = \valSwitchPperm\), two-tailed). For the doorway-level cross-wing-by-condition interaction within the boundary-room-only sample, the effect was \(\beta = \valBdyBeta\), \(p = \valBdyP\).

\paragraph{Random-effects structure.} Following Barr et al.\cite{barr2013random}, we tested the maximal RE structure conceptually motivated by the design. The random-intercept-only and random-intercept-plus-slope specifications give consistent inferential conclusions for both the wing-trial-by-condition and the switch-by-condition interactions. We report the random-intercept-only fit as the primary estimate and the maximal random-effects fit, which Barr et al.\ recommend because intercept-only models can be anti-conservative, as the confirmatory test; prior graph-learning reaction-time studies likewise used by-participant random slopes\cite{lynn2020human, kahn2025trial}. Diagnostics for the primary model (residuals vs.\ fitted, QQ plot, per-subject BLUPs) appear in Supplementary Fig.~S14.

\paragraph{Counterbalancing audit.} Condition assignment was strictly counterbalanced by alternating subject ID (odd-numbered IDs assigned to Structured, even-numbered to Unstructured), yielding 18 Structured and 17 Unstructured participants after exclusion of one subject with technical dropout (U8). The first wing entered at trial 1 was balanced across conditions (\valTrialOneAStruc{}A/\valTrialOneBStruc{}B Structured, \valTrialOneAUnstruc{}A/\valTrialOneBUnstruc{}B Unstructured, \(\chi^2 = \valWingTrialOneChi\), \(p = \valWingTrialOneP\)), as was the temporal collection order (mean subject ID \valSubjIdStruc{} Structured vs.\ \valSubjIdUnstruc{} Unstructured, \(t = \valCollectOrderT\), \(p = \valCollectOrderP\)). The within-wing-trial-by-condition interaction was driven by both wings symmetrically (per-room learning slopes negative in all 8 rooms in Structured, and a joint model attributing the learning to the wing level, \(\beta_{\mathrm{wing}} = \valJointWingBeta\), \(p = \valJointWingP\), with no significant additional room-level component, \(\beta_{\mathrm{room}} = \valJointRoomBeta\), \(p = \valJointRoomP\); Supplementary Fig.~S15), confirming a wing-level rather than room-specific effect.

\subsection*{Mean first-passage time}
For target set \(S\) (the four rooms in the opposite wing), the mean first-passage time from non-target node \(i\) was computed by solving the linear system \((I - Q) h = \mathbf{1}\), where \(Q\) is the sub-stochastic transition matrix on non-target nodes and \(h\) is the vector of expected hitting times\cite{noh2004random, newman2010networks}. The chance level for ``next fire in the same wing'' is the five-step same-wing probability of the uniform random walk, \(\frac{1}{8}\sum_i \sum_{j \in \mathrm{wing}(i)} (P^5)_{ij} = \valSameWingRW\), because fires ignite every five room visits.

\subsection*{Individual-differences and exploration analysis}
Per-subject within-wing learning slopes were computed via ordinary least-squares linear regression of \(\log T\) on within-wing trial count for each subject independently. Cross-wing fire-pair transition count was computed as the number of fire-to-fire instances where the wing of the current fire differed from the wing of the previous fire, within each subject. Pearson correlation was computed between cross-wing transition count and within-wing slope across the full sample and within each condition separately. For subgroup analysis in the Structured group, the median within-wing slope was used to classify subjects as fast (slope less than median) versus slow learners. The cross-wing transition difference was tested by independent-samples \(t\)-test (two-tailed, Welch).

\subsection*{Habit-interference test}
For the subset of sessions with the n\_obj annotation (\valNobjSubjects{} subjects, \valNobjStrucFires{} Structured fires), the habit-interference hypothesis was tested in two ways. First, by comparing mean n\_obj between cross-wing and within-wing fires within each condition using the Mann-Whitney test, and by fitting the mixed model \(\log(T) \sim \mathrm{cross} + \mathrm{n\_obj} + (1 \mid \mathrm{subject})\) to check whether the cross-wing effect survives controlling for furniture-interaction count. Second, by ordering each subject's cross-wing fires by within-session occurrence and fitting \(\log(T) \sim \mathrm{bridge\_k} + (1 \mid \mathrm{subject})\) within each condition, then testing the bridge\_k-by-condition interaction.

\subsection*{Motor decomposition}
To decompose motor and cognitive contributions to the cross-condition effect, two independent per-fire motor covariates were used. The first, camera-derived search-path length, was extracted from the position stream as the cumulative metric distance travelled within each fire's search window. The second is the n\_obj count described above. For each covariate, a base within-wing-by-condition LMM was compared to a covariate-augmented model. The proportional reduction in the within-wing-by-condition coefficient quantifies the motor-driven portion of the cross-condition difference, with 95\% confidence intervals obtained by a cluster bootstrap resampling subjects. A diagnostic note in the Supplementary Information documents an internal-ordering artefact in one subject's camera trace and confirms that excluding that subject does not materially change the camera-covariate estimate.

\subsection*{Edge-level cognitive load map}
For each undirected room-to-room edge with at least three observations across the dataset (12 edges), we computed the empirical median time-to-extinguish on transitions across that edge, separately within each condition. Per-condition Spearman correlations between edge surprisal and empirical median edge time are \(r_s = \valPerEdgeStrucRs\) (\(n = 12\), Structured) and \(r_s = \valPerEdgeUnstrucRs\) (\(n = 12\), Unstructured). The surprisal matrix contains exact ties that follow from the graph's symmetry (the two cross-wing bridges are related by the automorphism that exchanges the wings, so their surprisal is identical). Floating-point error in the matrix inversion breaks these ties at the \(10^{-16}\) level, and different linear-algebra backends break them differently, which changes the ranks that a Spearman correlation depends on. We therefore snap surprisal values that agree to within \(10^{-9}\) onto a single value before ranking. The three distinct edge-surprisal values are separated by more than \(0.1\) nats, so this cannot merge values that genuinely differ. All rank-free quantities reported here (\(D_{\mathrm{KL}}\), mean surprisal, every mixed-model coefficient) are unaffected. The per-edge analysis is reported as a design-time visualisation. The aggregate inferential weight rests on the per-fire mixed-model results reported above.

\section*{Data availability}
The de-identified, analysis-ready behavioural data supporting the findings of this study (per-fire and per-visit tables for all 35 analysed participants, the cached permutation and random-graph null distributions, and the derived intermediate files from which every reported value is computed) are available at \url{https://github.com/aashourv/VR_Dastmalchi}. The architectural comparison corpus is the third-party RPLAN dataset\cite{wu2019rplan}, which is available from its authors under their data-use agreement; the derived floor-plan statistics used in this study and the four exemplar plans shown in Supplementary Fig.~S1 are included in the repository.

\section*{Code availability}
All code needed to reproduce every number and figure reported in the paper and the Supplementary Information is available at \url{https://github.com/aashourv/VR_Dastmalchi}. This includes the analysis pipeline, the single-source values generator, the successor-representation agent simulation, the figure-generation scripts, a coherence check that verifies the figures against the generated values, and a step-by-step reproduction notebook that runs in Google Colab (Python 3.12; dependencies are listed in \texttt{requirements.txt}).

\section*{Acknowledgments}
This study was supported through the General Research Fund by the School of Architecture \& Design and the Office of Research at the University of Kansas. We thank members of the Computational Neurocognition Laboratory at the University of Kansas for assistance with data collection, and our colleagues for valuable discussions throughout the development of this work.

\section*{Author contributions}
M.R.D. designed and implemented the virtual reality environment, supervised data collection, and contributed to manuscript writing and revision. A.G. contributed to the architectural design and implementation of the virtual environment, helped with data collection, and contributed to manuscript writing. C.W.L. contributed the theoretical framework underlying the analyses, advised on the successor-representation modelling, and contributed to manuscript writing and revision. A.A. conceived the study, designed the analytic approach, analysed the data, and wrote the manuscript.

\section*{Competing interests}
The authors declare no competing interests.

\section*{Use of artificial intelligence}
Claude (Anthropic) was used to implement and generate the analysis code and pipeline for this study, including the single-source values system that supplies every reported number, the statistical analyses and the figures, and to assist in reviewing and auditing the manuscript and in polishing grammar and writing. The authors verified all code, analyses, numbers and text produced with this assistance and take full responsibility for the content of the manuscript.

\bibliographystyle{unsrt}
\bibliography{references}

\section*{Figures}

\begin{figure}[h!]
\centering
\includegraphics[width=\linewidth]{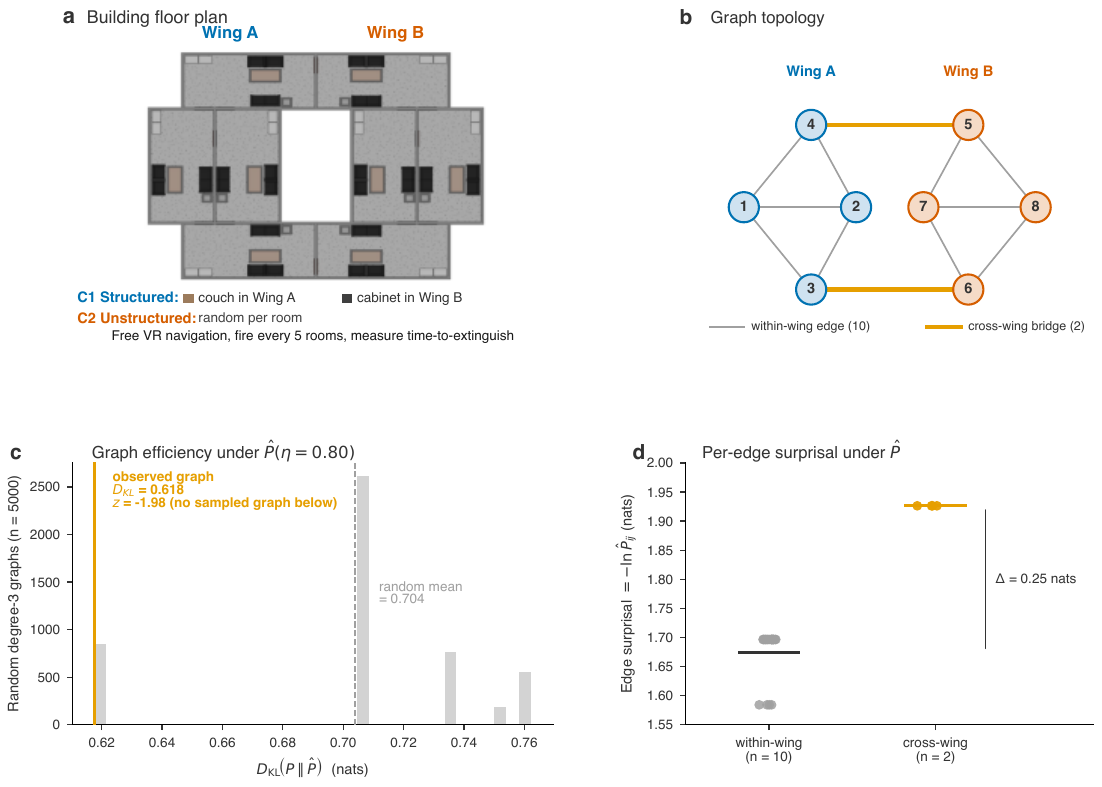}
\caption{\textbf{Task design and graph topology.} \textbf{a}, Eight-room VR environment. In condition C1 (Structured), the fire extinguisher was always under the couch in Wing A (rooms 1--4) and always in the cabinet in Wing B (rooms 5--8). In condition C2 (Unstructured), extinguisher placement was randomised independently per room. Fires ignited every 5 room visits. \textbf{b}, Adjacency graph. All eight nodes have degree 3, ten edges are within-wing (grey) and only two edges (R3--R6, R4--R5, gold) bridge across wings. \textbf{c}, Distribution of \(D_{\mathrm{KL}}(P \parallel \hat{P})\) over 5,000 random degree-3 graphs at \(\eta = 0.80\). The observed graph (gold line, \(D_{\mathrm{KL}} = \valDklVR\) nats) sits at the floor of the null distribution (null mean \valDklNullMean{} nats, \(z = \valDklZ\)); the null is discrete because only five connected 3-regular graphs exist on eight nodes, and no sampled graph falls below the observed value. This indicates an unusually efficient substrate for SR-based learning. \textbf{d}, Per-edge surprisal \(-\ln \hat{P}_{ij}\) under the SR. Cross-wing edges carry \(\valSurpBoundaryCost\) nats higher surprisal than within-wing edges purely from graph topology.}
\end{figure}

\begin{figure}[h!]
\centering
\includegraphics[width=\linewidth]{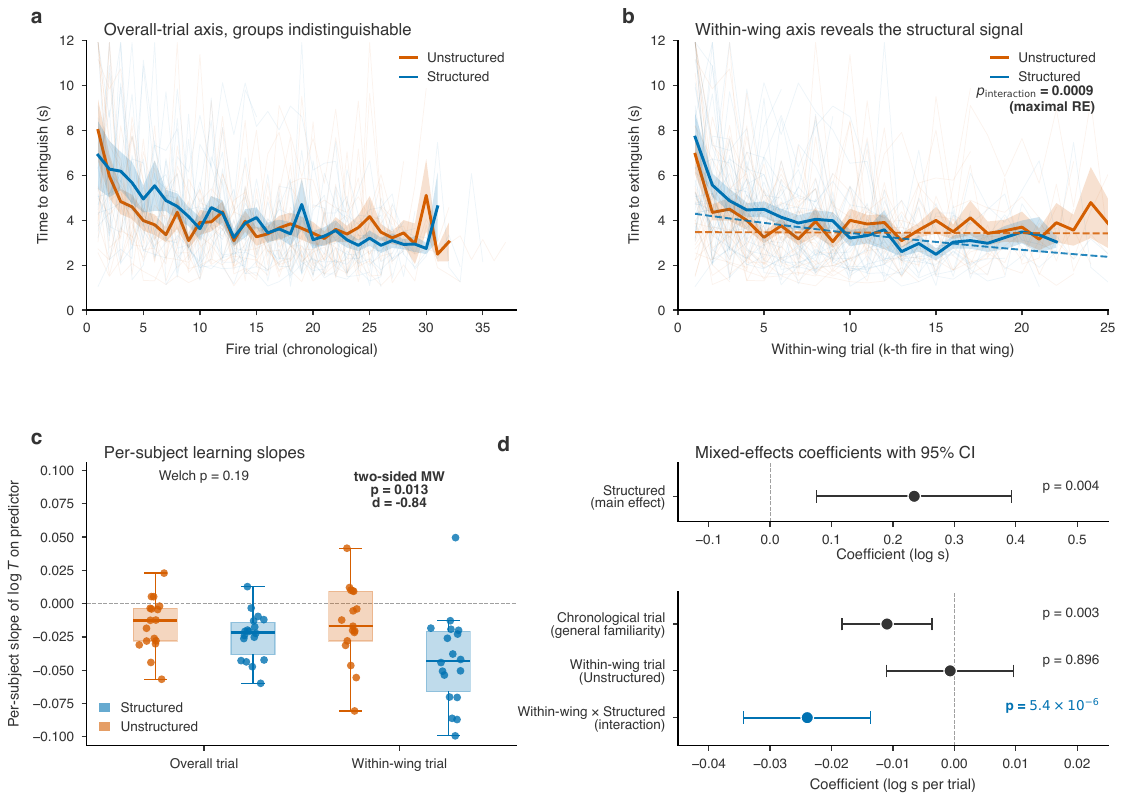}
\caption{\textbf{Within-community accumulation under the structural rule.} \textbf{a}, Time-to-extinguish vs.\ chronological fire trial. Thin lines, individual participants. Thick lines, group means. Shaded bands, \(\pm 1\) SEM. The two groups are statistically indistinguishable on this axis (per-subject slope difference Welch \(p = \valWelchChronoP\)). \textbf{b}, Same data re-indexed by within-wing trial. Dashed lines, LMM fixed-effect predictions. The condition-by-within-wing-trial interaction is highly significant and survives the stricter maximal-random-effects specification (\(p = \valWingPRS\), Supplementary Table~S1). \textbf{c}, Per-subject log-linear slopes computed against the two predictor axes. Between-group difference on the wing-trial axis reaches Cohen's \(d = \valWingCohenD\) (Mann--Whitney \(p = \valWingMWP\)). \textbf{d}, Forest plot of mixed-effects coefficients with 95\% CI. \(N = \valWingNFires\) censored fire events from 35 subjects.}
\end{figure}

\begin{figure}[h!]
\centering
\includegraphics[width=\linewidth]{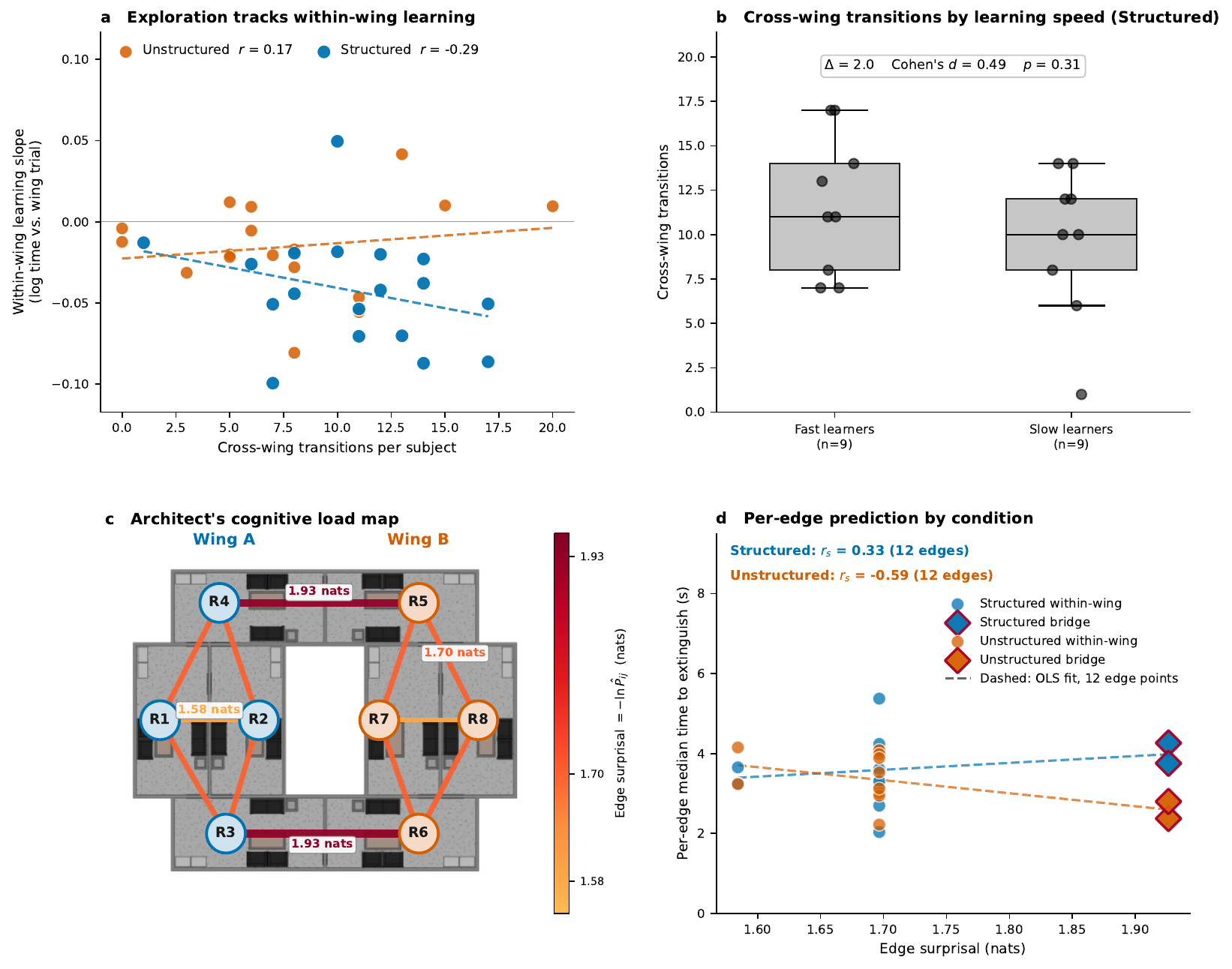}
\caption{\textbf{Individual differences and the architectural cognitive load map.} \textbf{a}, Per-subject within-wing learning slope vs.\ cross-wing fire-pair transition count. Within Structured, more cross-wing exploration tracks faster within-wing learning. Within Unstructured, cross-wing exploration is uninformative. \textbf{b}, Cross-wing transition count for fast vs.\ slow within-wing learners (median split within Structured). \textbf{c}, Architectural cognitive load map. Per-edge surprisal computed from the floor-plan graph at \(\eta = 0.80\), overlaid on the canonical eight-room layout. Within-wing edges (gold) carry surprisal of approximately \valSurpWithinLo--\valSurpWithinHi{} nats. The two cross-wing bridges R3--R6 and R4--R5 (deep red) carry approximately \valSurpCrossShort{} nats. \textbf{d}, Per-edge median time-to-extinguish vs.\ edge surprisal, by condition. Diamonds mark the two cross-wing bridges. The contrast in the per-condition slopes reflects the doorway-level boundary cost in Structured and per-room variance in Unstructured.}
\end{figure}

\begin{figure}[h!]
\centering
\includegraphics[width=\linewidth]{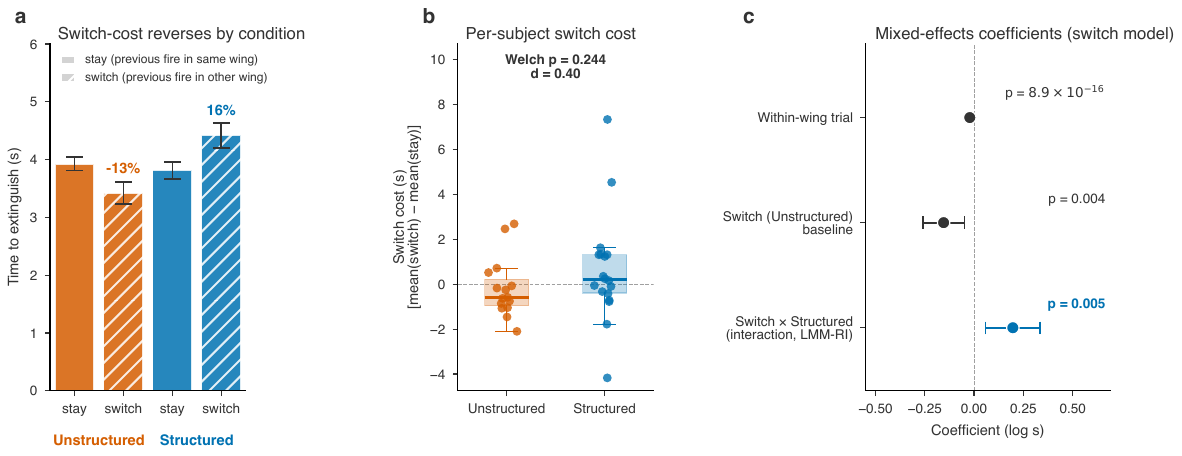}
\caption{\textbf{Cross-community transitions cost time only in the Structured group.} \textbf{a}, Mean time-to-extinguish on stay (solid) vs.\ switch (hatched) fires, grouped by condition (orange, Unstructured; blue, Structured; \(N = \valSwitchNFires\) fires from 35 subjects). Bars show group means, error bars show \(\pm 1\) SEM. The direction of the switch-cost reverses between groups (Structured \valSwitchStrucPct\%, Unstructured \valSwitchUnstrucPct\%). \textbf{b}, Per-subject switch costs (mean(switch) - mean(stay)). Cohen's \(d = \valSwitchCohenD\) between groups. \textbf{c}, Forest plot of LMM coefficients with 95\% CI. The switch-by-condition interaction is directionally consistent across all four parametric specifications tested (\(\beta = \valSwitchBetaMain\), \(p = \valSwitchPMain\) under the primary LMM-RI, Supplementary Table~S1; \(p_{\mathrm{perm}} = \valSwitchPperm\)).}
\end{figure}

\begin{figure}[h!]
\centering
\includegraphics[width=\linewidth]{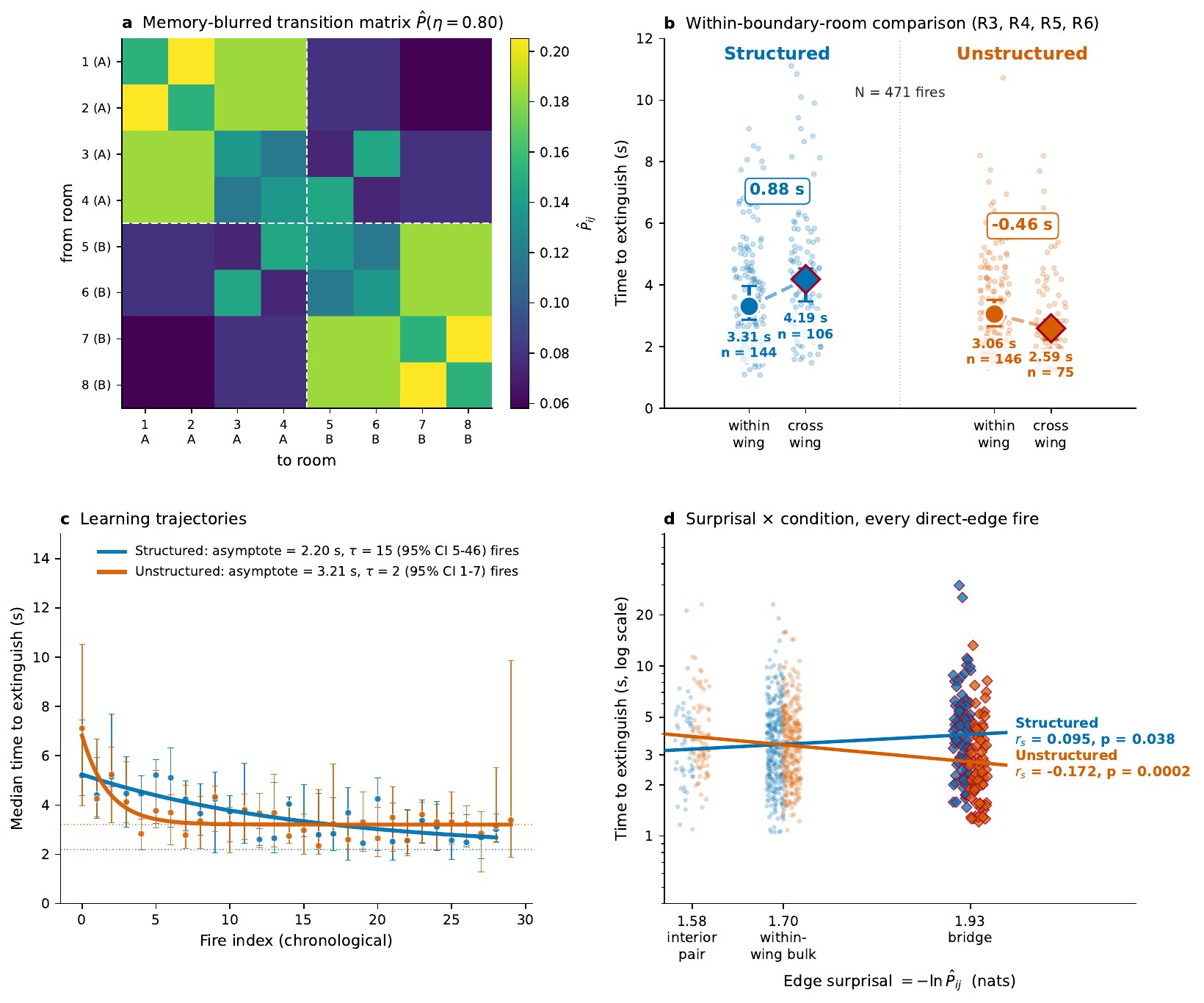}
\caption{\textbf{The boundary cost at the doorway level.} \textbf{a}, Memory-blurred transition matrix \(\hat{P}(\eta = 0.80)\). Row \(i\), column \(j\) equals the expected probability of transition to room \(j\) given current room \(i\), integrated forward in time with discount \(\eta\). White dashed lines partition the wings. \textbf{b}, Within-boundary-room comparison. Fires reached via cross-wing edges (diamond) vs.\ fires reached via within-wing edges (circle), in each condition, restricted to fire-room in \(\{R3, R4, R5, R6\}\) (\(N = \valBdyNFires\) fires). Structured shows a \valBdyStrucCost{} s boundary cost (Mann-Whitney \(p = \valBdyMWP\)). Unstructured shows a smaller \(\valBdyUnstrucCost\) s difference. Cross-wing-by-condition interaction in the mixed model with room fixed effect, \(\beta = \valBdyBeta\), \(p = \valBdyP\). \textbf{c}, Learning trajectories. Median time-to-extinguish per chronological direct-edge fire index, with three-parameter exponential fits. Structured declines gradually (\(\tau = \valTauStruc\) fires, 95\% CI [\valTauStrucCIlo, \valTauStrucCIhi], asymptote \valAsymptoteStruc{} s); Unstructured adapts within a few fires (\(\tau = \valTauUnstruc\) fires, asymptote \valAsymptoteUnstruc{} s). The difference in asymptotes has a bootstrap 95\% CI of [\valAsymptoteDiffCIlo, \valAsymptoteDiffCIhi] s. \textbf{d}, Per-condition surprisal-vs-time scatter for every direct-edge fire. Diamonds mark cross-wing entries. Structured shows a positive trial-level slope (\(r_s = \valSurpTimeStrucRs\), \(p = \valSurpTimeStrucP\)). Unstructured shows a negative slope (\(r_s = \valSurpTimeUnstrucRs\), \(p = \valSurpTimeUnstrucP\)) that is driven by per-room learning and resolves under the room-controlled model in panel b.}
\end{figure}

\begin{figure}[h!]
\centering
\includegraphics[width=\linewidth]{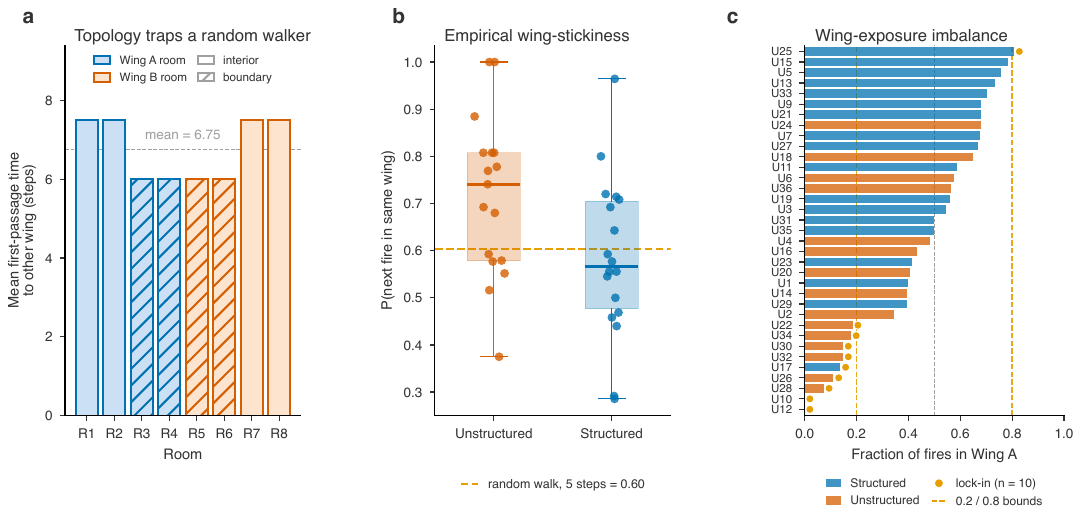}
\caption{\textbf{Graph topology naturally constrains exploration.} \textbf{a}, Mean first-passage time from each room to the other wing under a uniform random walk on the graph (pale blue, Wing A rooms; pale orange, Wing B rooms). Boundary rooms (hatched) have shorter expected escape times, graph-wide mean = \valMfptMean{} steps. \textbf{b}, Empirical probability that the next fire occurs in the same wing as the previous one, by participant. The gold dashed line is the five-step same-wing probability of a uniform random walk on the graph (\valSameWingRW; fires ignite every five room visits). Structured participants sit at this baseline and Unstructured participants above it (Welch \(t = \valSameWingT\), \(p = \valSameWingP\) between groups). \textbf{c}, Per-subject fraction of fires in Wing A. Subjects with extreme imbalance (gold markers; dashed lines at 0.2 and 0.8) showed wing-lock with less than 20\% or more than 80\% of fires in one wing (\valImbalancedN{} subjects, \valImbalancedUnstruc{} Unstructured), and two never had a fire in Wing A at all. The natural mixing time of the graph is long enough that lock-in is a non-negligible occurrence in free navigation.}
\end{figure}

\clearpage
\setcounter{figure}{0}\setcounter{table}{0}\setcounter{section}{0}
\renewcommand{\thefigure}{S\arabic{figure}}
\renewcommand{\thetable}{S\arabic{table}}
\renewcommand{\thesection}{S\arabic{section}}
\begin{center}
{\Large\bfseries Supplementary Information}\\[0.4em]
{\large The brain learns building topology before it knows the building}
\end{center}

\section{Extended methods}

\subsection{Pre-processing pipeline}
Per-subject session logs were exported by the Unity recording subsystem in three Excel formats. Legacy BIFF \texttt{.xls} files (handled by \texttt{xlrd}), SpreadsheetML XML files mis-labelled with the \texttt{.xls} extension (handled by direct XML parsing), and modern \texttt{.xlsx} files (handled by \texttt{openpyxl}). A universal parser detected file format via magic-byte inspection and dispatched to the appropriate reader. For each session, three streams were extracted. Per-frame camera position with timestamp, room-entry events, and fire-extinguish events. The fire-extinguish events constitute the primary behavioural data analysed in the main text. Camera traces were used to derive auxiliary motor covariates (path length, speed, tortuosity) and to validate the room-to-room adjacency graph via spatial clustering of position samples (Section~\ref{sec:rooms}).

\subsection{Time-to-extinguish and the per-edge predictor}
The time-to-extinguish (\(T\)) for each fire was read from Column C of the Extinguishers sheet, which records the duration of each extinguish action directly. The immediately preceding room visited (used to compute per-edge surprisal) was read from Column A of the Rooms sheet, which records the chronological room-visit sequence per session. The room visited immediately before a fire is the room-entry whose position in the room sequence precedes the fire's position by one. The resulting per-fire dataset has \valDirectEdgeFires{} direct-edge fires from \valDirectEdgeSubjects{} subjects with valid room-sequence and time-to-extinguish data, with both wings represented. Fire events with extinguish times below 0.5\,s or above 30\,s were censored as either misclicks or extreme equipment-handling errors. One event across the full dataset met the 30-s criterion.

\subsection{Room-to-graph mapping validation}\label{sec:rooms}
We validated the empirical room-adjacency by clustering the camera-position samples from all sessions in 2D space \((x, z)\). Eight clusters emerged, each centred on the geometric centre of one of the eight rooms in the floor plan. The room-number labels in the room-entry log were checked for consistency against this clustering. The centroid of all camera samples within room~\(k\) (per the log) corresponded uniquely to one of the eight spatial clusters in 100\% of cases. The room-pair connectivity (which two rooms are adjacent through a doorway) was confirmed by inspecting the floor-plan schematic provided to participants in the briefing materials. The clustering step is reproduced by \texttt{scripts/validate\_room\_clusters.py}: sweeping the cluster count, the silhouette score peaks at \(k = 8\) (\valRoomClusterSilhouette), and the eight centroids are well separated (minimum pairwise distance \valRoomClusterMinDist\,m) and partition into two four-room wings, matching the environment graph. Supplying the raw room-entry log to the same script reproduces the per-room label-to-cluster mapping.

\subsection{Statistical software}
All analyses were performed in Python 3.12 using \texttt{statsmodels} (LMM, OLS), \texttt{scipy.stats} (\(t\)-tests, Mann--Whitney, Welch corrections), \texttt{pandas} (data manipulation), and \texttt{numpy} (numerical operations including the SR computation, MFPT linear systems, and configuration-model graph generation). Figures were rendered in \texttt{matplotlib} 3.8.

\subsection{Successor-representation computation details}
For an undirected graph with adjacency matrix \(A\) and uniform random-walk transition matrix \(P_{ij} = A_{ij}/\sum_k A_{ik}\), the SR matrix at memory parameter \(\eta\) is
\[
\hat{P}(\eta) = (1-\eta) \, P \, (I - \eta P)^{-1}.
\]
For our \(8 \times 8\) graph, this matrix inversion is exact and computationally trivial. The stationary distribution is \(\pi_i = k_i / (2|E|)\) where \(k_i\) is the degree of node \(i\) and \(|E| = 12\) is the edge count. Because all nodes have degree 3, \(\pi_i = 1/8\) for all \(i\). The Kullback--Leibler divergence reported in the main text used this uniform stationary distribution.

\subsection{Random 3-regular graphs}
Random connected 3-regular graphs on \(n = 8\) nodes were generated with the pairing-based sampler of \texttt{networkx} (\texttt{random\_regular\_graph}\cite{newman2010networks, fosdick2018configuring}; \texttt{scripts/build\_random\_null.py}), rejecting disconnected graphs, until 5,000 graphs were obtained. The sampler returns simple graphs but is not uniform over isomorphism classes: \valNullPctIso\% of the sample is isomorphic to the VR graph, against \valNullPctIsoUniform\% expected under uniform sampling of labelled connected cubic graphs. Because exactly five connected 3-regular graphs exist on eight nodes (with \(D_{\mathrm{KL}}\) = \valNullDklOne, \valNullDklTwo, \valNullDklThree, \valNullDklFour{} and \valNullDklFive{} nats; the two largest belong to the cube \(Q_3\) and the Wagner graph), the sampled distribution in main-text Fig.~1c is a descriptive illustration and the exhaustive statement, that the VR graph is the minimum of its class, is the inferential one.

\subsection{Architect's cognitive map: \texorpdfstring{$D_{\mathrm{KL}}$}{D\_KL} across real residential floor plans (Supplementary Fig.~S1)}\label{sec:rplan}
To place the eight-room VR graph in the context of actual built environments, we computed the same \(D_{\mathrm{KL}}(P \parallel \hat{P})\) statistic across every plan in the RPLAN dataset of Wu et al.\cite{wu2019rplan} (SIGGRAPH Asia 2019). RPLAN is a corpus of \valRplanN{} densely annotated residential floor plans from the Asian real-estate market. We used the Graph2Plan release of the corpus\cite{hu2020graph2plan}, which supplies for each plan the room polygons, room-type labels, the front-door position and a room-adjacency list (the \texttt{rEdge} field: pairs of spatially adjacent rooms with a relative-position label; door connectivity is not distinguished from wall adjacency). We restricted analysis to the subset whose adjacency graph admits a defined SR (no isolated rooms; matrix inversion well-conditioned), yielding \(n = \valRplanNValidFmt\) plans across 4--8 rooms. For each plan, the room-to-room adjacency was encoded as a binary symmetric matrix \(A\); the random-walk transition matrix \(P = D^{-1}A\) and the SR-blurred predictive map \(\hat{P} = (1-\eta)\, P (I - \eta P)^{-1}\) were computed at \(\eta = 0.80\) (identical to the SR convention used throughout the present manuscript); and the stationary-weighted Kullback--Leibler divergence \(D_{\mathrm{KL}}(P \parallel \hat{P}) = \sum_i \pi_i \sum_j P_{ij} \log(P_{ij}/\hat{P}_{ij})\) was tabulated. Code: \texttt{scripts/rplan\_pipeline.py} and \texttt{scripts/build\_fig\_s1\_rplan.py}; pre-computed grid in \texttt{data/rplan/rplan\_dkl\_full.npz}. The community-structure statistic, Newman modularity \(Q\) of the best greedy partition, is computed for every plan by \texttt{scripts/rplan\_modularity.py} (\texttt{data/rplan/rplan\_modularity.npz}).

Across the corpus the empirical median is \(D_{\mathrm{KL}} = \valRplanMedian\) (IQR \([\valRplanIQRlo, \valRplanIQRhi]\)) at \(\eta = 0.80\), with the distribution rising monotonically with room count (medians \(\valRplanMedRFour, \valRplanMedRFive, \valRplanMedRSix, \valRplanMedRSeven, \valRplanMedREight\) for 4--8 room plans respectively; Fig.~S1b). Our VR graph (\(D_{\mathrm{KL}} = \valDklVR\), 8 rooms) sits at the \valRplanPct\% mark of the RPLAN distribution (only \valRplanEightRoomAbove{} of the \valRplanEightRoomTotal{} 8-room plans match or exceed it). Two cautions apply to reading this percentile. First, \(D_{\mathrm{KL}}(P \parallel \hat{P})\) measures how much of the one-step transition structure the memory-blurred learner loses, so a high percentile means that the SR blur is less faithful on the VR graph than on a typical apartment, not that the VR graph is more learnable than real buildings; within its own degree class the VR graph is the \emph{most} learnable member (main text). Second, \(D_{\mathrm{KL}}\) is not a community-structure index: among 8-room plans it tracks edge count closely (fewer, more regular edges give higher \(D_{\mathrm{KL}}\)), a barbell of two cliques has low \(D_{\mathrm{KL}}\) and a star has high \(D_{\mathrm{KL}}\). The community-structure comparison therefore uses Newman modularity. The wing partition of the VR graph has \(Q = \valRplanQVR\); the RPLAN median is \valRplanQMedian{} (\valRplanQMedianEight{} among 8-room plans), and the VR value exceeds \valRplanQPct\% of all plans and \valRplanQPctEight\% of 8-room plans (\valRplanQEightAbove{} of \valRplanEightRoomTotal{} reach it). That the VR graph is more strongly community-structured than nearly any residential plan in the corpus is a design choice, not a happenstance: the wing topology with exactly two bridge edges is what makes the community-aligned learning signal observable on a feasible experimental timescale. The four exemplar plans in Fig.~S1c--f (\(D_{\mathrm{KL}} = \valExemplarDklC, \valExemplarDklD, \valExemplarDklE, \valExemplarDklF\), spanning the bulk of the \(D_{\mathrm{KL}}\) distribution) illustrate typical residential graphs: a central living room or corridor connects most rooms directly, so no balanced two-community partition with few bridges exists. Sensitivity of this characterisation to the SR memory parameter \(\eta\) is documented in Supplementary Fig.~S2.

\section{Supplementary results}

\subsection{Sensitivity of the RPLAN benchmark to \texorpdfstring{$\eta$}{eta} (Supplementary Fig.~S2)}
The architect's-map characterisation in Supplementary Fig.~S1 is computed at the cross-paradigm prior \(\eta = 0.80\)\cite{lynn2020human}, matching the SR convention used throughout the manuscript. We tested the sensitivity of the RPLAN comparison to that choice by recomputing \(D_{\mathrm{KL}}(P \parallel \hat{P})\) for every plan at six values of \(\eta \in \{0.50, 0.60, 0.70, 0.80, 0.90, 0.95\}\) (Supplementary Fig.~S2). Three features are robust across the range. First, the corpus-wide \(D_{\mathrm{KL}}\) distribution shifts upward monotonically with \(\eta\) (median rising from \valRplanMedEtaLo{} at \(\eta = 0.50\) to \valRplanMedEtaHi{} at \(\eta = 0.95\), Fig.~S2a,b), because larger \(\eta\) extends the SR's predictive horizon and amplifies the divergence between the immediate-step transition \(P\) and its memory-blurred image \(\hat{P}\). Second, the relative ordering by room count among 5- to 8-room plans is preserved at every \(\eta\): 8-room plans dominate 7-room plans dominate 6-room plans dominate 5-room plans (the sparse 4-room plans sit slightly above the 5-room plans; Fig.~S2c). The "\(D_{\mathrm{KL}}\) scales with topology size" feature shown in Fig.~S1b is therefore not a quirk of \(\eta = 0.80\). Third, the position of the VR graph relative to the RPLAN distribution is qualitatively unchanged. At every \(\eta\) the VR graph sits above the 8-room median and within or just above the upper tail of the realised distribution. The position of the VR graph in the \(D_{\mathrm{KL}}\) distribution is therefore not a property of the specific \(\eta\) chosen; the community-structure comparison (modularity, Section~\ref{sec:rplan}) does not involve \(\eta\) at all.

\subsection{Alternative graph topologies (Supplementary Fig.~S3)}
To establish the predictive specificity of the SR framework to community-structured topologies, we compared the within-versus-cross surprisal differential under \(\hat{P}(\eta = 0.80)\) across all 8-node topologies in the VR graph's degree class and two reference graphs. A within-versus-cross differential presupposes a partition of the rooms into two groups; for a graph without designed wings we therefore report the \emph{largest} differential attainable over all 35 balanced bipartitions of the eight rooms, which is the most favourable two-community reading of that graph. For the VR graph the wing partition attains \(\valSurpBoundaryCost\) nats (\valTopoCubicOneDiff{} as a best bipartition). For the other four connected 3-regular graphs on eight nodes, ordered by \(D_{\mathrm{KL}}\), the best bipartition yields \valTopoCubicTwoDiff, \valTopoCubicThreeDiff, \valTopoCubicFourDiff{} and \valTopoCubicFiveDiff{} nats, at most \valTopoBestAltDiff{} nats. The complete graph \(K_8\) (\(D_{\mathrm{KL}} = \valTopoKEightDkl\)) and the 8-cycle (\(D_{\mathrm{KL}} = \valTopoCycleDkl\)) are edge-transitive, as is the cube \(Q_3\): every edge has the same surprisal, so their differential is exactly \valTopoKEightDiff{} under any partition. The graph-level surprisal differential is therefore a property of two-community structure, not of 8-node graphs with the same degree sequence.

\subsection{Exponential characterisation of within-wing learning (Supplementary Fig.~S4)}
The primary LMM analysis fits log-time on the wing-trial axis, which is implicitly an exponential decay model with no asymptotic floor (\(T(k) = T_0\,e^{-\beta k}\)). To assess whether the wing-trial-by-condition interaction reflects a difference in learning rate, asymptotic floor, or both, we re-fit the within-wing curves with the three-parameter exponential
\[
T(k) = T_{\infty} + A\,e^{-k/\tau}
\]
at both the group level (unweighted means by wing-trial bin with at least three events) and the per-subject level (\texttt{scipy.optimize.curve\_fit}, bounds \(T_{\infty} \in [0, 15]\,\text{s}\), \(A \in [-5, 25]\,\text{s}\), \(\tau \in [0.5, 100]\) trials). Subjects whose fit failed to converge to plausible parameters (\(T_{\infty} > 0.5\,\text{s}\), \(\tau \in [0.5, 80]\), \(R^2 > 0\)) were excluded from per-subject inference.

Group-level fits at the wing-trial axis recover \(T_{\infty} = \valExpTinfStruc\,\text{s}\), \(\tau = \valExpTauStruc\) trials for Structured (\(R^2 = \valExpRsqStruc\)) and \(T_{\infty} = \valExpTinfUnstruc\,\text{s}\), \(\tau = \valExpTauUnstruc\) trials for Unstructured (\(R^2 = \valExpRsqUnstruc\)). Per-subject inference (\valExpNFittable{} of 35 participants with usable fits: \valExpNFittableStruc{} Structured, \valExpNFittableUnstruc{} Unstructured; the exclusions are participants whose floor estimate hit the lower bound, which truncates the \(T_{\infty}\) comparison) shows a numerically lower asymptotic floor \(T_{\infty}\) in the Structured group that does not reach significance (median \valExpTinfMedStruc\,s vs.\ \valExpTinfMedUnstruc\,s, Mann--Whitney \(p = \valExpTinfMWP\)) and no difference in the time constant \(\tau\) (median \valExpTauMedStruc{} vs.\ \valExpTauMedUnstruc, \(p = \valExpTauMWP\)). The group-level fits point the same way. The wing-specific learning effect is therefore better described as a difference in the floor approached than as a difference in the rate of approach, with the caveat that the floor difference is directional rather than established at this sample size.

Main-text Fig.~5c fits the same functional form to a different quantity: the median time-to-extinguish per chronological direct-edge fire index. There the Unstructured median plateaus within a few fires (\(\tau = \valTauUnstruc\) fires, participant-bootstrap 95\% CI [\valTauUnstrucCIlo, \valTauUnstrucCIhi], asymptote \valAsymptoteUnstruc\,s) and the Structured median declines more gradually (\(\tau = \valTauStruc\) fires, CI [\valTauStrucCIlo, \valTauStrucCIhi], asymptote \valAsymptoteStruc\,s); the Structured time constant is poorly identified and the bootstrap interval on the difference in asymptotes, [\valAsymptoteDiffCIlo, \valAsymptoteDiffCIhi]\,s, includes zero. The two time constants (\valExpTauStruc{} wing-trials here, \valTauStruc{} chronological fires in Fig.~5c) describe different axes and should not be compared directly. Read together, the two analyses are consistent with a fast, simple search strategy in the Unstructured group and a slower extraction of the wing rule in the Structured group, but they do not establish a difference in asymptote.

\subsection{Subject-label permutation tests (Supplementary Fig.~S5)}
The wing-by-condition and switch-by-condition interactions were also tested against an empirical null obtained by shuffling condition labels at the subject level (preserving the within-subject correlation structure). For each permutation we re-fit the LMM and recorded the interaction coefficient. The permuted model is in each case the primary specification of the main text (including its practice covariate), so the observed coefficient and the null are on the same footing. The wing-by-condition observed coefficient (\(\beta = \valWingBetaMain\)) lies beyond \valWingBeyondPct\% of the null distribution (\(p_{\mathrm{perm}} = \valWingPperm\), two-tailed), confirming the parametric LMM-RI result under the non-parametric subject-label-shuffle test. The switch-by-condition observed coefficient (\(\beta = \valSwitchBetaMain\)) lies beyond \valSwitchBeyondPct\% of permutations (\(p_{\mathrm{perm}} = \valSwitchPperm\), two-tailed). Both interactions reject the no-effect null under both the parametric and non-parametric tests, and the strongest categorical evidence for the community-boundary cost is carried by the doorway-level analysis with room identity controlled (\(\beta = \valBdyBeta\), \(p = \valBdyP\)).

\subsection{Switch-cost dissociation across session quartiles (Supplementary Fig.~S6)}
To test whether the switch-cost dissociation reported in Fig.~4 emerges only late in the session (consistent with gradual rule acquisition) or is present from the outset, we binned each subject's fire events into session quartiles (Q1--Q4) and computed the per-subject switch-cost (mean(switch) minus mean(stay)) within each quartile. A participant contributes to a quartile when that quartile contains both stay and switch fires; \valQuartNSubs{} participants contribute to at least one quartile and \valQuartNSubsAll{} to all four. The Structured-versus-Unstructured difference in switch-cost was slightly negative in the first quartile (\(\Delta = \valQuartDeltaQOne\,\text{s}\), Welch \(p = \valQuartPQOne\)) and positive in the remaining three (\(\valQuartDeltaQTwo\,\text{s}\) in Q2, \(p = \valQuartPQTwo\); \(\valQuartDeltaQThree\,\text{s}\) in Q3, \(p = \valQuartPQThree\); \(\valQuartDeltaQFour\,\text{s}\) in Q4, \(p = \valQuartPQFour\)); no single quartile is significant on its own, so the quartile analysis is descriptive. The dissociation is not present from session start: it emerges over the first half of the session, peaks in Q3, and contracts in Q4 as both groups approach floor performance. This time course is consistent with the switch cost being acquired as the wing rule is learned, rather than reflecting a difference present from the outset.

\subsection{Habit-interference test on the wing boundary (Supplementary Fig.~S7)}
An alternative reading of the Structured cross-wing slowdown is that it reflects motor habit interference rather than predictive cost. Specifically, subjects might build a wing-specific motor habit (``go to couch in Wing A''), and the wing-flip at boundaries would impose a Stroop-like response-conflict cost. We tested this alternative in two independent ways.

\emph{Furniture-interaction count.} The motor-habit alternative predicts that Structured cross-wing fires should involve more furniture interactions than within-wing fires, because the subject first approaches the wing-A-habit furniture, then switches. Using the n\_obj annotation (\valNobjSubjects{} subjects, \valNobjStrucFires{} Structured fires), we found the opposite. Cross-wing fires in Structured involve no more furniture interactions than within-wing fires (mean n\_obj \valHabitStrucCross{} vs \valHabitStrucWithin, Mann--Whitney \(p = \valHabitStrucP\), Fig.~S7a), and the proportion involving two or more interactions is indistinguishable (\valHabitCrossPct\% vs \valHabitWithinPct\%). In Unstructured, cross-wing fires involve slightly fewer interactions (\valHabitUnstrucCross{} vs \valHabitUnstrucWithin, \(p = \valHabitUnstrucP\)). The motor-habit alternative is not supported by the furniture-interaction data.

\emph{Temporal decay of the bridge cost.} The motor-habit alternative also predicts that the Structured-specific bridge cost should decay across consecutive cross-wing fires within a session, as subjects learn to anticipate the wing-flip. Both conditions show a general decrease in time-to-extinguish across consecutive cross-wing fires, consistent with overall practice. Structured \(\beta = \valBridgeDecayStrucBeta\), \(p = \valBridgeDecayStrucP\). Unstructured \(\beta = \valBridgeDecayUnstrucBeta\), \(p = \valBridgeDecayUnstrucP\) (Fig.~S7b). The two slopes are statistically indistinguishable (bridge\_k-by-condition interaction \(\beta = \valBridgeKBeta\), \(p = \valBridgeKP\)). The Structured bridge cost is not learned away faster than the Unstructured baseline. The persistence of the Structured-versus-Unstructured gap across the session is what one would expect of a stable property of an implicit predictive map.

\subsection{Per-subject trajectories (Supplementary Fig.~S8)}
Figure~S8 displays the camera trajectory from each of the 35 analytic subjects on the room-graph layout, coloured by condition. The two participants who never had a fire in Wing A (U10, U12; both Unstructured) show traces concentrated in Wing B, with only brief excursions across a bridge that did not coincide with a fire. The trajectories visualise the graph-imposed mixing constraint at the per-subject level.

\subsection{Sensitivity to memory parameter \texorpdfstring{$\eta$}{eta} (Supplementary Fig.~S9)}
We re-ran the joint LMM (\(\log T \sim \mathrm{wing\_trial} + \mathrm{surp\_z}(\eta) \times \mathrm{condition} + (1 \mid \mathrm{subject})\)) on the \valEtaNFires{} direct-edge fires (\valEtaNSubj{} participants) for \(\eta\) from \valEtaGridLo{} to \valEtaGridHi{} in steps of 0.01. The surprisal-by-condition interaction was positive at every grid value (\valSurpEtaBetaLo{} to \valSurpEtaBetaHi; \(p < 0.05\) at \valSurpEtaNSig{} of \valSurpEtaNGrid{} grid points, largest \(p = \valSurpEtaPMax\); at the prior \(\eta = 0.80\), \(\beta = \valSurpEtaBetaAtPrior\), \(p = \valSurpEtaPAtPrior\)). The result therefore does not depend on the specific value \(\eta = 0.80\) previously fit in symbolic-sequence reaction-time work\cite{lynn2020human}. This robustness is expected rather than informative: on the eight-room graph the edges fall in three symmetry orbits, so changing \(\eta\) rescales the three surprisal values without reordering them, and the standardised predictor at any grid value correlates at \(\geq \valEtaPredCorrMin\) with the predictor at \(\eta = 0.80\) (Section~\ref{sec:eta}).

\subsection{Per-fire motor-confound partialling (Supplementary Fig.~S10)}\label{sec:motor}
A central interpretive concern is whether the wing-trial-by-condition interaction reflects rule-based memory retrieval per se or an indirect consequence of motor efficiency. To dissociate these, we used two independently constructed per-fire motor covariates. The first, camera-derived search-path length, is the cumulative XYZ-displacement summed across camera samples within each fire's search window. The second, an explicit count of furniture items the participant interacted with per fire (n\_obj), is read directly from the raw room-event log for the subset of sessions carrying that annotation (\valMotorNobjNSubj{} subjects, \valMotorNobjNFires{} fires; Table~S2). It is a ground-truth measure of physical search effort that does not depend on the camera trace at all.

For each covariate we compared a base within-wing-by-condition LMM to a covariate-augmented model and quantified the motor component as the proportional reduction in the wing-trial-by-condition coefficient, with 95\% confidence intervals from a cluster bootstrap resampling subjects (400 resamples). Using the explicit furniture-interaction covariate, the motor component was \(\valMotorNobjPct\%\) (95\% CI \([\valMotorNobjLo\%, \valMotorNobjHi\%]\)). Using camera-derived path length on the full sample, it was \(\valMotorPathPct\%\) (95\% CI \([\valMotorPathLo\%, \valMotorPathHi\%]\)). Excluding the one subject with a corrupted camera trace, the camera-derived estimate was \(\valMotorCamExclPct\%\) (95\% CI \([\valMotorCamExclLo\%, \valMotorCamExclHi\%]\)). Every interval crosses zero. Two independently measured covariates converge on the same conclusion. The motor component of the within-wing-by-condition effect is not statistically distinguishable from zero, and the effect is predominantly cognitive.

\paragraph{Diagnostic note on the camera covariate.} One subject's camera trace (U13) is internally mis-ordered. Consecutive position samples jump a median of roughly 7\,m between approximately 0.4-s frames, physically impossible for a walking participant, although the coordinate ranges themselves are normal. The trace is a known multi-stream export artefact. The analysis pipeline downsamples it to 1\,Hz, and as the bootstrap intervals above show, excluding the subject entirely does not materially change the camera-covariate estimate. This explains why camera-derived path length is the noisier of the two motor covariates and why the explicit furniture-interaction count is the preferred measure.

\subsection{Behavioural covariates (Supplementary Fig.~S11)}
Per-subject covariates (total path length, mean speed, tortuosity index, fraction of stationary time, and the rate of fires exceeding 5\,s) were derived from the camera traces. Welch \(t\)-tests showed no difference between conditions for path length (\(p = \valCovarPathP\)), speed (\(p = \valCovarSpeedP\)), stationary fraction (\(p = \valCovarStillP\)) or the 5-s error rate (\(p = \valEquipSubjP\)); tortuosity differed marginally (\(p = \valTortuosityP\)), a difference carried by \valTortuosityNExtreme{} participants whose traces start and end near the same position and absent once they are excluded (\(p = \valTortuosityPExcl\)). The number of logging discontinuities (camera ``teleports'') does differ between conditions (Mann--Whitney \(p = \valTeleportMWP\); means \valTeleportMeanStruc{} vs.\ \valTeleportMeanUnstruc), which is why the camera-derived path covariate is the noisier of the two motor measures (Section~\ref{sec:motor}). Adding any single covariate or all covariates jointly to the primary LMM did not meaningfully change the wing-trial-by-condition coefficient (range \(\valCovarBetaMax\) to \(\valCovarBetaMin\), all \(p < 0.05\)).

\subsection{SR-agent forward simulation (Supplementary Fig.~S12)}
To test whether the SR mechanism is generatively sufficient to reproduce the empirical interactions or merely descriptively consistent with them, we ran a generative SR-agent forward simulation. Simulated agents performed a uniform random walk on the validated eight-room graph, with one fire per random-walk step (every simulated fire is therefore a direct-edge transition; the empirical schedule of one fire per five room visits is not reproduced, which matters only for the simulated same-wing probability and not for the per-edge surprisal mechanism under test). At each fire, an extinguish time was drawn from
\[
\log T = T_{\mathrm{floor}} + A \cdot s_{i \to j} + \varepsilon, \qquad \varepsilon \sim \mathcal{N}(0, \sigma^2)
\]
with surprisal \(s_{i \to j} = -\ln \hat{P}_{ij}\) computed from the fixed graph at \(\eta = 0.80\) (the same \(\hat{P}\) used in the empirical analyses). Two parameterisations were compared. A \emph{pure-SR null} with shared parameters across simulated conditions (\(A = 0.25\), \(T_{\mathrm{floor}} = 0.80\), \(\sigma = 0.55\), pooled estimates from real per-condition OLS fits). An \emph{SR with condition-specific gain} parameterisation with condition-specific surprisal sensitivities (\(A_{\mathrm{S}} = 0.40\), \(A_{\mathrm{U}} = 0.10\)) and floors (\(T_{\mathrm{floor},S} = 0.50\), \(T_{\mathrm{floor},U} = 1.10\)), calibrated to reproduce the empirical condition-specific surprisal-RT slopes. We simulated \valSimSRGainNAgents{} agents (half per condition, 28 fires each; \texttt{scripts/simulate\_sr\_agent.py}). Because simulated agents carry no subject-level random intercept, a mixed model on simulated data is degenerate; simulated and real cohorts were therefore both fit with cluster-robust OLS under the same two specifications (\(\log T \sim \mathrm{wing\_trial} \times \mathrm{condition}\) and \(\log T \sim \mathrm{is\_switch} \times \mathrm{condition}\)).

The pure-SR null produced no wing-trial-by-condition interaction (\(\beta = \valSimPureSRWingBeta\), \(p = \valSimPureSRWingP\), versus \valSimRealWingBeta{} empirically under the same specification) and no switch-by-condition interaction (\(\beta = \valSimPureSRSwitchBeta\), \(p = \valSimPureSRSwitchP\)); as expected for a graph property shared by both conditions, it predicts a positive cross-wing cost in \emph{both} conditions (Unstructured \valSimPureSRSwitchUnstruc, Structured \valSimPureSRSwitchStruc). Random-walk dynamics on the modular graph with a shared surprisal gain are therefore not sufficient to generate the empirical dissociation. The SR-with-condition-gain model reproduced a switch-cost \emph{difference} between conditions in the empirical direction, though smaller (interaction \(\beta = \valSimSRGainSwitchBeta\), \(p = \valSimSRGainSwitchP\), versus \valSimRealSwitchBeta{} empirically under the same specification), but not the empirical sign reversal: its Unstructured agents still show a positive cross-wing cost (\valSimSRGainSwitchUnstruc) where Unstructured participants show facilitation (\valSimRealSwitchUnstruc), and it produced no within-wing accumulation (\(\beta = \valSimSRGainWingBeta\) versus \valSimRealWingBeta{} empirically), which no model of the form \(\log T = T_{\mathrm{floor}} + A\,s + \varepsilon\) can produce because nothing in it depends on the within-wing trial index. The simple SR-with-fixed-\(\eta\) mechanism is therefore sufficient for the location and direction of the Structured cross-wing cost, but an additional process is required both for the within-wing accumulation and for the Unstructured facilitation. Productive theoretical extensions include allowing \(\eta\) to vary with experience (contextually-tuned memory blur) or coupling SR with an episodic associative-memory module. Both are tractable in our framework.

\subsection{Boundary-room doorway-level analysis}
The third converging signature reported in the main text, the doorway-level cross-community cost, is built around a sample restriction that holds room identity approximately constant. Here we document the construction and the robustness of that analysis.

Of the eight rooms in the graph, four are boundary rooms (R3, R4, R5, R6) that have cross-wing edges. The other four (R1, R2, R7, R8) are interior rooms with only within-wing edges. Bridge fires (those reached by crossing a wing boundary) can therefore only occur in boundary rooms. Within-wing-bulk fires can occur in either boundary or interior rooms. Restricting the comparison to fires in boundary rooms eliminates the room-identity confound that would otherwise contaminate the trial-level cross-wing comparison.

Within this restricted sample (\(n = \valBdyNFires\) boundary-room fires, \valBdyNUnstruc{} Unstructured and \valBdyNStruc{} Structured), the cross-wing-by-condition interaction in a mixed model that additionally controls for fire-room identity is \(\beta = \valBdyBeta\), \(p = \valBdyP\). Per-condition medians are Structured cross-wing \valBdyStrucCross\,s, Structured within-wing \valBdyStrucWithin\,s (\(\valBdyStrucCost\,\text{s}\) boundary cost, Mann--Whitney \(p = \valBdyMWP\)), Unstructured cross-wing \valBdyUnstrucCross\,s, Unstructured within-wing \valBdyUnstrucWithin\,s (\(\valBdyUnstrucCost\,\text{s}\), Mann--Whitney \(p = \valBdyUnstrucMWP\)).

\paragraph{Per-room decomposition of the interaction.} The interaction is informative about cognitive strategy, and a per-room breakdown makes the mechanism explicit. Cross-wing-entry medians are R3 = \valCrossEntryStrucRThree\,s, R4 = \valCrossEntryStrucRFour\,s, R5 = \valCrossEntryStrucRFive\,s, R6 = \valCrossEntryStrucRSix\,s in Structured, against R3 = \valCrossEntryUnstrucRThree\,s, R4 = \valCrossEntryUnstrucRFour\,s, R5 = \valCrossEntryUnstrucRFive\,s, R6 = \valCrossEntryUnstrucRSix\,s in Unstructured. The condition difference is approximately zero at R3 and R4 (Wing A boundary rooms). It reaches \(\valCrossEntryDiffRFive\,\text{s}\) at R5 and \(\valCrossEntryDiffRSix\,\text{s}\) at R6 (Wing B boundary rooms). The Structured cost is broadly distributed across the four boundary rooms. The Unstructured fastness is concentrated at R5 and R6.

\paragraph{Visit allocation and per-room learning.} The R5/R6 asymmetry tracks how Unstructured subjects allocate their visits. Unstructured subjects allocate \valWingBShareUnstruc\% of their fires to Wing B against \valWingBShareStruc\% in Structured (the imbalance is not present at trial 1, where the first-wing-entered distribution is balanced across conditions, \(\chi^2 = \valWingTrialOneChi\), \(p = \valWingTrialOneP\)). Within Wing B their visits concentrate at R5 (mean \valVisitUnstrucRFive{} per subject), R7 (\valVisitUnstrucRSeven{} per subject), and R8 (\valVisitUnstrucREight{} per subject). The Structured counterparts visit those rooms \valVisitStrucRFive, \valVisitStrucRSeven, and \valVisitStrucREight{} times per subject. Heavy traffic at a room creates opportunities for procedural memorisation of where the extinguisher happens to be in that specific room. Per-room learning measured as the within-room Spearman correlation between within-room fire index and extinguish-time is reliably negative in Unstructured at the three over-visited Wing B rooms (R5 \(r_s = \valWithinRoomRFiveRs\), \(p = \valWithinRoomRFiveP\), \(n = \valWithinRoomRFiveN\); R7 \(r_s = \valWithinRoomRSevenRs\), \(p = \valWithinRoomRSevenP\), \(n = \valWithinRoomRSevenN\); R8 \(r_s = \valWithinRoomREightRs\), \(p = \valWithinRoomREightP\), \(n = \valWithinRoomREightN\)). The least-visited boundary room R6 has only \valRoomSixNFires{} within-room fires across the Unstructured sample (about \valRoomSixPerSubj{} per subject) and shows the same direction, approaching but not reaching significance in the full cohort (\(r_s = \valRoomSixRs\), \(p = \valRoomSixP\), \(n = \valRoomSixNFires\)). The Structured condition shows scattered per-room learning that does not concentrate on these over-visited rooms. The two conditions are engaging the environment through different representations. Structured subjects rely on a wing-level rule that homogenises retrieval across rooms in a wing. Unstructured subjects rely on per-room memorisation that benefits the heavily-visited rooms specifically.

\subsection{Wing-rule effect distribution across rooms (Supplementary Fig.~S15)}
Within the Structured condition the rule pairs each wing with a specific furniture container (couch in Wing A, cabinet in Wing B), and a critical concern is whether the within-wing learning effect reflects this wing-level structural rule or instead a confounded room- or object-specific association. We computed per-room learning slopes (regression of log time-to-extinguish on within-wing trial) within each condition. In the Structured condition, all 8 rooms show negative point estimates ranging from \(\valRoomSlopeMax\) to \(\valRoomSlopeMin\), broadly distributed across both wings (the bootstrap intervals for R3 and R6 include zero). A joint model entering wing-level and room-level learning together attributes the effect to the wing level (\(\beta_{\mathrm{wing}} = \valJointWingBeta\), \(p = \valJointWingP\)); the room-level term adds no significant further learning (\(\beta_{\mathrm{room}} = \valJointRoomBeta\), \(p = \valJointRoomP\)). The effect is therefore wing-level rather than driven by specific rooms or objects.

\subsection{Compatibility region for the cross-paradigm \(\eta = 0.80\) (Supplementary Fig.~S16)}\label{sec:eta}
We adopt \(\eta = 0.80\) as a fixed prior from prior symbolic-sequence reaction-time work\cite{lynn2020human} (the across-subject average over all completed sequences in that study; its modular-network experiment alone comprised 173 participants and roughly 260,000 trials), and use it unchanged here. We did not attempt to re-identify \(\eta\) from our data, and this section documents why the present design could not do so. We computed the maximum-likelihood profile of \(\eta\) from \valEtaGridLo{} to \valEtaGridHi{} on the joint LMM (\(\log T \sim \mathrm{wt} + \mathrm{surp}_z(\eta) \times \mathrm{cond} + (1\mid\mathrm{subj})\), ML rather than REML because the fixed-effect design changes with \(\eta\)) on the \valEtaNFires{} direct-edge fires. The profile is flat: its total range over the \valEtaGridSteps{} grid steps is \valEtaAICRange{} AIC units, well inside the noise of a single model comparison, and its nominal minimum, \(\hat{\eta} = \valEtaBest\), lies on an edge of the search range rather than at an interior optimum. At \(\eta = 0.80\) the profile yields \(\Delta\)AIC \(= \valEtaDeltaAICatPrior\). The reason is structural: the eight-room graph has only three distinct edge-surprisal values (two within-wing orbits and the bridges), so changing \(\eta\) rescales the predictor almost linearly, and the standardised predictor at any grid value correlates at \(\geq \valEtaPredCorrMin\) with the predictor at \(\eta = 0.80\). No value of \(\eta\) in the range could have been rejected. We additionally profiled \(\eta\) per participant: for each of the \valEtaNFittable{} participants with at least 15 direct-edge fires we computed the Gaussian negative log-likelihood of \(\log T \sim a + b\,s_\eta(i \to j)\) at every grid value and took the 95\% profile-likelihood interval \(\{\eta : \mathrm{NLL}(\eta) - \min \mathrm{NLL} \le 1.92\}\). For \valEtaNFlat{} participants the profile is exactly flat: they never reached a fire through a cross-wing doorway, so only two surprisal values occur in their data and changing \(\eta\) merely relabels the regressor (a point estimate for these participants is floating-point noise and is not reported; U10 and U12 are among them). Of the remaining participants, \valEtaNAtEdge{} have their nominal minimum on a grid edge. For all \valEtaNCIFullRange{} of \valEtaNFittable{} participants the interval spans the entire search range of width \valEtaGridWidth: the largest change in negative log-likelihood across the grid for any participant is \valEtaMaxNllRange{} nats, far below the 1.92 that would be needed to exclude any value. No per-participant or between-group statement about \(\eta\) is therefore possible from these data. The substantive conclusion is that the present paradigm is compatible with \(\eta = 0.80\) by construction and cannot test its transfer; a graph with more surprisal orbits, in which different \(\eta\) make different ordinal predictions, would be required.

\subsection{Equipment-handling errors}
Two measures were used. The raw logs of sessions U\valAnnotFirstSubj--U\valAnnotLastSubj{} (\valObjFallNSubj{} participants; \valObjFallNFires{} censored fires) carry an explicit object-fall flag. Flagged fires occurred at \valObjFallStrucPct\% in the Structured and \valObjFallUnstrucPct\% in the Unstructured group (fire-level \(\chi^2(1) = \valObjFallChi\), \(p = \valObjFallP\); participant-level Welch \(p = \valObjFallSubjP\)) and added \valObjFallPenalty\,s (SE \valObjFallPenaltySE) to time-to-extinguish in a mixed model with a participant intercept. As a proxy available for every session, fires with duration above 5\,s (an empirically derived threshold for fumbled grabs and duplicate handling) occurred at \valEquipStrucPct\% and \valEquipUnstrucPct\% of the \valEquipNFires{} direct-edge fires (fire-level \(\chi^2(1) = \valEquipChi\), \(p = \valEquipP\); participant-level Welch \(p = \valEquipSubjP\)). The object-fall and furniture-interaction annotations cover the same sessions (\valAnnotNSubjStruc{} Structured and \valAnnotNSubjUnstruc{} Unstructured participants), so annotation coverage is balanced across conditions; the primary within-wing interaction has the same sign and remains significant when fit within the annotated and the unannotated sessions separately.

\subsection{Wing-exposure imbalance}
Of the 35 analytic participants, \valImbalancedN{} showed extreme wing-exposure imbalance (less than 20\% or more than 80\% of fire events in Wing A); \valImbalancedUnstruc{} of them were Unstructured and \valImbalancedStruc{} Structured, so wing exposure is condition-correlated. Excluding all \valImbalancedN{} yielded \(n = \valWingBalNSubj\) and preserved both primary results. The within-wing-trial-by-condition interaction was \(\beta = \valWingExpBeta\), \(p = \valWingExpP\). The switch-by-condition interaction was \(\beta = \valSwitchExpBeta\), \(p = \valSwitchExpP\). Wing-exposure imbalance is therefore not the source of the reported effects.

\subsection{Per-room visit allocation and learning}
We computed per-subject room-visit counts, restricted to the \valRoomSeqNSubj{} subjects with valid room-sequence logs. The two conditions differ substantially in which rooms participants visit and how fast they extinguish fires within each room. Across the eight rooms, the Pearson correlation between conditions of mean visit fraction is \(r = \valRoomVisitR\) (\(p = \valRoomVisitP\)). The correlation between conditions of mean time-to-extinguish per room is \(r = \valRoomTimeR\) (\(p = \valRoomTimeP\)). Both correlations are essentially zero, indicating that the per-room signature is condition-specific rather than reflecting intrinsic differences across rooms. Structured subjects allocate \valWingAShareStrucPct\% of visits to Wing A on average. Unstructured subjects allocate \valWingBShareUnstrucPct\% of visits to Wing B. The first-wing-entered distribution is balanced at trial 1 (\valTrialOneAStruc{}A/\valTrialOneBStruc{}B Structured, \valTrialOneAUnstruc{}A/\valTrialOneBUnstruc{}B Unstructured, \(\chi^2 = \valWingTrialOneChi\), \(p = \valWingTrialOneP\)), so the asymmetric end-of-session allocation reflects drift rather than initial assignment.

The per-room learning slopes computed within each condition show condition-dependent shapes. Structured subjects show steeper per-room learning (Spearman \(r_s = \valPerRoomLearnStrucRs\), \(p = \valPerRoomLearnStrucP\) for prior-visits to fire-room vs.\ time-to-extinguish), driven primarily by wing-level learning (joint model \(\beta_{\mathrm{wing}} = \valJointWingBeta\), \(p = \valJointWingP\)) with weak additional room-level learning (\(\beta_{\mathrm{room}} = \valJointRoomBeta\), \(p = \valJointRoomP\)). Unstructured subjects show weaker overall per-room learning (\(r_s = \valPerRoomLearnUnstrucRs\), \(p = \valPerRoomLearnUnstrucP\)) and neither wing-level nor room-level signal reaches significance when entered jointly. The strong learning signature in Structured therefore reflects extraction of the wing-rule, which provides a low-dimensional representation that generalises across all rooms in a wing.

\section{Minimum detectable effects}

Power computed from a fitted model is a deterministic function of the observed test statistic and adds no information beyond the reported \(p\)-value, so we do not report post-hoc power. The informative design quantity is the smallest interaction that the present sample could have detected with 80\% power at two-sided \(\alpha = 0.05\), \(\mathrm{MDE} = (z_{0.975} + z_{0.80})\,\mathrm{SE} \approx 2.80\,\mathrm{SE}\), using the standard error of each primary model (Table~S1).
\begin{itemize}\setlength\itemsep{0.1em}
\item Wing-trial-by-condition interaction: \valMdeWingRI{} log-s per within-wing trial (random intercept) and \valMdeWingRS{} (random slope); observed \valWingBetaMain.
\item Switch-by-condition interaction: \valMdeSwitchRI{} log-s (random intercept) and \valMdeSwitchRS{} (random slope); observed \valSwitchBetaMain.
\item Doorway cross-wing-by-condition interaction (boundary rooms, room fixed effect): \valMdeBdyRI{} log-s (random intercept) and \valMdeBdyRS{} (random slope); observed \valBdyBeta.
\end{itemize}
The within-wing accumulation was detected well above its minimum detectable size; the switch and doorway effects were detected close to theirs, which is the honest statement of how much resolution the present sample affords for those two contrasts.

\section{Supplementary tables}

\subsection{Robustness of primary effects across statistical specifications (Table~S1)}
Each interaction was tested under five specifications. Random-intercept-only LMM (LMM-RI, the primary model matching prior literature), random-intercept-plus-random-slope LMM (LMM-RS, recommended by Barr et al.\cite{barr2013random} as more conservative, all fits verified converged), generalised estimating equations with an exchangeable working correlation (GEE, weaker random-effects assumptions), cluster-robust ordinary least squares (OLS-CR, Huber--White standard errors clustered by subject), and subject-label permutation (non-parametric).

\begin{table}[h]
\centering
\small
\begin{tabular}{llcccc}
\toprule
\textbf{Effect} & \textbf{Specification} & \(\boldsymbol\beta\) & \textbf{SE} & \(\boldsymbol{p}\) & \textbf{Verdict} \\
\midrule
Wing-Trial \(\times\) Condition  & LMM-RI       & \(\valWingBetaMain\)  & \valWingSEmain  & \(\valWingPMain\)  & \textbf{sig.}   \\
                                  & LMM-RS       & \(\valWingBetaRS\)  & \valWingSErs  & \(\valWingPRS\)  & \textbf{sig.}   \\
                                  & GEE          & \(\valWingBetaGEE\)  & \valWingSEgee  & \(\valWingPGEE\)  & \textbf{sig.}   \\
                                  & OLS-CR       & \(\valWingBetaOLS\)  & \valWingSEols  & \valWingPOLS        & \textbf{sig.}   \\
                                  & Permutation  & ---          & ---     & \valWingPperm   & \textbf{sig.}   \\
\midrule
Switch \(\times\) Condition       & LMM-RI       & \(\valSwitchBetaMain\)  & \valSwitchSEmain  & \valSwitchPMain        & \textbf{sig.}   \\
                                  & LMM-RS       & \(\valSwitchBetaRS\)  & \valSwitchSErs  & \valSwitchPRS        & \textbf{sig.}   \\
                                  & GEE          & \(\valSwitchBetaGEE\)  & \valSwitchSEgee  & \valSwitchPGEE        & \textbf{sig.}   \\
                                  & OLS-CR       & \(\valSwitchBetaOLS\)  & \valSwitchSEols  & \valSwitchPOLS  & \textbf{sig.}   \\
                                  & Permutation  & ---          & ---     & \valSwitchPperm        & \textbf{sig.}   \\
\midrule
Cross-Wing \(\times\) Condition    & LMM-RI       & \(\valBdyBeta\)  & \valBdySEmain  & \valBdyP       & \textbf{sig.}   \\
(boundary rooms, room FE)         & LMM-RS       & \(\valBdyBetaRS\)  & \valBdySErs  & \valBdyPRS       & \textbf{sig.}   \\
                                  & GEE          & \(\valBdyBetaGEE\)  & \valBdySEgee  & \valBdyPGEE       & \textbf{sig.}   \\
                                  & OLS-CR       & \(\valBdyBetaOLS\)  & \valBdySEols  & \valBdyPOLS       & \textbf{sig.}   \\
\bottomrule
\end{tabular}
\caption{Robustness of primary effects across statistical specifications (wing-by-condition and switch-by-condition rows: \(n = 35\) subjects, \valWingNFires{} and \valSwitchNFires{} fires respectively, from the long-events sample; cross-wing rows: \(n = \valDirectEdgeSubjects\) subjects, \valBdyNFires{} fires from the direct-edge boundary-room subsample). The within-community accumulation (wing-trial-by-condition) is significant under every specification and reaches \(p_{\mathrm{perm}} = \valWingPperm\) under the non-parametric permutation test. The fire-pair-level switch-by-condition cost is directionally consistent under all four parametric specifications and reaches \(p_{\mathrm{perm}} = \valSwitchPperm\) under the permutation test. The doorway-level cross-wing-by-condition interaction within boundary rooms, holding room identity constant via a fixed effect, is highly significant across all parametric specifications. SE and \(p\) for the permutation rows are not defined. The permutation \(p\) is the two-tailed tail probability over 2,000 subject-label shuffles under the same model specification. Mixed-model and GEE \(p\)-values are Wald \(z\)-tests. The cluster-robust OLS rows omit the by-subject intercept, so their coefficients are also moved by between-subject differences in switch or cross-wing rates (most visibly for the switch effect, \valSwitchBetaOLS{} vs.\ \valSwitchBetaMain); they are reported for completeness, not as like-for-like estimates.}
\label{tab:s1}
\end{table}

\subsection{Motor decomposition LMM coefficients (Table~S2)}
The motor component of the within-wing-by-condition effect is quantified as the proportional reduction in the wing-trial-by-condition coefficient when a per-fire motor covariate is added to the base LMM. \(\text{motor \%} = (\beta_{\text{base}} - \beta_{\text{adjusted}}) / \beta_{\text{base}}\). Two independently constructed covariates were used. 95\% confidence intervals on the percentage were obtained by a cluster bootstrap resampling subjects (400 resamples).

\begin{table}[h]
\centering
\small
\begin{tabular}{lccccc}
\toprule
\textbf{Covariate} & \textbf{Sample} & \(\boldsymbol{\beta_{\text{base}}}\) & \(\boldsymbol{\beta_{\text{adj}}}\) & \textbf{Motor \%} & \textbf{95\% CI} \\
\midrule
n\_obj                  & \valMotorNobjNSubj{} subj, \valMotorNobjNFires{} fires & \(\valMotorNobjBase\) & \(\valMotorNobjAdj\) & \(\valMotorNobjPct\%\) & \([\valMotorNobjLo\%, \valMotorNobjHi\%]\) \\
Camera path length      & \valMotorCamNSubj{} subj, \valMotorCamNFires{} fires & \(\valMotorCamBase\) & \(\valMotorCamAdj\) & \(\valMotorPathPct\%\) & \([\valMotorPathLo\%, \valMotorPathHi\%]\) \\
Camera (subj.\ 13 excluded) & \valMotorCamExclNSubj{} subj, \valMotorCamExclNFires{} fires & \(\valMotorCamExclBase\) & \(\valMotorCamExclAdj\) & \(\valMotorCamExclPct\%\) & \([\valMotorCamExclLo\%, \valMotorCamExclHi\%]\) \\
\bottomrule
\end{tabular}
\caption{Motor decomposition of the within-wing-by-condition effect using two independently measured per-fire covariates. The n\_obj covariate is the explicit furniture-interaction count read from the raw room-event log. The camera covariate is the cumulative XYZ-displacement summed across camera samples within each fire's search window. The U13 row excludes one subject with a corrupted camera trace (Section~\ref{sec:motor}). All three intervals cross zero, indicating that the motor component is not statistically distinguishable from zero.}
\label{tab:s2}
\end{table}

\section{Supplementary figures}

\begin{figure}[htbp]
\centering
\includegraphics[width=\linewidth]{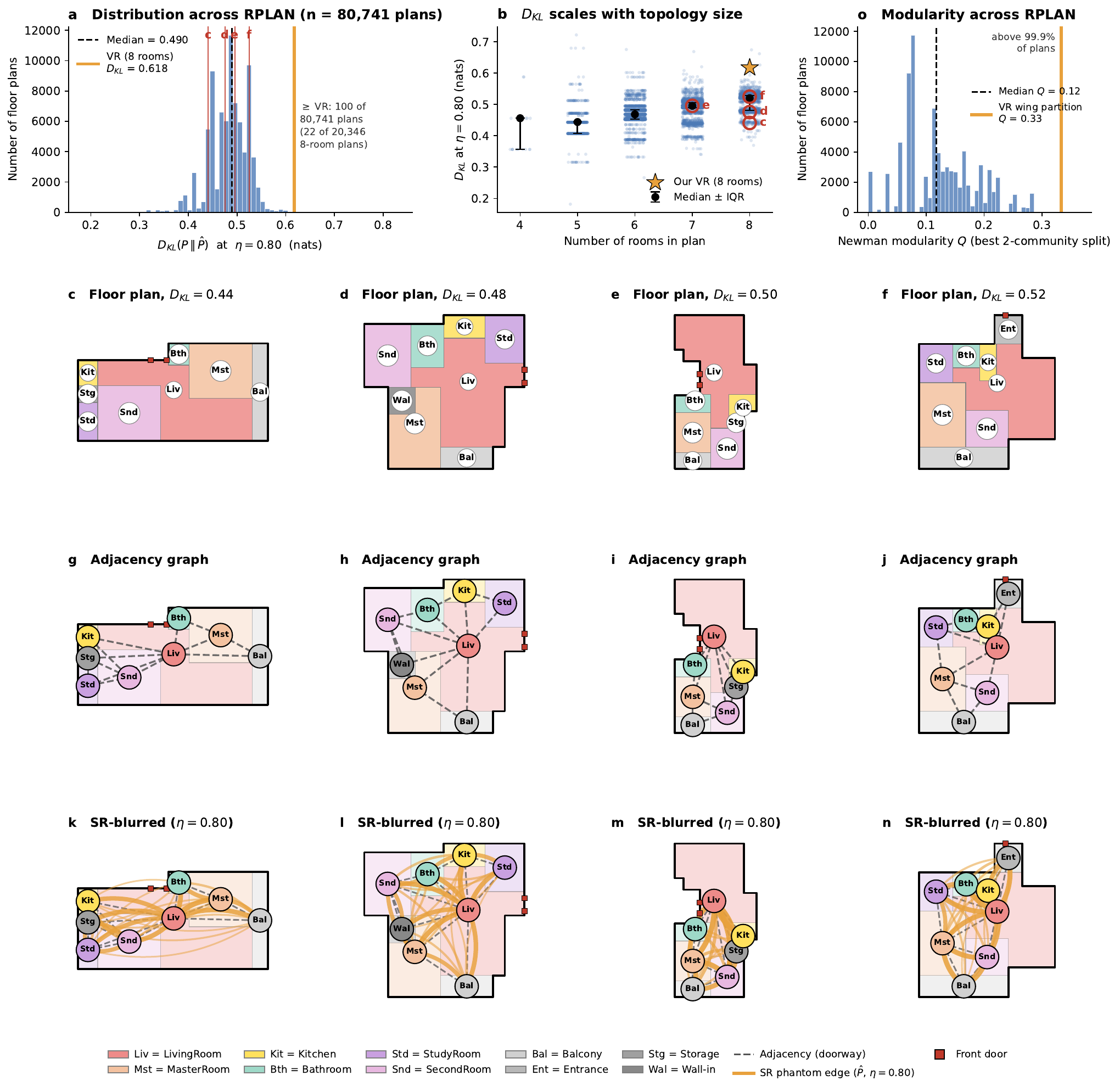}
\caption{\textbf{The architect's cognitive map: \(D_{\mathrm{KL}}(P \parallel \hat{P})\) across the RPLAN corpus of real residential floor plans.} \textbf{a}, Distribution of \(D_{\mathrm{KL}}\) at \(\eta = 0.80\) across \(n = \valRplanNValidFmt\) RPLAN floor plans (Wu et al., SIGGRAPH Asia 2019\cite{wu2019rplan}; Graph2Plan release\cite{hu2020graph2plan}). Median = \valRplanMedian{} (black dashed line). The VR environment used in this study (\(D_{\mathrm{KL}} = \valDklVR\), orange line) sits at the \valRplanPct\% mark of the RPLAN distribution: only \valRplanAboveCount{} of \valRplanNValidFmt{} RPLAN plans (and \valRplanEightRoomAbove{} of \valRplanEightRoomTotal{} 8-room plans) match or exceed its modularity. Red ticks mark the four exemplar plans shown below (c--f). \textbf{b}, \(D_{\mathrm{KL}}\) versus room count. Black markers give the median and inter-quartile range for each \(k \in \{4,5,6,7,8\}\); blue clouds show the per-plan values (jittered, random 8,000-plan subsample for legibility). The orange star marks the VR graph (8 rooms, \(D_{\mathrm{KL}} = \valDklVR\)). \textbf{c}--\textbf{f}, Four exemplar RPLAN floor plans selected to span the bulk of the distribution (\(D_{\mathrm{KL}} = \valExemplarDklC, \valExemplarDklD, \valExemplarDklE, \valExemplarDklF\)). Rooms are coloured by type (Liv = LivingRoom, Mst = MasterRoom, Kit = Kitchen, Bth = Bathroom, Std = StudyRoom, Snd = SecondRoom, Bal = Balcony, Stg = Storage, Wal = Wall-in, Ent = Entrance); the bold outline traces the apartment boundary; red squares mark the front door. \textbf{g}--\textbf{j}, The room-to-room adjacency graphs extracted from each plan and overlaid on the same room polygons; nodes are placed at room centroids and dashed grey lines are doorway edges. Note the recurrent presence of a high-degree central room (typically the living room or master room) acting as a hub. \textbf{k}--\textbf{n}, The SR-blurred predictive map at \(\eta = 0.80\) for each plan, with the direct adjacency edges retained (dashed grey) and the SR phantom edges drawn as solid curved orange lines whose width is proportional to \(\hat{P}_{ij}\). Hub topologies (panels k--n) spread phantom mass across the whole plan, in contrast to the two-community wing topology of the VR graph (Fig.~1b), which concentrates phantom mass within wings. \textbf{o}, Newman modularity \(Q\) of the best greedy partition across the same plans (median \valRplanQMedian, dashed); the VR wing partition (\(Q = \valRplanQVR\), orange line) exceeds \valRplanQPct\% of plans. The \(D_{\mathrm{KL}}\) percentile is a learnability statement, not a modularity statement (Section~\ref{sec:rplan}); the community-structure comparison uses modularity (\(Q = \valRplanQVR\) for the VR wing partition vs.\ a corpus median of \valRplanQMedian).}
\label{fig:s1}
\end{figure}

\begin{figure}[htbp]
\centering
\includegraphics[width=\linewidth]{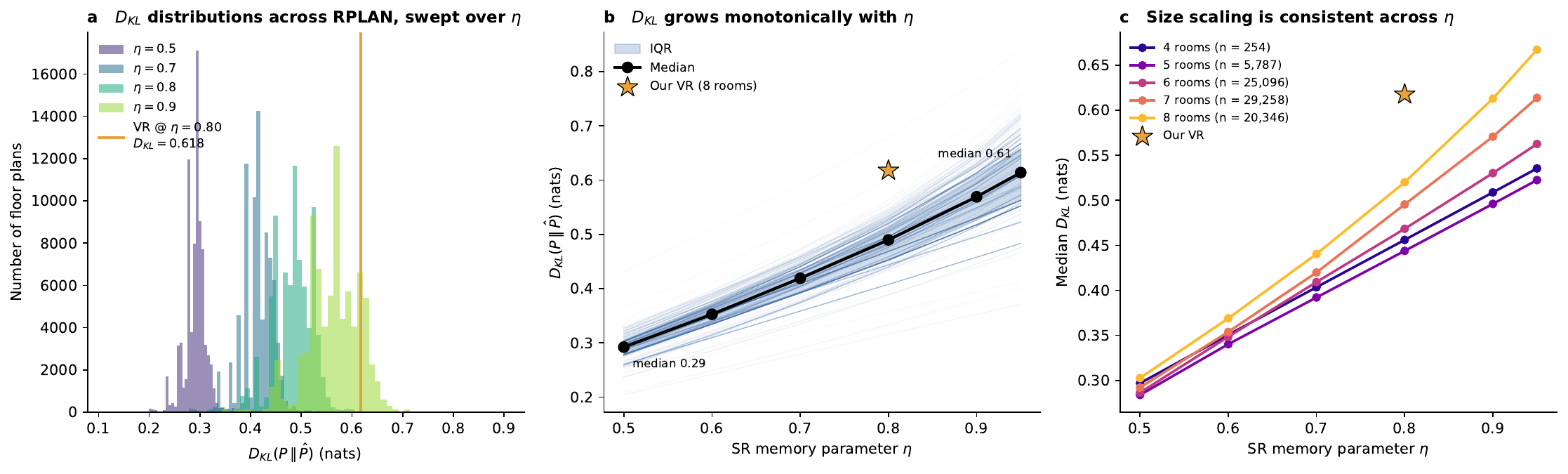}
\caption{\textbf{Sensitivity of the RPLAN architectural benchmark to the SR memory parameter \(\eta\).} Companion to Supplementary Fig.~S1; same RPLAN corpus (Wu et al.\cite{wu2019rplan}, \(n = \valRplanNValidFmt\) plans). \textbf{a}, Distribution of \(D_{\mathrm{KL}}(P \parallel \hat{P})\) at four values of the SR memory parameter (\(\eta \in \{0.5, 0.7, 0.8, 0.9\}\), colour-coded). The whole distribution shifts upward with \(\eta\) because the SR's predictive horizon extends with memory blur. The VR \(D_{\mathrm{KL}} = \valDklVR\) at \(\eta = 0.80\) is marked (orange). \textbf{b}, Per-plan \(D_{\mathrm{KL}}\) trajectories across \(\eta \in \{0.5, 0.6, 0.7, 0.8, 0.9, 0.95\}\) for a 600-plan random subsample (faint blue lines). Solid black: median; blue band: IQR. \(D_{\mathrm{KL}}\) grows monotonically with \(\eta\) for essentially every plan, and the corpus-wide median ranges from \valRplanMedEtaLo{} at \(\eta = 0.50\) to \valRplanMedEtaHi{} at \(\eta = 0.95\). The VR is plotted as the orange star at \((\eta, D_{\mathrm{KL}}) = (0.80, \valDklVR)\). \textbf{c}, Median \(D_{\mathrm{KL}}\) per room count as a function of \(\eta\). The relative ordering by topology size among 5- to 8-room plans (more rooms \(\to\) higher median \(D_{\mathrm{KL}}\)) is preserved at every \(\eta\); the sparse 4-room plans sit slightly above the 5-room plans. The architect's-map characterisation in Fig.~S1 is therefore not an artifact of the specific \(\eta = 0.80\) prior.}
\label{fig:s2}
\end{figure}

\begin{figure}[htbp]
\centering
\includegraphics[width=\linewidth]{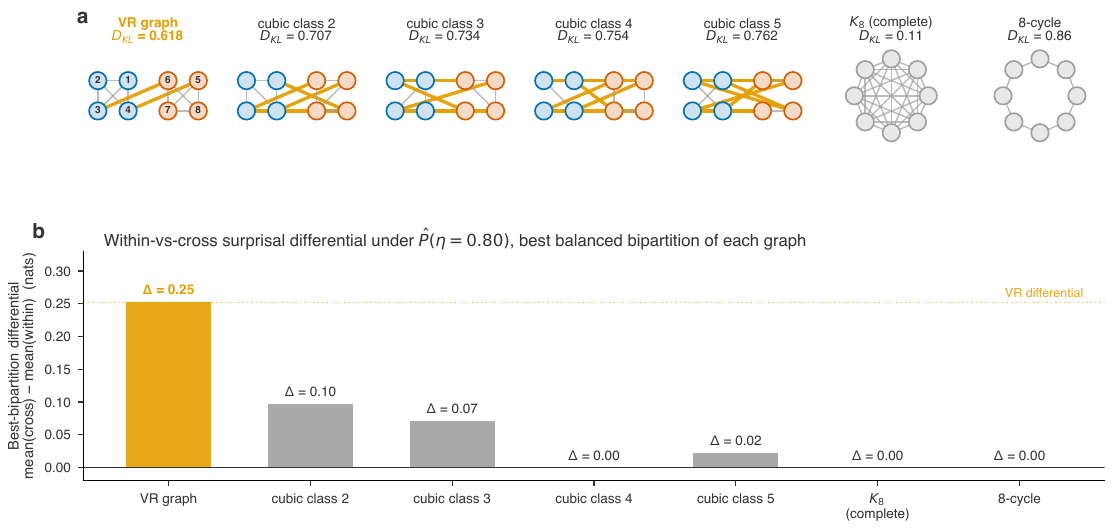}
\caption{\textbf{Predictive specificity of community structure under the SR.} \textbf{a}, The five connected 3-regular graphs on eight nodes (ordered by \(D_{\mathrm{KL}}\); the VR graph is the first), each drawn with the balanced bipartition that maximises its within-versus-cross surprisal differential (gold = cross edges), together with the complete graph \(K_8\) and the 8-cycle. \textbf{b}, Best-bipartition differential under \(\hat{P}(\eta = 0.80)\) for each graph: VR \(\valSurpBoundaryCost\) nats; the other cubic classes \valTopoCubicTwoDiff, \valTopoCubicThreeDiff, \valTopoCubicFourDiff{} and \valTopoCubicFiveDiff{} nats; \(K_8\) and the cycle \valTopoKEightDiff{} nats under any partition because every edge is equivalent. The differential is a property of two-community structure specifically, not of 8-node graphs with the same degree sequence.}
\label{fig:s3}
\end{figure}

\begin{figure}[htbp]
\centering
\includegraphics[width=\linewidth]{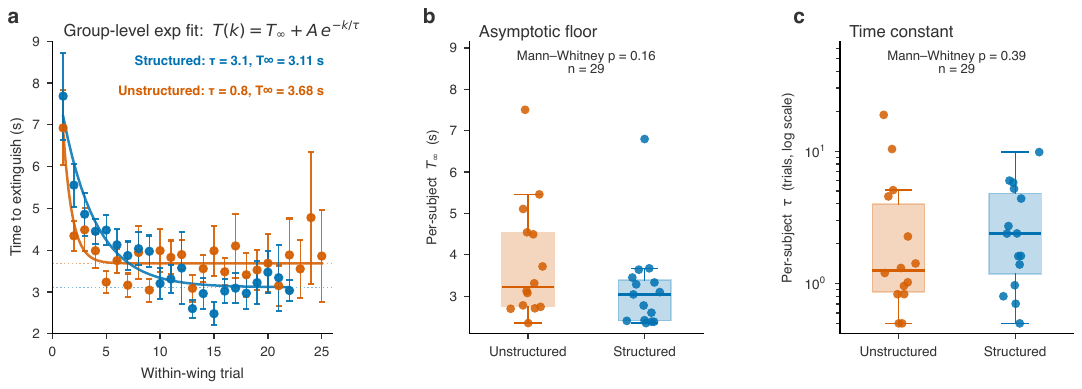}
\caption{\textbf{Exponential characterisation of within-wing learning.} \textbf{a}, Group-mean time-to-extinguish by within-wing trial bin, with three-parameter exponential fits (\(T_{\infty} + A\,e^{-k/\tau}\)) shown as solid curves. \textbf{b}, Per-subject \(T_{\infty}\) estimates, by condition (\valExpNFittable{} of 35 participants with usable fits; Mann--Whitney \(p = \valExpTinfMWP\)). \textbf{c}, Per-subject \(\tau\) estimates, by condition (\(p = \valExpTauMWP\)). The wing-specific learning effect is better described as a numerically lower floor in Structured than as a faster approach, but the floor difference does not reach significance at this sample size.}
\label{fig:s4}
\end{figure}

\begin{figure}[htbp]
\centering
\includegraphics[width=\linewidth]{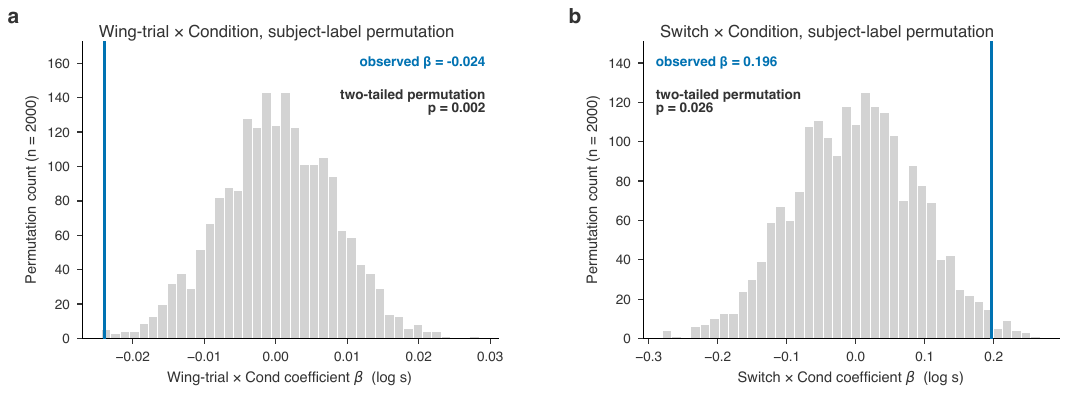}
\caption{\textbf{Subject-label permutation tests of the primary interaction effects.} \textbf{a}, Wing-trial-by-condition coefficient of the primary model (\(\log T \sim \mathrm{trial} + \mathrm{wt} \times \mathrm{cond} + (1 \mid \mathrm{subject})\)) under 2,000 permutations of condition labels across participants (preserving within-subject structure). The observed coefficient (\(\beta = \valWingBetaMain\)) is more extreme than all but \valWingPermTailPct\% of permuted values (two-tailed \(p_{\mathrm{perm}} = \valWingPperm\)). \textbf{b}, Switch-by-condition coefficient of the primary switch model under the same scheme. The observed coefficient (\(\beta = \valSwitchBetaMain\)) is more extreme than all but \valSwitchPermTailPct\% of permuted values (two-tailed \(p_{\mathrm{perm}} = \valSwitchPperm\)).}
\label{fig:s5}
\end{figure}

\begin{figure}[htbp]
\centering
\includegraphics[width=\linewidth]{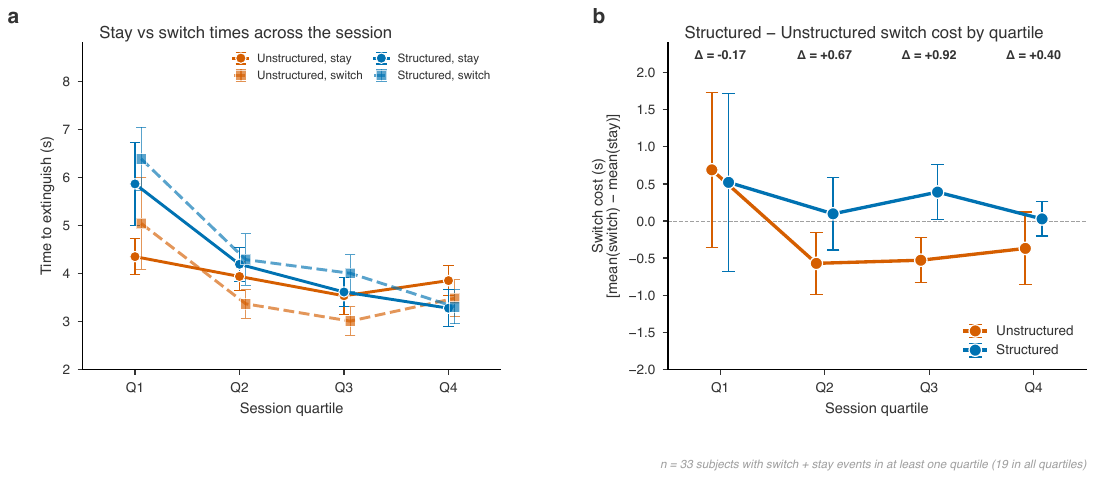}
\caption{\textbf{Switch-cost dissociation across session quartiles.} Per-subject switch-cost (mean(switch) minus mean(stay)), by condition and by session quartile (Q1--Q4). A participant contributes to a quartile when it contains both stay and switch fires (\valQuartNSubs{} participants contribute to at least one quartile, \valQuartNSubsAll{} to all four). \textbf{a}, Per-condition means. \textbf{b}, Structured-minus-Unstructured difference: slightly negative in Q1 (\valQuartDeltaQOne{} s) and positive in Q2--Q4 (\valQuartDeltaQTwo, \valQuartDeltaQThree, \valQuartDeltaQFour{} s); no single quartile is significant on its own.}
\label{fig:s6}
\end{figure}

\begin{figure}[htbp]
\centering
\includegraphics[width=\linewidth]{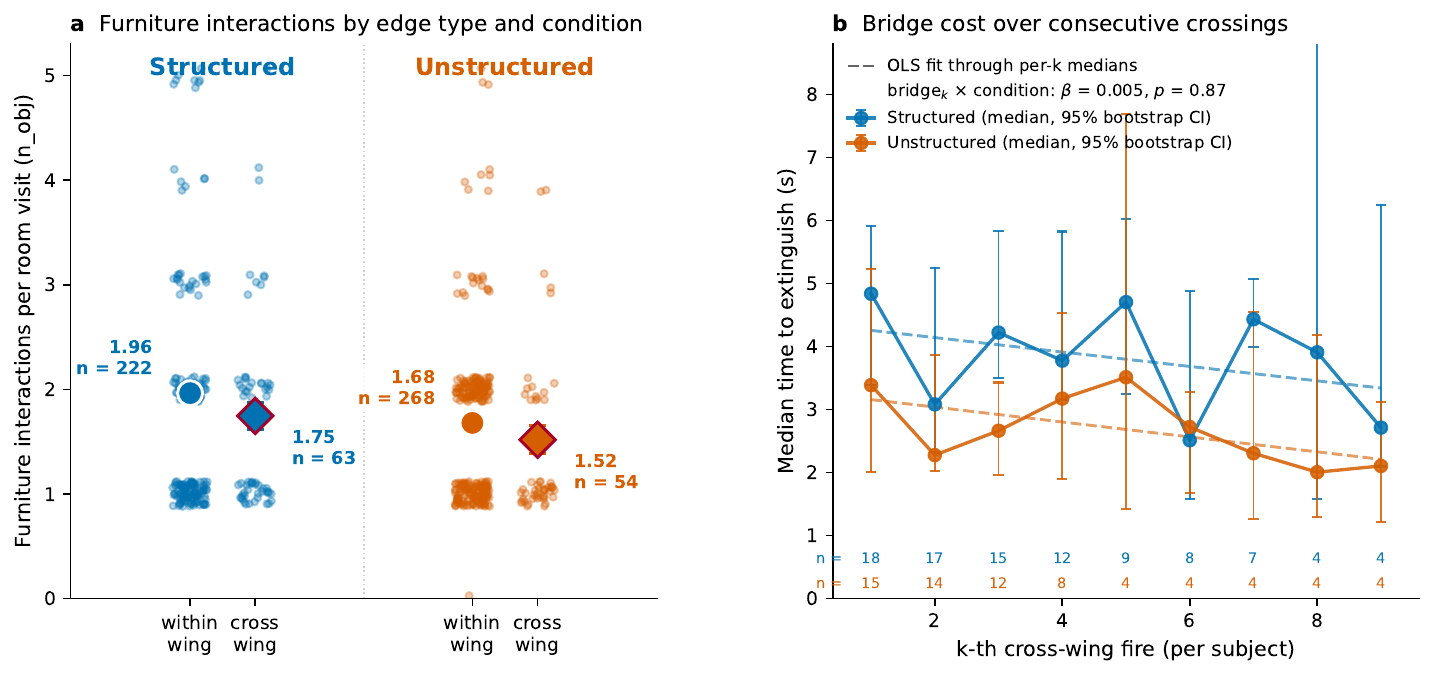}
\caption{\textbf{Habit-interference test on the wing boundary.} \textbf{a}, Furniture interactions per fire (n\_obj) by edge type and condition, restricted to the \valNobjSubjects{} subjects with n\_obj annotation. Diamonds indicate cross-wing entries. In Structured, cross-wing entries involve no more furniture interactions than within-wing entries (mean \valHabitStrucCross{} vs \valHabitStrucWithin, Mann--Whitney \(p = \valHabitStrucP\)); the increase predicted by habit interference is absent. In Unstructured, cross-wing entries involve slightly fewer interactions (\valHabitUnstrucCross{} vs \valHabitUnstrucWithin, \(p = \valHabitUnstrucP\)). \textbf{b}, Median time-to-extinguish at the \(k\)-th consecutive cross-wing fire per subject, by condition. Both conditions show a generic decrease across the session at indistinguishable rates (bridge\_k-by-condition interaction \(\beta = \valBridgeKBeta\), \(p = \valBridgeKP\)). The Structured bridge cost is not learned away faster than the Unstructured baseline.}
\label{fig:s7}
\end{figure}

\begin{figure}[htbp]
\centering
\includegraphics[width=\linewidth]{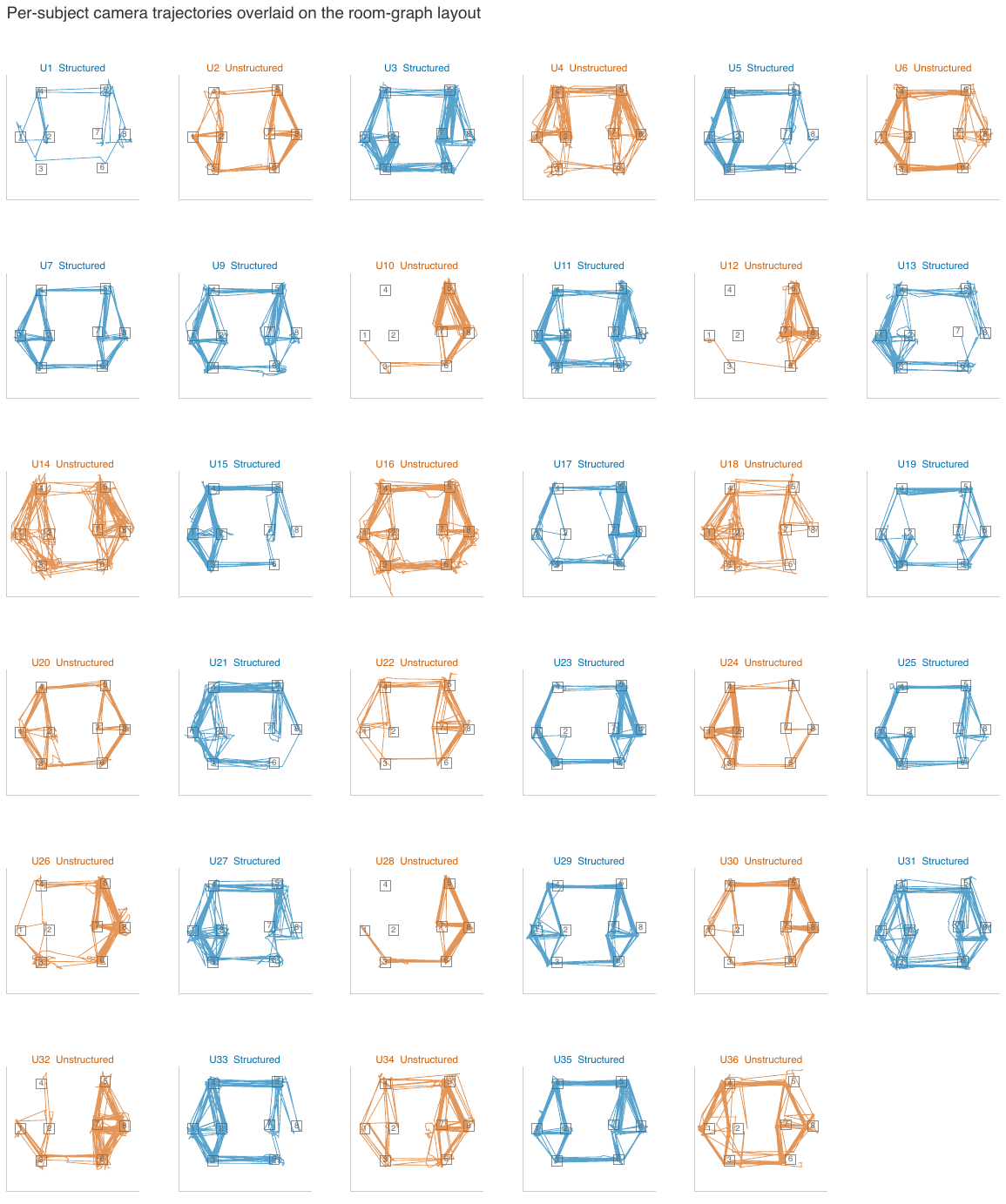}
\caption{\textbf{Per-subject camera trajectories overlaid on the room-graph layout.} Each panel shows one subject's camera samples (sub-sampled for readability) on the room-graph layout, coloured by condition assignment. Wing-locked subjects appear as spatially imbalanced trajectories; the two participants who never had a fire in Wing A (U10, U12) are concentrated in Wing B.}
\label{fig:s8}
\end{figure}

\begin{figure}[htbp]
\centering
\includegraphics[width=\linewidth]{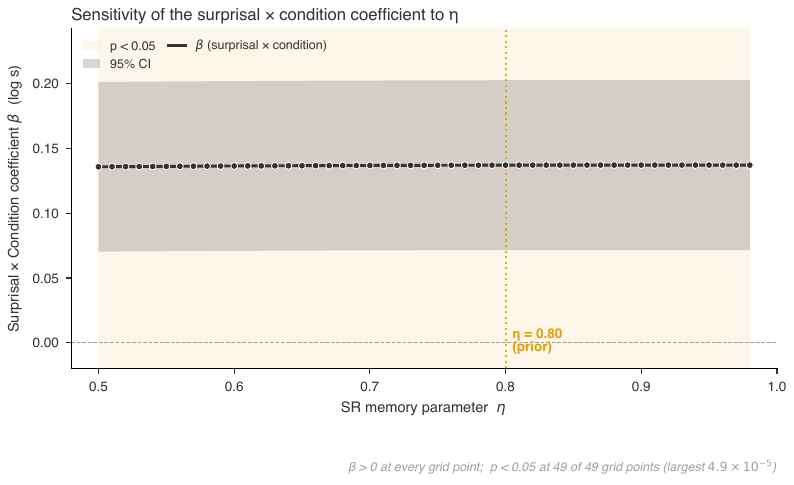}
\caption{\textbf{Sensitivity of the surprisal-by-condition coefficient to the SR memory parameter \(\eta\).} Surprisal-by-condition LMM coefficient (\(\beta\) on the log-time scale, with 95\% CI) on the \valEtaNFires{} direct-edge fires, plotted as a function of \(\eta\) from \valEtaGridLo{} to \valEtaGridHi. The coefficient is positive throughout (\valSurpEtaBetaLo{} to \valSurpEtaBetaHi) and \(p < 0.05\) at \valSurpEtaNSig{} of \valSurpEtaNGrid{} grid points (largest \(p = \valSurpEtaPMax\)). Because the three edge-surprisal values are rescaled rather than reordered by \(\eta\), this invariance is expected (Section~\ref{sec:eta}).}
\label{fig:s9}
\end{figure}

\begin{figure}[htbp]
\centering
\includegraphics[width=\linewidth]{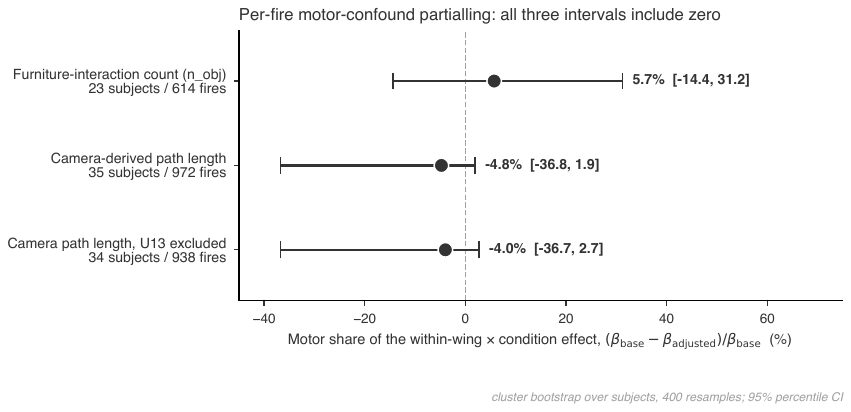}
\caption{\textbf{Per-fire motor-confound partialling.} Motor share of the within-wing-by-condition effect, \((\beta_{\mathrm{base}} - \beta_{\mathrm{adjusted}})/\beta_{\mathrm{base}}\), for the furniture-interaction covariate (n\_obj; \valMotorNobjNSubj{} subjects, \valMotorNobjNFires{} fires), the camera-derived path-length covariate (\valMotorCamNSubj{} subjects, \valMotorCamNFires{} fires) and the camera covariate with the corrupted-trace subject U13 excluded (\valMotorCamExclNSubj{} subjects). Error bars are 95\% confidence intervals from a cluster bootstrap resampling subjects (400 resamples). All three intervals include zero (Table~S2).}
\label{fig:s10}
\end{figure}

\begin{figure}[htbp]
\centering
\includegraphics[width=\linewidth]{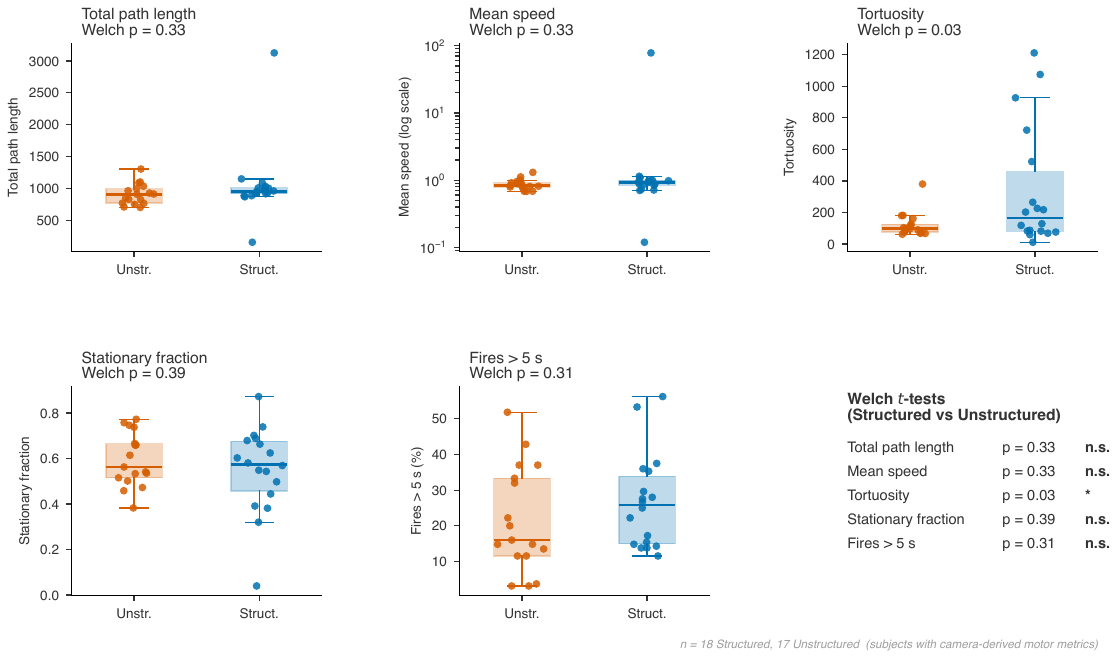}
\caption{\textbf{Per-subject motor and exploration covariates.} Distribution of five per-subject covariates derived from camera traces, by condition: total path length, mean speed, tortuosity index, fraction of stationary time, and the rate of fires exceeding 5\,s. Four of the five covariates do not differ between conditions (Welch \(p = \valCovarPathP\), \valCovarSpeedP, \valCovarStillP{} and \valEquipSubjP{} respectively). The marginal tortuosity difference (\(p = \valTortuosityP\)) is driven by \valTortuosityNExtreme{} subjects whose camera trace happens to start and end near the same physical position, inflating the total-path / net-displacement ratio; excluding subjects with tortuosity exceeding 500 returns tortuosity to non-significance (\(p = \valTortuosityPExcl\)). The mean-speed panel is shown on a logarithmic axis because one subject's multi-stream trace (U13) inflates its apparent speed. The exploration-and-motor profile does not distinguish the two conditions in any cognitively load-bearing direction.}
\label{fig:s11}
\end{figure}

\begin{figure}[htbp]
\centering
\includegraphics[width=\linewidth]{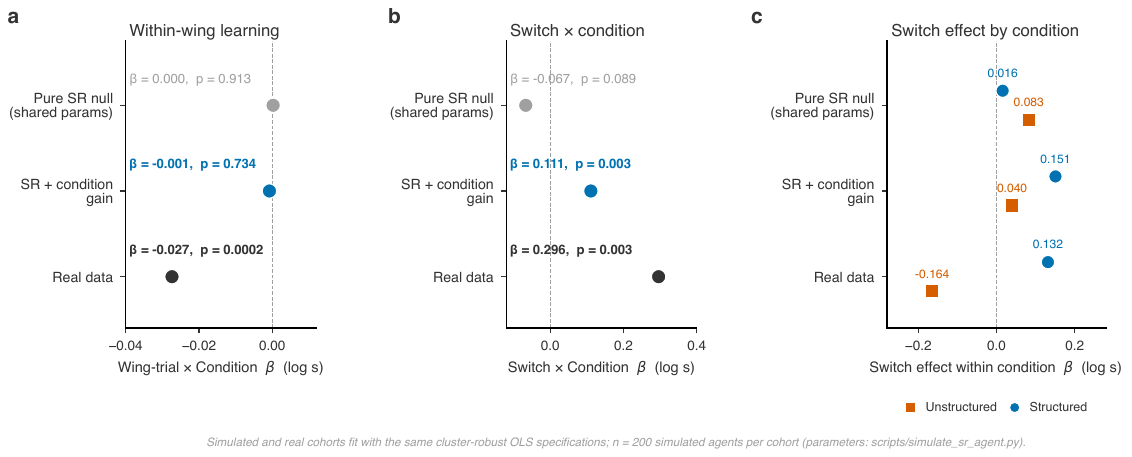}
\caption{\textbf{SR-agent forward simulation.} Simulated time-to-extinguish under two SR-agent parameterisations. The pure-SR null uses shared parameters across conditions. The SR-with-condition-gain parameterisation uses condition-specific surprisal sensitivity. Simulated and real cohorts are fit with the same cluster-robust OLS specifications. The pure-SR null fails to reproduce the cross-condition signatures and predicts a positive cross-wing cost in both conditions. The condition-gain model reproduces a switch-cost difference between conditions of the empirical order but neither the Unstructured facilitation nor the within-community accumulation, indicating that the SR is mechanistically sufficient for the location and direction of the Structured boundary cost but requires a complementary process for the rest.}
\label{fig:s12}
\end{figure}

\begin{figure}[htbp]
\centering
\includegraphics[width=\linewidth]{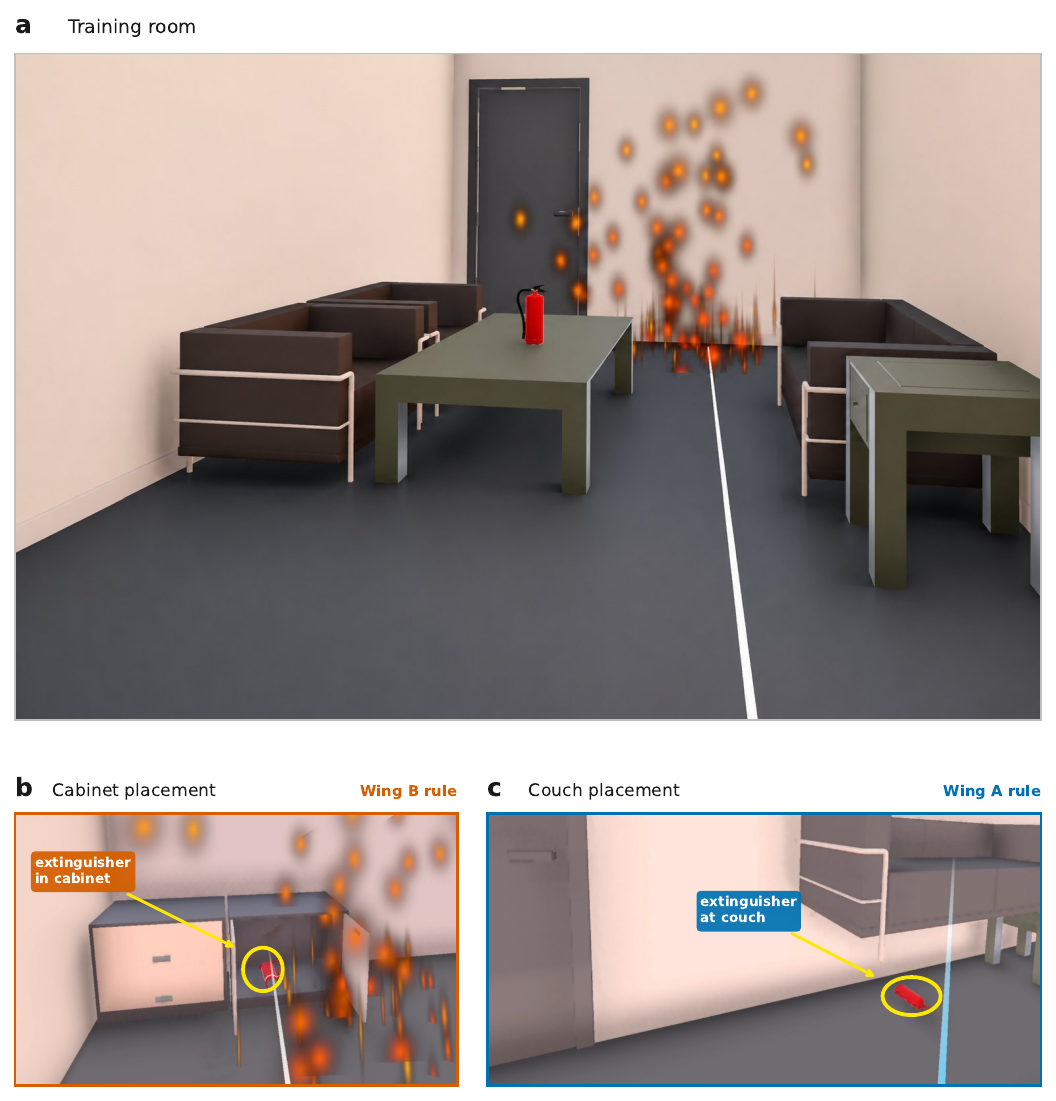}
\caption{\textbf{Virtual reality environment and the two fire-extinguisher placements.} \textbf{a}, The training room, a practice environment shown before the main task and not part of the experimental eight-room graph. Participants used it to learn locomotion, extinguisher handling, and the on-floor navigation guide line (pale blue). The training room was a single space and contained no graph topology. \textbf{b}, In-headset view of the cabinet placement; the fire extinguisher (yellow ring) is stored inside the cabinet, visible only when the cabinet door is opened. In the Structured condition this was the placement used in every Wing B room. \textbf{c}, In-headset view of the couch placement; the fire extinguisher (yellow ring) is stored at the couch, on the floor. In the Structured condition this was the placement used in every Wing A room. Panel-frame colour follows the manuscript palette: orange for the Wing B / cabinet rule, blue for the Wing A / couch rule. In the Unstructured condition, the couch-versus-cabinet placement was randomised independently per room, affording no wing-contingent rule.}
\label{fig:s13}
\end{figure}

\begin{figure}[htbp]
\centering
\includegraphics[width=\linewidth]{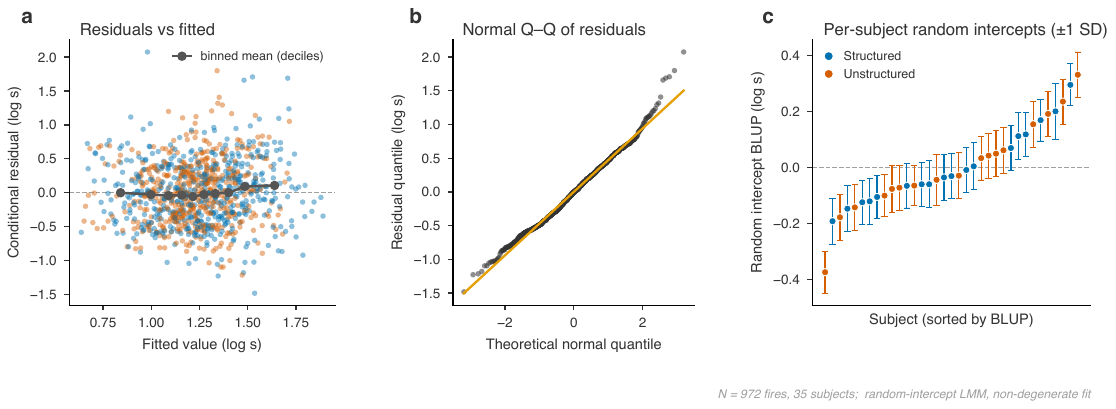}
\caption{\textbf{Regression diagnostics for the primary within-wing mixed-effects model} (\(\log T \sim \mathrm{trial} + \mathrm{wt}\times\mathrm{cond} + (1\mid\mathrm{subject})\), random-intercept, non-degenerate fit). \textbf{a}, Residuals versus fitted values, with a binned running mean (grey); residuals are centred with no systematic trend. \textbf{b}, Normal quantile--quantile plot of the residuals, which lie close to the reference line with a modest excess in the upper tail (a few slow fires), as expected for log-transformed response times. \textbf{c}, Per-subject best linear unbiased predictors (BLUPs) of the random intercept, sorted; the by-subject intercept variance is well identified and non-degenerate. \(N = \valWingNFires{}\) censored fire events from 35 subjects.}
\label{fig:s14}
\end{figure}

\begin{figure}[htbp]
\centering
\includegraphics[width=\linewidth]{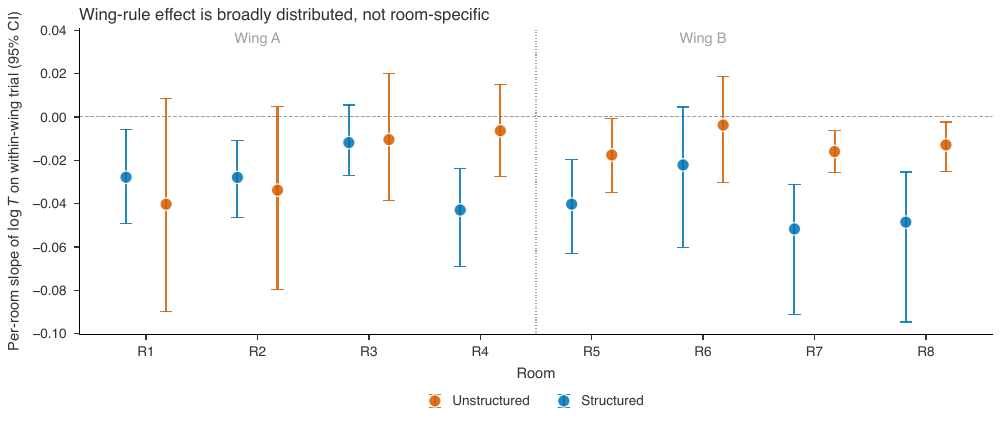}
\caption{\textbf{Wing-rule effect distribution across rooms within each condition.} Per-room learning slopes (regression of log time-to-extinguish on within-wing trial), with bootstrap 95\% CIs (\(B = 500\) resamples), separately for the Structured and Unstructured conditions. In the Structured condition, all 8 rooms show negative point estimates ranging from \(\valRoomSlopeMax\) to \(\valRoomSlopeMin\) (the intervals for R3 and R6 include zero). A joint model entering wing-level and room-level learning together attributes the effect to the wing level (\(\beta_{\mathrm{wing}} = \valJointWingBeta\), \(p = \valJointWingP\)) with no significant room-level component (\(\beta_{\mathrm{room}} = \valJointRoomBeta\), \(p = \valJointRoomP\)), indicating that the within-wing learning effect is wing-level rather than room-level.}
\label{fig:s15}
\end{figure}

\begin{figure}[htbp]
\centering
\includegraphics[width=\linewidth]{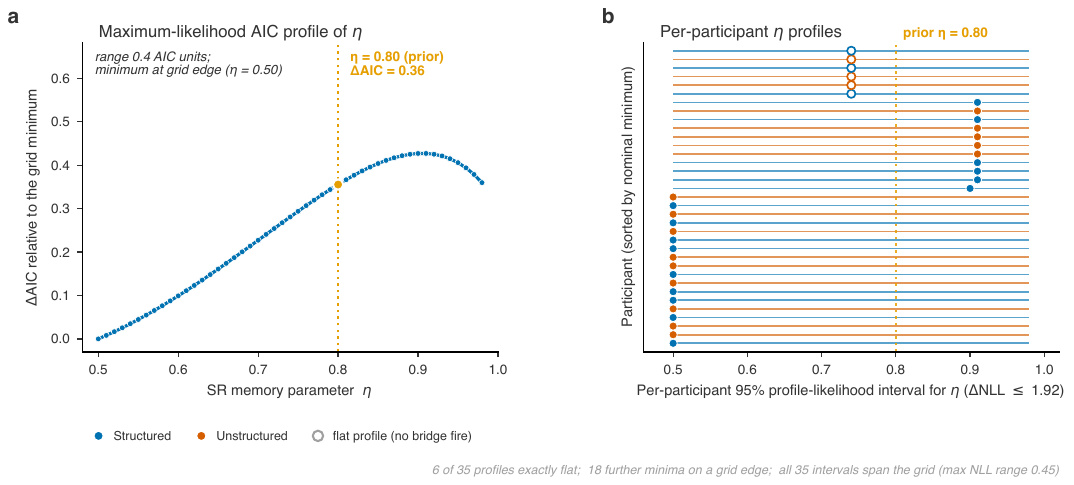}
\caption{\textbf{Compatibility of the cross-paradigm prior \(\eta = 0.80\) with the present data.} \textbf{a}, Maximum-likelihood AIC profile of the joint LMM on the \valEtaNFires{} direct-edge fires as \(\eta\) varies from \valEtaGridLo{} to \valEtaGridHi. The profile is flat (total range \valEtaAICRange{} AIC units), so its nominal minimum (\(\hat{\eta} = \valEtaBest\), a grid edge) is not an interior estimate; \(\eta = 0.80\) yields \(\Delta\)AIC \(= \valEtaDeltaAICatPrior\). \textbf{b}, Per-participant 95\% profile-likelihood intervals for \(\eta\) (\(\Delta\mathrm{NLL} \le 1.92\)) on the \valEtaNFittable{} participants with at least 15 direct-edge fires, sorted by nominal minimum. Hollow markers: the \valEtaNFlat{} participants whose profile is exactly flat (no cross-wing fire, hence only two surprisal values). All \valEtaNCIFullRange{} intervals span the whole grid (largest per-participant NLL range \valEtaMaxNllRange{} nats), showing that \(\eta\) is not identifiable per participant in this design.}
\label{fig:s16}
\end{figure}


\end{document}